\documentclass[aps,prx,reprint,floatfix,superscriptaddress,nofootinbib,amsmath,amssymb,longbibliography]{revtex4-2}
\usepackage[T1]{fontenc}
\usepackage{amsthm}
\usepackage{txfonts}
\usepackage{graphicx,bm,xcolor}
\usepackage{orcidlink}
\usepackage{hyperref}
\definecolor{ink}{RGB}{18,63,99}
\definecolor{teal}{RGB}{0,105,97}
\hypersetup{colorlinks=true,linkcolor=ink,citecolor=teal,urlcolor=ink,
pdftitle={Entanglement cost of all qubit-qudit states},
pdfauthor={Gerardo Adesso and Kun Fang}}
\newcommand{\Tr}{\operatorname{Tr}}
\newcommand{\ata}{\operatorname{arctanh}}

\newcommand{\EF}{E_{\rm F}}
\newcommand{\EC}{E_{\rm C}}
\newcommand{\D}{\mathcal D}
\newcommand{\eps}{\varepsilon}
\newcommand{\dd}{\mathrm d}
\newcommand{\av}{\mathbb E}

\newtheorem{theorem}{Theorem}
\newtheorem{lemma}[theorem]{Lemma}

\allowdisplaybreaks[1]
\newcommand{\id}{\operatorname{id}}
\newcommand{\ran}{\operatorname{ran}}
\newcommand{\rank}{\operatorname{rank}}
\newcommand{\supp}{\operatorname{supp}}

\newcommand{\N}{\mathcal N}
\newcommand{\M}{\mathcal M}
\newcommand{\Epar}{E_{\rm par}}
\newcommand{\Eseq}{E_{\rm seq}}
\newcommand{\ket}[1]{|#1\rangle}
\newcommand{\bra}[1]{\langle #1|}
\newcommand{\proj}[1]{|#1\rangle\langle #1|}
\begin{document}
\let\mathscr\mathcal
\lefthyphenmin=3\relax
\righthyphenmin=3\relax
\title{Entanglement cost of all qubit--qudit states}
\author{Gerardo Adesso\,\orcidlink{0000-0001-7136-3755}}
\email{gerardo.adesso@nottingham.ac.uk}
\affiliation{School of Mathematical Sciences and Centre for the Mathematics and Theoretical Physics of Quantum Non-Equilibrium Systems, University of Nottingham, University Park, Nottingham NG7 2RD, United Kingdom}
\affiliation{Algorithmiq S.r.L., Via della Chiusa 15, 20123 Milano, Italy}
\author{Kun Fang\,\orcidlink{0000-0002-9232-6846}}
\email{kunfang@cuhk.edu.cn}
\affiliation{School of Data Science, The Chinese University of Hong Kong, Shenzhen, Guangdong 518172, China}
\begin{abstract}
We prove that the entanglement cost of every qubit--qudit state coincides with its entanglement of formation.
The asymptotic number of Bell pairs needed per copy is thus determined by optimizing over pure-state decompositions of a single copy.
We establish this by proving strong superadditivity of the entanglement of formation for a qubit--qudit pair and an arbitrary second pair, which implies additivity on their tensor product.
The proof uses the geometry of the Bloch disk to derive an entropy inequality for matrices with two rows of blocks.
We obtain closed formulas for the entanglement cost of a family of mixed states of arbitrarily high rank.
We further show that allowing a fixed preparation error leaves the asymptotic cost per copy unchanged.
For full-rank states we determine the Gaussian correction to the cost of preparing $n$ copies.
Despite additivity, joint decompositions can outperform independent ones at second order, with savings of at least $c\sqrt n$ Bell pairs for some $c>0$.
For any channel with a qubit input or output, we show that the entanglement cost per use is the same for parallel and sequential simulation, and equals the maximum entanglement of formation that the output can share with a reference system after a single use.
For channels with a qubit output or a qubit environment, we establish strong additivity of the Holevo information, yielding a single-letter formula for the unassisted classical capacity.
\end{abstract}
\maketitle
\section{Introduction}

Suppose that Alice and Bob agree on a mixed state and want to prepare a long sequence of independent copies in separate laboratories.
They can choose a pure-state decomposition, sample from it, and convert Bell pairs into the sampled states by entanglement dilution~\cite{BennettPure}.
Minimizing the mean entanglement gives the entanglement of formation $\EF$~\cite{Bennett}.
Since only the final state is specified, Alice and Bob are free to discard the record of the preparation.
They could equally well decompose a whole block into pure states that correlate different copies.
The entanglement cost $\EC$ allows precisely this freedom and is defined as the least asymptotic rate of Bell pairs consumed per copy when the preparation error tends to zero~\cite{Hayden}.
Can Alice and Bob save entanglement by preparing the copies jointly?

The additivity problem~\cite{Open} links entanglement theory to communication.
Pomeransky showed that universal additivity of $\EF$ would imply its strong superadditivity~\cite{Pomeransky}, while Shor established the equivalence of several additivity conjectures, including those for $\EF$ and the Holevo information of a quantum channel~\cite{Shor}.
However, Hastings showed that entangled inputs can make the Holevo information superadditive~\cite{Hastings}.
Consequently, there are pairs of states whose product has a smaller entanglement of formation than the sum of their individual values.
This can even lower the preparation cost of identical copies.
Consider an equal mixture of the two states, with a locally readable flag indicating which one was chosen.
Its entanglement of formation is the mean of their individual values, yet two draws sometimes yield the pair that is cheaper to prepare jointly.
Which physical restrictions rule out such a saving?

Exact results have come from restrictions on the support of the state~\cite{Vidal} and, in continuous variables, from the structure of Gaussian correlations~\cite{Gaussian,Gao}.
Here we are interested in a restriction on the dimension of just one subsystem.
For instance, a qubit may serve as a memory at one end of a link, while the other end includes internal levels, loss flags, or additional degrees of freedom that cannot be discarded.

A natural starting point is a pair of qubits, for which Wootters found a closed expression for $\EF$~\cite{Wootters}.
Recent partial results on amplitude damping, support restrictions, and depolarization~\cite{Tang,FangDepol} were followed by the proof that $\EC=\EF$ for every two-qubit state~\cite{Dong,Lin}.
The extension to a qubit paired with a larger system changes the problem substantially.
Already in dimension $2\times4$ there are entangled states with positive partial transpose~\cite{Peres,HorodeckiCriterion,Horodecki}.
Although each pure component of a decomposition has Schmidt rank at most two, different components can occupy different two-dimensional subspaces of the qudit.
We cannot, in general, reduce the problem to two qubits by choosing a basis on the larger side.

In this work, we prove that $\EC=\EF$ for \emph{all} qubit--qudit states, with no restriction on the rank of the state or on the finite dimension $d$ of the qudit.
We establish this result by proving strong superadditivity: even if the qubit and the qudit are correlated with a second pair of systems, the entanglement of formation across the two laboratories is at least the sum of its values for the two pairs taken separately.
Our proof exploits the two rows of a coefficient matrix corresponding to the two levels of the qubit, while leaving the number of columns and the sizes of the blocks unrestricted.
The resulting entropy inequality is the differential form of a norm compression conjecture of Audenaert~\cite{Audenaert}.

Returning to our opening question, this proves that Alice and Bob cannot save entanglement by preparing the copies jointly in the asymptotic limit, even if they are willing to tolerate a fixed preparation error.
For a large but finite number $n$ of copies, however, a more subtle picture emerges.
Two pure-state decompositions with the same average entanglement can give rise to different fluctuations, which become relevant when Alice and Bob have a limited supply of Bell pairs.
For full-rank states we determine the Gaussian correction to the leading cost $n\EF(\rho)$ and show that choosing a decomposition independently for each copy remains optimal to this order.
Remarkably, for some states of lower rank, a joint decomposition can save at least $c\sqrt n$ Bell pairs over the best independent decompositions, for some constant $c>0$ independent of $n$.

Our results also have direct implications for the simulation of quantum channels and for their ability to transmit classical information.
As summarized in Table~\ref{tab:scope}, a qubit output suffices for both applications.
When the output has a larger dimension, the distinction between the two tasks becomes important.
To simulate a channel, we ask how much entanglement its output can retain with a reference purifying the input.
Since the reference can be chosen to have the same dimension as the input, our result applies whenever either the input or the output is a qubit.
We show that the entanglement cost per use is then the same whether all inputs are supplied together or the channel must be simulated sequentially, and is determined by a single use of the channel.
For classical communication, the relevant entanglement is instead that between the output and the environment of the channel.
Whenever either of these systems is a qubit, we establish strong additivity of the Holevo information.
Consequently, the unassisted classical capacity can be evaluated by optimizing over ensembles of input states for a single use of the channel.

\begin{table}[tbp]
\caption{Summary of our results on entanglement cost and classical capacity.
For each task, the rate in the last column is attained whenever at least one of the two systems in the middle column is a qubit.
For a quantum channel $\N:A\to B$, we denote by $E$ the environment in a Stinespring dilation.
The entanglement of formation $F(\N)$ and the Holevo information $\chi(\N)$ of the channel are defined in Secs.~\ref{sec:cost} and~\ref{sec:capacity}, respectively.
Entanglement costs are expressed in ebits per copy or channel use, and classical capacity in bits per channel use.}\label{tab:scope}
\begin{ruledtabular}
\begin{tabular}{lll}
Task & Qubit system & Optimal rate\\
\hline
Prepare $\rho_{AB}$ & $A$ or $B$ & $\EF(\rho)$\\
Simulate $\N$ in parallel & $A$ or $B$ & $F(\N)$\\
Simulate $\N$ sequentially & $A$ or $B$ & $F(\N)$\\
Send classical data & $B$ or $E$ & $\chi(\N)$
\end{tabular}
\end{ruledtabular}
\end{table}

This paper is organized as follows.
In Sec.~\ref{sec:state} we present our main result on the entanglement of formation and entanglement cost of qubit--qudit states, and in Sec.~\ref{sec:proof} we explain the geometric ideas underlying its proof.
Sections~\ref{sec:cost} and~\ref{sec:capacity} are devoted to channel simulation and classical communication, respectively.
In Sec.~\ref{sec:examples} we illustrate our results with explicit examples, including a family of mixed states of arbitrarily high rank for which we obtain a closed formula for the entanglement cost.
Finally, in Sec.~\ref{sec:fixed} we investigate the cost of preparation at fixed error and its implications for channel simulation.
Further technical details and proofs are provided in the Appendices.

\section{Entanglement cost of qubit--qudit states}\label{sec:state}

In this paper, all Hilbert spaces are finite dimensional.
We measure entropy in bits and entanglement in ebits, with one ebit corresponding to a Bell pair.
We denote the von Neumann entropy by $S(\rho)=-\Tr(\rho\log_2\rho)$ and the binary entropy by $H_2(x)=-x\log_2x-(1-x)\log_2(1-x)$, with $0\log_2 0=0$.
We identify a pure state $\ket\psi$ with its projector $\psi=\proj\psi$ whenever there is no ambiguity.

For a state $\rho_{AB}$ shared by Alice and Bob, we write $\EF(A:B)_\rho$ or simply $\EF(\rho)$ when the bipartition is clear, and similarly for $\EC$.
The two quantities are given by~\cite{Bennett,Hayden}
\begin{align}
 \EF(\rho)
 &=\min_{\sum_i p_i\psi_i=\rho}\sum_i p_i S(\Tr_B\psi_i),\label{eq:roof}\\
 \EC(\rho)&=\lim_{n\to\infty}\frac1n\EF(\rho^{\otimes n}).\label{eq:reg}
\end{align}
The minimum in Eq.~\eqref{eq:roof} runs over all ensembles of pure states $\psi_i$ occurring with probabilities $p_i$.
This construction is known as the convex roof of the pure-state entanglement entropy.
Equation~\eqref{eq:reg} expresses the operational cost of preparing $\rho$ by local operations and classical communication (LOCC) with vanishing error.

To state our main result, suppose that Alice also holds a system $R$ and Bob a system $T$.
We allow arbitrary correlations among the four systems and use the labels on either side of the colon to specify the relevant marginal and bipartition.

\begin{theorem}[Strong superadditivity]\label{main}
For any state $\xi_{ARBT}$ with $\dim A=2$,
\begin{equation}
 \EF(AR:BT)_\xi\ge\EF(A:B)_\xi+\EF(R:T)_\xi .
 \label{eq:ssa}
\end{equation}
Consequently, for every qubit--qudit state $\rho$ and every bipartite state $\sigma$,
\begin{align}
 \EF(\rho\otimes\sigma)&=\EF(\rho)+\EF(\sigma),\\
 \EC(\rho\otimes\sigma)&=\EF(\rho)+\EC(\sigma).\label{eq:costproduct}
\end{align}
In particular, $\EC(\rho)=\EF(\rho)$.
\end{theorem}

We prove Eq.~\eqref{eq:ssa} in Sec.~\ref{sec:proof} and Appendices~\ref{app:pur}--\ref{app:diagonal}.
To see how the cost follows, consider first a product $\rho_{AB}\otimes\sigma_{RT}$.
Taking products of optimal ensembles gives the reverse inequality, hence additivity.
Applying this identity to the $n$ copies of $\rho$ one at a time leaves the full block $\sigma^{\otimes n}$ intact.
Dividing by $n$ and using Eq.~\eqref{eq:reg} gives Eq.~\eqref{eq:costproduct}.

Even when the two pairs are correlated, we can apply Eq.~\eqref{eq:ssa} successively to each $AB$ pair in $\xi^{\otimes n}$, retaining all $n$ copies of $RT$ until the last step.
We thus obtain
\begin{equation}
 \EC(AR:BT)_\xi\ge\EF(A:B)_\xi+\EC(R:T)_\xi .
\end{equation}
This bound can be iterated on disjoint pairs across a cut, choosing the qubit on either side each time.
Another consequence of Theorem~\ref{main} concerns entangled qubit--qudit states with positive partial transpose.
Although no Bell pairs can be distilled from any such state $\rho$~\cite{Horodecki98}, its preparation costs exactly $\EC(\rho)=\EF(\rho)>0$ ebits per copy.

\subsection{Evaluating the cost}

For a pure qubit--qudit state $\ket\psi$ with coefficient matrix $M$ in a product basis, the reduced state of the qubit is $\psi_A=MM^\dagger$.
As its trace is one, its two eigenvalues are fixed by its determinant.
In terms of the concurrence $C_\psi=2\sqrt{\det\psi_A}$~\cite{Rungta}, the entanglement entropy is $\mathcal W(C_\psi)$, where
\begin{equation}
 \mathcal W(c)=H_2\!\left(\frac{1+\sqrt{1-c^2}}{2}\right).
\end{equation}
For two qubits, the same function gives $\EC(\rho)=\mathcal W(C_\rho)$ for any mixed state of concurrence $C_\rho$~\cite{Wootters,Dong,Lin}.
Here $C_\rho=[s_1-s_2-s_3-s_4]_+$, with $[u]_+=\max(u,0)$ and $s_i$ the decreasing square roots of the eigenvalues of $\rho\widetilde\rho$.
The spin flip is $\widetilde\rho=(\sigma_y\otimes\sigma_y)\overline\rho(\sigma_y\otimes\sigma_y)$, where the bar denotes complex conjugation in the computational basis and $\bm\sigma=(\sigma_x,\sigma_y,\sigma_z)$ denotes the Pauli matrices.

For a general qubit--qudit state of rank $r$, Theorem~\ref{main} removes the limit over copies but leaves a single optimization over ensembles.
In Appendix~\ref{app:finite} we express it in terms of an $r^2\times r$ isometry using the ensemble parametrization of Hughston, Jozsa, and Wootters~\cite{HJW}.

Alternatively, one can evaluate the cost to any prescribed accuracy by a semidefinite program.
The idea is to approximate the entropy of a qubit state $\omega$ by the smallest cross entropy $-\Tr(\omega\log_2\tau_x)$ over a grid $\mathcal G$ of reference states $\tau_x\propto\exp(x\cdot\bm\sigma)$.
For each fixed $x$ the cross entropy is linear in $\omega$, so we can group all members of an ensemble assigned to the same reference state.
The resulting program has value $U_{\mathcal G}(\rho)$ satisfying
\begin{equation}
 0\le U_{\mathcal G}(\rho)-\EC(\rho)\le
 \frac{\ln(1+e^{-2R})+3\Delta^2/8}{\ln 2} .
 \label{eq:accuracy}
\end{equation}
The Cartesian grid covers the cube $[-R,R]^3$ of Gibbs parameters $x$, including the endpoints in each coordinate, with maximum spacing $\Delta$.
As $d$ increases, the grid remains three dimensional;
only the matrix sizes grow with the rank of $\rho$.

\section{Sketch of the proof}\label{sec:proof}
By the convex roof definition it suffices to prove Eq.~\eqref{eq:ssa} for pure states $\xi_{ARBT}$, for which the left-hand side is $S(\xi_{AR})$.
The challenge is to bound two convex roofs at once, even though the ensembles that minimize them may be quite different.
We construct one ensemble for each marginal from the same purification and bound the sum of their average entanglements.
The details are in Appendices~\ref{app:pur}--\ref{app:diagonal}.

\subsection{Compressing a matrix to a qubit}

Each level of Alice's qubit gives one row of blocks in the coefficient matrix of the pure state.
Following Audenaert~\cite{Audenaert,CompressionNotes}, we replace each block by its norm and ask how much entropy is lost in this step.

Consider a rectangular matrix $Y=(Y_{ij})$ partitioned into two block rows $i=0,1$ and an arbitrary number of block columns.
We call each block a cell.
To compress $Y$, replace each cell by its Hilbert--Schmidt norm, obtaining a matrix $L$ with just two rows.
Writing $p=(p_{ij})$ for the table of cell weights, we set
\begin{equation}
 A_{ij}=Y_{ij}Y_{ij}^*,\, p_{ij}=\Tr A_{ij},\,
 L_{ij}=\sqrt{p_{ij}},\, R(p)=LL^\top ,
\end{equation}
where in the matrix proof we write $*$ for the adjoint and $\top$ for the transpose.
We denote the Schatten $t$-norm by $\|\cdot\|_t$, so $L_{ij}=\|Y_{ij}\|_2$.
An unsubscripted norm denotes the operator norm for matrices and the Euclidean norm for vectors.

To keep track of the entropy within each cell, we work with subnormalized states.
We use $\phi(x)=x\ln x$, with $\phi(0)=0$, and for $X\succeq0$ of trace $s$ set
\[
 g(X)=\Tr\phi(X),\qquad \mathcal H(X)=\phi(s)-g(X).
\]
Thus $\mathcal H(X)=(\ln 2)\,sS(X/s)$ for $s>0$ and $\mathcal H(0)=0$.

\begin{theorem}[Two-row entropy compression]\label{matrix}
For any number of block columns and any compatible block sizes,
\begin{equation}
 g(YY^*)+\sum_{ij}\mathcal H(A_{ij})
 \le g(R(p)).
 \label{eq:compression}
\end{equation}
\end{theorem}

For $\Tr YY^*=1$, the matrix $R(p)$ is a qubit state.
Dividing Eq.~\eqref{eq:compression} by $\ln 2$ and rearranging gives
\[
 S(YY^*)\ge S(R(p))+\sum_{ij:p_{ij}>0}p_{ij}S(A_{ij}/p_{ij}).
\]
In other words, the reduction in entropy upon compression is at least the mean entropy within the cells.
This is precisely the form we need to account for the two contributions in Eq.~\eqref{eq:ssa}.

\subsection{Two ensembles from one purification}
Let $\xi_{ARBT}$ be pure and denote by $C$ the off-diagonal block of $\xi_{ART}$ in the basis of the qubit $A$.
Our aim is to construct a matrix $Y$ such that $YY^*=\xi_{AR}$ and the two terms on the right-hand side of the entropy bound account for the entanglement of $AB$ and $RT$, respectively.

First, the unitary in the polar decomposition of $C$ tells us how to choose a basis of $RT$.
Measuring in its eigenbasis gives an ensemble for $AB$ whose mean entanglement is bounded above by the entropy of a qubit $Q$ with the same populations as $\xi_A$ and off-diagonal entry $\|C\|_1$.
Indeed, an outcome-dependent phase on $A$ suffices to align the coherences before using concavity of the entropy.

Next, a Schur complement gives a decomposition of $\xi_{ART}$ in which each vector has two components on $RT$, one for each value of the qubit.
Reshaping these components into matrices with row index in $R$ and column index in $T$ gives one block column of $Y$ per vector.
The cells then give an ensemble of $\xi_{RT}$ and $YY^*=\xi_{AR}$.
The diagonal entries of $R(p)$ agree with those of $Q$ by construction.
The point of choosing the decomposition in this way is that $\sum_j\sqrt{p_{0j}p_{1j}}=\|C\|_1$, so the off-diagonal entries agree as well.
Hence Theorem~\ref{matrix} bounds both average entanglements together, proving Eq.~\eqref{eq:ssa} for pure states.
Convexity extends the result to mixed states (Appendix~\ref{app:pur}).

\begin{figure}[tbp]
\includegraphics[width=.94\columnwidth]{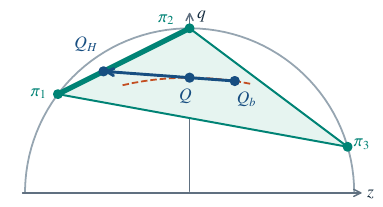}
\caption{The geometric reduction in the real Bloch disk, with $Q=(I+zZ+q\sigma_x)/2$ and $Z=\sigma_z$.
The three normalized columns give $\pi_1,\pi_2,\pi_3$. A diagonal perturbation of $\ln Q$ moves the mean along the dashed curve.
Extending the line from $Q_b$ through $Q$ selects the edge point $Q_H$.
Only the two columns on that edge need to be resolved into individual cells.}
\label{fig:triangle}
\end{figure}

\subsection{A triangle in the Bloch disk}
It remains to prove Theorem~\ref{matrix}.
We first show that any violation could already be seen with at most three columns.
Discard zero columns and normalize $\|Y\|_2^2=1$.
Each block column $Y_j$ and its compressed counterpart $L_j$ have the same squared Hilbert--Schmidt norm $w_j=\sum_i p_{ij}$.
They thus define two normalized states
\[
 \omega_j=Y_jY_j^*/w_j,\qquad \pi_j=L_jL_j^\top/w_j,
\]
where $\pi_j$ is a real pure qubit state.
Write $e_j=\sum_i\mathcal H(A_{ij})/w_j$ for the contribution of the cells per unit weight in column $j$.
If we keep the normalized columns fixed and vary their weights, the difference between the left- and right-hand sides of Eq.~\eqref{eq:compression}, which we call the defect, becomes
\begin{equation}
 G(w)=g\left(\sum_jw_j\omega_j\right)
       -g\left(\sum_jw_j\pi_j\right)+\sum_jw_je_j .
\end{equation}
We need to prove $G(w)\le0$.
At fixed compressed state $Q=\sum_jw_j\pi_j$, this difference is convex in the weights and is therefore maximized at a vertex of the set of admissible weights.
At such a vertex the occupied $\pi_j$ must be affinely independent, since otherwise one could vary the weights in both directions while preserving $Q$.
Real qubit states lie in a disk, so at most three columns survive.

Could a third column lead to a violation, even if the inequality holds for two?
In that case, maximizing $G$ over the entire triangle of Fig.~\ref{fig:triangle}, now allowing $Q$ to vary, would give a positive maximum $G_*$ in its interior, since every point on the boundary uses at most two columns.

To compare this maximum with a point on an edge, we perturb only the diagonal entries of $\ln Q$.
With $Z=\sigma_z$ and $b$ real and small, consider the Gibbs state
\begin{equation}
 Q_b=\frac{\exp(\ln Q+bZ)}{\Tr\exp(\ln Q+bZ)} .
\end{equation}
For one sign of $b$, the ray from $Q_b$ through $Q$ meets the relative interior of an edge at $Q_H$ (Fig.~\ref{fig:triangle}).
Write $Q=\mu Q_H+(1-\mu)Q_b$ with $0<\mu<1$.
Since each point of the triangle has unique barycentric coordinates (the three column weights), this decomposition of $Q$ fixes exactly the same splitting of $\sum_jw_j\omega_j$ and $\sum_jw_je_j$.

Retain the two columns on the edge with total weight $\mu$, and combine the contribution of $Q_b$ into a single positive semidefinite matrix $V=(1-\mu)\sum_jw_j^b\omega_j$, where $w^b$ are the weights of $Q_b$.
Its compressed counterpart $T=(1-\mu)Q_b$ has diagonal entries equal to the traces of the corresponding diagonal blocks of $V$.
We can now see the advantage of perturbing $\ln Q$.
The difference $\ln T-\ln Q$ is diagonal, and hence couples only to these two matching populations.
This is the condition that allows us to compare the increments of $g$ upon adding the edge columns to $V$ and their compressions to $T$ (Lemma~\ref{edge} in Appendix~\ref{app:triangle}).
In terms of $G$, the comparison gives
\begin{equation}
 0\ge G_*-(1-\mu)G(w^b)\ge\mu G_*>0 ,
\end{equation}
a contradiction.
The same lemma gives the two-column case by taking $V=YY^*$ and $T=R(p)$, thereby doubling both arguments of $g$.
Appendix~\ref{app:triangle} gives the details, including the limiting cases in which some cells vanish.

\subsection{From the triangle to a square}
What have we gained by introducing $V$?
Think of each column as linking the two rows.
With three columns, we can go from one row to the other along the first column and return along either of the remaining two.
The resulting two independent cycles give rise to different matrix products.
With just two columns, the four cells form a square and only one cycle remains.

The auxiliary matrix $V$ does not introduce a further cycle because we never have to resolve it into individual cells.
For an invertible factor $B$ of $V=BB^*$, any row operation $N$ can be transferred to the right using $NB=B(B^{-1}NB)$.
Moreover, the diagonal difference of logarithms, lifted to the two row spaces, commutes with every operation that preserves them.
These observations underlie the reduction to a single cycle.

The proof of Lemma~\ref{edge} has a scalar and a matrix part.
We first optimize over $T$ in the scalar problem.
The resulting function is concave in the four cell weights, so a supporting plane gives a linear upper bound (Appendix~\ref{app:scalar}).
We must show that replacing the four scalar entries by matrices cannot increase the supremum of the resulting objective.

Suppose we could make all four blocks diagonal by choosing a basis for each row and each column.
Each diagonal position would give an ordinary $2\times2$ array.
We could then average $V$ over sign changes in these bases and apply the scalar bound separately to each array.
Such bases need not exist for an arbitrary array.

It suffices to make the blocks approximately diagonal along a sequence approaching the supremum.
We first make neighboring Gram matrices comparable by a small perturbation (Appendix~\ref{app:order}).
We then couple two copies of a near maximizer and integrate the second variation over their relative scale (Appendix~\ref{app:variation}).
This forces a sum of squares to vanish in the limit.
Following the single cycle around the square yields approximately commuting products (Appendix~\ref{app:probes}) and ultimately the bases we need (Appendix~\ref{app:diagonal}).
The estimates must be uniform in dimension, since the blocks may grow along the sequence. 

This establishes Lemma~\ref{edge} and hence the two-row entropy inequality of Theorem~\ref{matrix}.
Applying this inequality to the two ensembles constructed from the same purification, as described above, completes the proof of Theorem~\ref{main}.
\hfill $\square$

%
\section{Entanglement cost of a channel}\label{sec:cost}
Suppose Alice and Bob wish to simulate a quantum channel $\N:A\to B$.
Alice receives the input $A$, which may be correlated with an external reference $R$, and must deliver the output $B$ to Bob, preserving all correlations with $R$ that would survive a use of $\N$.
She could simply teleport the input to Bob~\cite{Teleport} and let him apply the channel locally.
This may be unnecessarily costly if the channel itself destroys much of the entanglement between input and reference. 

This observation suggests testing the channel with one half of a pure entangled state.
For an input state $\rho$ on $A$, let $\psi^\rho_{RA}$ be any purification with $R\simeq A$, and let $\id_R$ denote the identity channel on the reference.
We quantify the surviving entanglement by $f_\N(\rho)$ and maximize it over inputs to obtain the entanglement of formation of the channel~\cite{Berta,WinterYang},
\begin{align}
 f_\N(\rho)&=\EF(R:B)_{(\id_R\otimes\N)(\psi^\rho)},\\
 F(\N)&=\max_{\rho} f_\N(\rho).
 \label{eq:F}
\end{align}
The value of $f_\N(\rho)$ is independent of the purification, since purifications are related by a local isometry on the reference.
In particular, for $d_A=\dim A$, the maximally mixed input $\rho=I_A/d_A$ can be purified by the maximally entangled state $\Phi_{d_A}=\ket{\Phi_{d_A}}\!\bra{\Phi_{d_A}}$, where
$\ket{\Phi_{d_A}}=d_A^{-1/2}\sum_{j=0}^{d_A-1}\ket{j}_R\ket{j}_A$.
The joint output in this case is the normalized Choi state $J_\N=(\id_R\otimes\N)(\Phi_{d_A})$~\cite{Choi}.
We will see that this natural choice of input need not be optimal, as the entanglement of formation of the Choi state can be strictly smaller than $F(\N)$.

The cost of simulation could in principle depend on when the inputs become available.
In a parallel simulation all $n$ inputs are supplied together, whereas in a sequential simulation each output must be delivered before the next input arrives. A tester with quantum memory may thus choose the next input on the basis of all previous outputs~\cite{Wilde}.
We denote by $\Epar$ and $\Eseq$ the infima of the asymptotic rates of Bell pairs per use consumed under LOCC in these two settings, requiring the worst-case error to vanish (Appendix~\ref{app:seq}).

\begin{theorem}[Channel simulation]\label{thm:cost}
If either the input or the output of $\N$ is a qubit, then
\begin{equation}
 \Epar(\N)=\Eseq(\N)=F(\N) .
 \label{eq:sim}
\end{equation}
For every finite-dimensional channel $\M$,
\begin{align}
 F(\N\otimes\M)&=F(\N)+F(\M),\\
 \Epar(\N\otimes\M)&=F(\N)+\Epar(\M).
\end{align}
\end{theorem}

When the output is a qubit, we can evaluate this cost to any prescribed accuracy without a separate search over input states.
A single semidefinite program gives the error bound in Eq.~\eqref{eq:accuracy} (Appendix~\ref{app:finite}).

We prove Theorem~\ref{thm:cost} in the following two subsections.
We first establish the converse and the additivity relations for product channels, and then show how Alice and Bob can attain the same entanglement cost in a sequential simulation as in a parallel one.

\subsection{The converse and product channels}
The reason $F(\N)$ is a lower bound is that Alice can prepare the test state $\psi^\rho_{RA}$ locally and send $A$ through the simulator.
For a maximizing $\rho$, each use should leave Alice and Bob sharing a state that costs $F(\N)$ ebits per copy by Theorem~\ref{main}, since either $R$ or $B$ is a qubit.
Repeating this test would turn any cheaper simulation into a protocol for preparing many copies of that state below its entanglement cost.

To see why $F$ is subadditive for arbitrary channels~\cite{WinterYang}, take a pure input on $RAX$ and apply $\M:X\to Y$ first.
Choose an optimal pure-state ensemble for the resulting state across $RA:Y$.
Within each member of this ensemble apply $\N:A\to B$ and choose an optimal ensemble across $RY:B$.
We have now constructed a pure-state decomposition of the joint output on $RBY$.

Subadditivity bounds the average entropy of $BY$ in this decomposition by the sum of the average entropies of $B$ and $Y$.
The former is bounded by $F(\N)$ because $RY$ serves as a reference for $A$ in each member of the first ensemble.
The latter is bounded by $F(\M)$ because refining the first ensemble leaves its conditional states on $Y$ unchanged on average, and entropy is concave.
Hence $F(\N\otimes\M)\le F(\N)+F(\M)$.
Applying Theorem~\ref{main} to the product of the two maximizing output states gives the reverse inequality when $\N$ has a qubit input or output.
Iteration and the parallel simulation theorem~\cite{Berta}
\begin{equation}
 \Epar(\M)=\lim_{n\to\infty}\frac{F(\M^{\otimes n})}{n}
\end{equation}
give the asserted parallel cost of the product, including $\Epar(\N)=F(\N)$ when the partner is trivial.
It remains to show that $\N$ itself can be simulated sequentially at the same rate $F(\N)$.

\subsection{How to produce the next output on demand}
Suppose Alice and Bob could prepare a supply of identical pure entangled pairs before the first call, and use one pair each time an input arrives.
For a channel between two qubits, Fang~\cite{Fang} showed how to do precisely this.
The starting point is an optimal ensemble of the Choi state in which, by Wootters' construction, all members have the same Schmidt coefficients.
A pure pair with these coefficients suffices to simulate one use of the channel exactly.

To see why, write the Choi ensemble with probabilities $p_i$ and Schmidt decompositions $\sum_{k=0}^1\sqrt{\lambda_k}\ket{a_{ik}}\ket{b_{ik}}$, where the Schmidt probabilities $\lambda_k$ are independent of $i$.
If $\lambda_0\ne\lambda_1$, the maximally mixed reference marginal and orthonormality imply
$\sum_i p_i\proj{a_{ik}}=I/2$ for each $k$.
Starting with $\sum_k\sqrt{\lambda_k}\ket{k,k}$, Alice measures the input and her half with bras
\begin{equation}
 \sqrt{p_i}\sum_{k=0}^1 z^k\bra{\overline{a_{ik}}}\bra{k},
 \qquad z\in\{+1,-1\}.
\end{equation}
Here the bar denotes complex conjugation in the basis defining $\Phi_2$.
Summing over the two signs cancels the cross terms and the marginal identity gives completeness.
Alice communicates $(i,z)$ to Bob, who maps $\ket{k}$ to $z^k\ket{b_{ik}}$ by a local unitary.
On half a maximally entangled input, each outcome produces the $i$th Choi vector with weight $p_i/2$.
This proves equality of the channels.
When $\lambda_0=\lambda_1$ one can teleport the input.
Preparing a supply of these pairs by entanglement dilution and using the Choi state for the converse gives
\begin{equation}
 \Eseq(\N)=\Epar(\N)=\mathcal W(C_{J_\N})
 \quad (2\to 2).
\end{equation}

Beyond two qubits, we can no longer count on a common Schmidt spectrum, and even the maximally entangled test input can be suboptimal (Sec.~\ref{sec:loss}).
So how can Alice and Bob decide in advance which resource to prepare?
It turns out they can instead prepare a common reserve of entanglement and draw a different amount at each call.
If two components of a superposition cost different amounts to transmit, the amount left in the reserve could reveal which component was sent, destroying the coherence between them~\cite{Embezzle,HarrowSpread,QRST,Battery}.
Over many calls even a small difference in the mean consumption could accumulate, particularly when the next input depends on earlier outputs.

\begin{lemma}[Sequential upper bound]\label{lem:causal}
Every finite-dimensional quantum channel satisfies
\begin{equation}
 \Epar(\N)\le\Eseq(\N)\le F(\N).
\end{equation}
One-way classical communication suffices for the upper bound.
\end{lemma}

We arrange for the amount of entanglement consumed in a single call to fluctuate about the \emph{same mean} for every input.
Consider first what Alice needs to send.
Alice first realizes the channel locally as a quantum instrument with Kraus representation $\N(\rho)=\sum_i K_i\rho K_i^\dagger$ and tells Bob the outcome $i$.
She still has to transfer the resulting quantum register to Bob without disturbing its correlations with the reference.

The key idea is to allow different basis vectors of the register to be transmitted at different entanglement costs.
We refer to the amount of entanglement assigned to each basis vector as its \emph{length}, measured in ebits.
As we explain below, these lengths determine how much entanglement is drawn from a shared reserve, without Alice ever measuring which basis vector she is sending.
For a coherent transmission to be possible, it suffices that the lengths satisfy the Kraft inequality $ \sum_j 2^{-\ell_j}\le 1$ (Appendix~\ref{app:seq}).

To each outcome $i$ we associate a full-rank density matrix $\beta_i$ on the register.
In its eigenbasis, we assign to the $j$th eigenvector, with eigenvalue $b_{ij}$, the length $\ell_{ij}=-\log_2 b_{ij}$.
The normalization of $\beta_i$ ensures that the Kraft inequality holds with equality.
For input $\rho$ the mean length is $\Tr(\rho H)$, where
\begin{equation}
 H=\sum_i K_i^\dagger(-\log_2\beta_i)K_i .
\end{equation}
For a fixed input, minimizing the cross entropy over the $\beta_i$ gives the mean output entropy conditioned on $i$, in the limit if necessary.
Varying the Kraus representation then realizes every pure-state decomposition of the joint output with the reference~\cite{HJW}.
Hence the infimum of $\Tr(\rho H)$ over both choices is $f_\N(\rho)$, which is therefore concave in $\rho$.
Since randomizing between instruments makes the set of possible $H$ convex, the minimax theorem~\cite{Sion} gives a single choice with $H\le\lambda I_A$ for any $\lambda>F(\N)$.

We have thus bounded the mean entanglement consumption by $\lambda$ for every input.
For our purposes, however, we would like this mean to be exactly the same for all inputs.
The idea is to compensate for any saving by occasionally spending more entanglement.
With probability $1-p$ Alice and Bob follow the protocol just described.
With a small probability $p$, Alice instead transmits the original input to Bob, who applies the channel locally.
Both alternatives realize the same channel in the limit of perfect transmission.

To see how much entanglement to allocate to the second alternative, consider an eigenvector $\ket{j}$ of $H$ with eigenvalue $h_j$.
In the first alternative, transmitting this input costs $h_j$ ebits on average, leaving a saving of $\lambda-h_j$ relative to our common upper bound.
In the second alternative, we start from the uniform cost $\log_2 d_A$ of teleporting the input and increase it by just enough to compensate for this saving.
We therefore assign to $\ket{j}$ the length
\begin{equation}
 \ell_{*j}=\log_2 d_A+\frac{1-p}{p}(\lambda-h_j).
\end{equation}
Since $h_j\le\lambda$, every length is at least $\log_2 d_A$, and the Kraft inequality is automatically satisfied.
By construction,
\begin{equation}
 (1-p)h_j+p\ell_{*j}
 =(1-p)\lambda+p\log_2 d_A
\end{equation}
is independent of $j$.
The combined mean consumption is therefore the same for every input, including inputs entangled with a reference, and can be made arbitrarily close to $F(\N)$ by taking $p$ sufficiently small and $\lambda$ sufficiently close to $F(\N)$.

If the reserve held a definite number of Bell pairs, the amount left would record exactly how much Alice and Bob had spent.
They therefore store the entanglement in a broad, coherent superposition of levels, forming a finite entanglement battery.
Each level corresponds to a different amount of entanglement.
Sending a basis vector shifts the battery down by its assigned length, up to rounding.
With a smooth choice of amplitudes, small shifts leave the battery in nearly indistinguishable states.
Let $Q_r$ be the positive operator such that $\Tr(\rho Q_r)$ is the weight of a shift by $r$ grid steps, and let $c$ be the common mean shift.
The rounding rule preserves the identities
\[
 \sum_r Q_r=I_A,\qquad \sum_r rQ_r=cI_A .
\]
These identities explain why it was worth making the mean independent of the input.
In comparing the actual battery with a smooth profile translated by $c$ steps per call, the first-order correction to the overlap is proportional to $\sum_r(c-r)Q_r$ and hence vanishes.
As shown in Appendix~\ref{app:seq}, the loss of overlap after $n$ calls is only $O(n/L^2)$ for a profile of width $L$ grid steps, uniformly over adaptive testers.
For fixed mesh spacing, the trace-distance error is then $O(\sqrt n/L)$ and the extra cost per use is $O((L+\log n)/n)$.
Choosing $\sqrt n\ll L\ll n$ makes both vanish.
Taking the mesh spacing and $p$ arbitrarily small and $\lambda$ arbitrarily close to $F(\N)$ proves Lemma~\ref{lem:causal} and completes the proof of Theorem~\ref{thm:cost}. \hfill $\square$

\section{Classical communication}\label{sec:capacity}

In simulating a channel we asked how much entanglement its output could retain with a reference.
We now ask how much classical information Alice can send to Bob through the channel without shared entanglement.
She may encode a message across many uses of $\N$, and Bob may measure all the outputs collectively.
The coding theorem~\cite{Holevo,SW} gives
\begin{equation}
 C(\N)=\lim_{n\to\infty}\frac{\chi(\N^{\otimes n})}{n},
 \qquad \chi(\N)=\max_\rho\chi_\N(\rho),
\end{equation}
where $\chi_\N(\rho)$ is the largest Holevo information of the output ensemble for a given average input $\rho$.
By concavity of the entropy we can always refine the signal ensemble to pure states without decreasing this information.
Thus
\[
 \chi_\N(\rho)=S(\N(\rho))-
 \min_{\sum_i p_i\psi_i=\rho}\sum_i p_i S(\N(\psi_i)).
\]
The first term measures the uncertainty about the output before the signal label is revealed.
The second quantifies the least uncertainty that remains once we know the label.

The second term has a useful interpretation in terms of entanglement, due to Matsumoto, Shimono, and Winter~\cite{MSW}.
Let $V:A\to B\otimes E$ be a Stinespring isometry for $\N$, so $\N(\rho)=\Tr_E(V\rho V^\dagger)$.
Each pure input gives a pure state of $BE$, whose entanglement is precisely the output entropy.
Conversely, every pure-state decomposition of $V\rho V^\dagger$ is supported on the range of $V$ and can be pulled back to a decomposition of $\rho$.
Hence
\begin{equation}
 \chi_\N(\rho)=S(\N(\rho))-\EF(B:E)_{V\rho V^\dagger}.
 \label{eq:msw}
\end{equation}
The qubit in Theorem~\ref{main} can now be either the output or the environment.

\begin{theorem}[Classical capacity]\label{thm:cap}
Suppose $\N$ has a qubit output or admits a dilation with a qubit environment.
For every partner channel $\M$ and every joint input $\rho_{12}$,
\begin{equation}
 \chi_{\N\otimes\M}(\rho_{12})
 \le \chi_\N(\rho_1)+\chi_\M(\rho_2).
 \label{eq:chi}
\end{equation}
It follows that
\begin{align}
 \chi(\N\otimes\M)&=\chi(\N)+\chi(\M),\\
 C(\N\otimes\M)&=\chi(\N)+C(\M),\\
 C(\N)&=\chi(\N).
\end{align}
\end{theorem}
\begin{proof}
The first term of Eq.~\eqref{eq:msw} is subadditive on the two outputs.
The subtracted term is superadditive by Theorem~\ref{main} on the first output--environment pair.
This proves Eq.~\eqref{eq:chi}.
Independent signal ensembles attain the reverse inequality for product means.
Maximizing and then applying the result to one factor of $\N$ at a time proves the capacity statements.
\end{proof}

Entangling the signals across several uses therefore offers no gain in the rate, although Bob may still measure the outputs collectively.
Keeping the average input fixed in Eq.~\eqref{eq:chi} also allows us to impose a cost constraint.
For a cost observable $K$ and a budget $P\ge\lambda_{\min}(K)$, suppose that $\sum_{i=1}^n\Tr K\rho_i\le nP$, where $\rho_i$ is the $i$th marginal of the average code state.
Iterating Eq.~\eqref{eq:chi} and using concavity of $\chi_\N$ bounds the Holevo information of the block by $n\chi_\N(\sum_i\rho_i/n)$.
Independent coding with an admissible ensemble gives the constrained rate~\cite{HolevoShirokov}
\begin{equation}
 C(\N,P)=\max_{\Tr K\rho\le P}\chi_\N(\rho).
\end{equation}
At the minimum feasible budget, one simply restricts the input to the ground eigenspace of $K$.

The same argument gives additivity of the minimum output entropy under the hypotheses of Theorem~\ref{thm:cap}.
Indeed, for a pure joint input, the joint output entropy is the entanglement between the two outputs taken together and the two environments.
By Theorem~\ref{main} it is at least the sum of the values of $\EF$ for the two output--environment pairs.
Each value is in turn bounded below by the respective minimum output entropy, since every pure component lies in the range of the corresponding isometry.
Product inputs attaining the separate minima achieve equality.

Theorem~\ref{thm:cap} includes unital qubit channels~\cite{King}, amplitude damping and its finite-temperature generalization~\cite{Tang,FangGAD,OpenGAD}, and arbitrary qubit-to-qubit channels~\cite{Kitamura,Wu}.
For a qubit output it also covers the case of arbitrary input dimension left open in Sec.~6 of Ref.~\cite{Wu}.
A channel admits a qubit environment precisely when it can be represented by at most two Kraus operators.
This condition on the Kraus rank can hold even when both the input and the output have more than two levels.
%
\section{Closed formulas and examples}\label{sec:examples}

We first show how to evaluate the entanglement cost exactly for a family of mixed states whose rank can grow with the local dimension.
We then examine when a maximally entangled input is the most demanding one to simulate, and how the simulation cost relates to the capacity for transmitting classical information.

\subsection{Ladder states in arbitrary dimension}\label{sec:ladder}
Consider an array of $d$ levels at Bob's laboratory.
Each neighboring pair defines a different entangled state with Alice's qubit.
Adjacent pairs share a level, so a measurement identifying the pair may destroy entanglement.
This overlap makes the spectral ensemble a poor guide to the cost.

Label the $d$ levels by $0,\ldots,d-1$, and refer to the pair of levels $j-1,j$ as site $j$ of the ladder.
Put $n=d-1$ and define the isometry $V\ket j=\ket{v_j}$, $1\le j\le n$, by
\begin{align}
 \ket{v_j}&=\sqrt{p_j}\ket{0,j-1}+\sqrt{1-p_j}\ket{1,j},\\
 p_j&=a\ \text{for odd }j,\qquad p_j=b\ \text{for even }j .
\end{align}
Take $0<a,b<1$ for $d\ge4$.
For $d=3$ take $0<a\le b<1$.
The uniform-bias subspace has appeared in work on geometric entanglement~\cite{DA}.
We allow alternating biases as well as coherences between distinct sites.

\begin{figure}[tbp]
\includegraphics[width=\columnwidth]{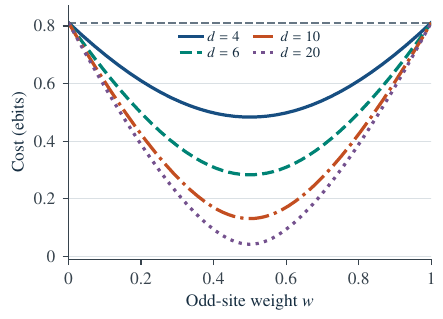}
\caption{Entanglement cost of the ladder states for $a=3/4$, $b=1/4$.
Each curve holds for every allowed $T$.
For $T=I$ the spectral ensemble of site states costs $H_2(1/4)$ at every weight (dashed gray line).
At $w=1/2$ the exact cost tends to zero with increasing $d$.}
\label{fig:ladder}
\end{figure}

How should we superpose the site states to make Alice's qubit as pure as possible?
The total weight on odd sites fixes its two populations, so we need only maximize the magnitude of its coherence.
Only neighboring sites contribute to this coherence, since only they share a level at Bob's end.
To collect these contributions, arrange the odd sites as rows and the even sites as columns of a matrix $M$.
Its only nonzero entries are
\begin{equation}
 M_{j,j+1}=s=\sqrt{(1-a)b},\quad
 M_{j,j-1}=t=\sqrt{(1-b)a}
\end{equation}
whenever the neighbor exists.
Let $K=\|M\|$ be the largest singular value of $M$ and take the positive unit singular vectors $u,v$ with $Mv=Ku$, $M^\top u=Kv$.
Let $w$ be the total probability assigned to odd sites.
For a given $0\le w\le1$, the singular vectors specify the magnitudes of the amplitudes that maximize the coherence.
We write these magnitudes as $r=r(w)$, with
\begin{equation}
 r_{\rm odd}=\sqrt w\,u,\qquad
 r_{\rm even}=\sqrt{1-w}\,v,\qquad D_w=\operatorname{diag}(r).
\end{equation}
For any $n\times n$ positive semidefinite Toeplitz matrix $T$ (that is, $T_{jk}$ depends only on $j-k$) with unit diagonal, define
\begin{equation}
 \rho(w,T)=V D_w T D_w V^\dagger .
 \label{eq:ladderstate}
\end{equation}
The case $T=I$ is an incoherent mixture of the $v_j$.
At the opposite extreme, a rank-one $T$ gives a pure superposition of the site states.
We will see that the cost is the same at these two extremes and for every $T$ in between.

\begin{theorem}[Ladder states]\label{thm:ladder}
Set $c_x=2\sqrt{x(1-x)}$ and $\zeta=(s^2+t^2-K^2)/(2st)$. Then, with $C_*(w)\ge0$,
\begin{align}
 C_*^2(w)&=c_a^2 w^2+c_b^2(1-w)^2
       +2\zeta c_a c_b w(1-w),\nonumber\\
 \EC(\rho(w,T))&=\EF(\rho(w,T))=\mathcal W(C_*(w)).
 \label{eq:ladder}
\end{align}
For $0<w<1$ there exists an optimal ensemble with the minimum possible number $\rank T$ of members, all of concurrence $C_*(w)$.
If $d$ is even, $\zeta=-\cos(2\pi/d)$.
In particular, for $b=1-a$ and even $d$,
\begin{equation}
 C_*^2(w)=4a(1-a)\left[\sin^2\frac{\pi}{d}
            +(2w-1)^2\cos^2\frac{\pi}{d}\right].
 \label{eq:ladderclosed}
\end{equation}
\end{theorem}

\begin{proof}
For $\ket\psi=Vx$ with $\|x\|=1$ put $q=\|x_{\rm odd}\|^2$.
The population of level zero of the qubit is $\alpha=aq+b(1-q)$.
Writing $|x|$ for the vector of entrywise moduli, we have
\begin{align}
 |(\psi_A)_{01}|
 &=\left|\sum_{j=1}^{n-1}\sqrt{(1-p_j)p_{j+1}}\,\bar x_j x_{j+1}\right|\nonumber\\
 &\le |x_{\rm odd}|^\top M|x_{\rm even}|
 \le K\sqrt{q(1-q)} .
\end{align}
It follows that the squared concurrence~\cite{Rungta} satisfies
\begin{equation}
 4\det\psi_A\ge4[\alpha(1-\alpha)-K^2q(1-q)]=C_*^2(q).
\end{equation}
Both inequalities are saturated by choosing the magnitudes along the two singular vectors and the same phase increment $\varphi$ between successive sites, namely
$x_j=r_j(q)e^{i(j-1)\varphi}$.

The symmetric adjacency matrix of the weighted path has off-diagonal blocks $M,M^\top$ after reordering the sites.
Its Perron eigenvector gives the positive singular vectors.
Its row sums are at most $s+t$ and strictly smaller at the ends, so $K<s+t$.
For $d\ge4$ we have $K\ge\max(s,t)>|s-t|$.
For $d=3$, $K=s$ and $t\le s$ suffice.
Thus $|\zeta|<1$ and $C_*(q)$ is the length of the vector
\begin{equation}
 q c_a(1,0)+(1-q)c_b(\zeta,\sqrt{1-\zeta^2}).
\end{equation}
It is strictly convex in $q$.
Since $\mathcal W$ is increasing and convex~\cite{Wootters}, the entropy is bounded below by a convex function of $q$.
Every pure decomposition stays on the ladder and has mean odd weight $w$.
Jensen's inequality gives the lower bound in Eq.~\eqref{eq:ladder}.

To see why this bound is attainable even for a mixed state, recall that a positive semidefinite Toeplitz matrix with unit diagonal has a finite phase representation~\cite{Toeplitz}
\begin{equation}
 T_{jk}=\sum_{h=1}^{\rank T}\lambda_h
       e^{i(j-k)\varphi_h},
 \qquad \lambda_h>0,\quad\sum_h\lambda_h=1 .
\end{equation}
Indeed, the shift from the first $n-1$ Gram vectors to the last $n-1$ preserves all inner products and extends to a unitary on their total span.
Its spectral resolution gives at most $\rank T$ phases, and rank requires at least that many.
This decomposition implements the saturating vectors above at $q=w$.
It also attains the convex roof of concurrence.
For $w=0,1$ the occupied sites have a common parity and every pure vector in their span has the same entanglement.
Theorem~\ref{main} turns the resulting entanglement of formation into the exact cost.

For even $d=2m+2$, $M^\top M$ is tridiagonal of order $m$ with diagonal $s^2+t^2$ and off-diagonal $st$.
Its largest eigenvalue is $s^2+t^2+2st\cos(2\pi/d)$, with normalized eigenvector $v_{2j}=2\sin(2\pi j/d)/\sqrt d$ for $j=1,\ldots,m$ in site notation.
This gives Eq.~\eqref{eq:ladderclosed}.
If $a=b$, the path is uniform and $K=2s\cos(\pi/d)$, so Eq.~\eqref{eq:ladderclosed} also holds for $a=b$ and arbitrary $d$.
\end{proof}

\begin{figure}[tbp]
\includegraphics[width=\columnwidth]{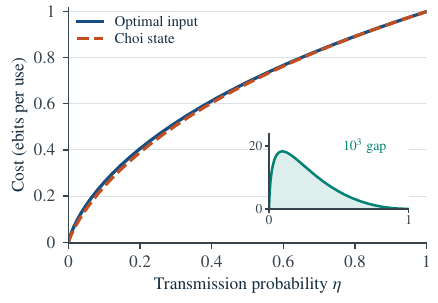}
\caption{A qubit-to-qutrit channel with a loss flag.
The cost for the optimal test input (solid) exceeds the entanglement cost of the Choi state (dashed) for $0<\eta<1$.
The inset shows their difference with a $10^3$ magnification factor.}
\label{fig:loss}
\end{figure}

The proof also reveals a special property of the family in Eq.~\eqref{eq:ladderstate}.
Among all states supported on the ladder with a given total weight $0<w<1$ on the odd sites, these are precisely the states with the smallest entanglement cost.
Indeed, strict convexity requires every member of an optimal ensemble attaining the lower bound to have the same odd weight $w$.
Equality in the singular-value estimate then fixes the magnitudes of its amplitudes, while equality in the triangle inequality requires a constant phase increment between successive sites.
The only remaining freedom is thus the choice of this phase increment, and averaging over it gives exactly the Toeplitz structure of Eq.~\eqref{eq:ladderstate}.
For $T\succ0$ the resulting state has rank $d-1$ and Bob's marginal has full rank $d$.

Figure~\ref{fig:ladder} illustrates how much entanglement can be saved by exploiting the freedom to choose a decomposition.
Consider the incoherent mixture of site states ($T=I$) with $a=3/4$ and $b=1/4$.
Preparing the individual site states according to their probabilities costs $H_2(1/4)$ ebits per copy, independently of $d$ and $w$.
An optimal preparation instead uses coherent superpositions of all sites, with $d-1$ equally spaced phase increments chosen with equal probabilities.
Averaging over these phases cancels all coherences between distinct sites and reproduces the desired mixture.
Remarkably, for equal weights on odd and even sites ($w=1/2$), the entanglement cost tends to zero as $d$ increases, even though the entanglement of each individual site state remains unchanged.

The ladder states also provide an instructive application of our results on classical communication.
To see the connection, regard the isometry $V$ as a Stinespring dilation of the channel
\begin{equation}
 \N(X)=\Tr_B VXV^\dagger,
\end{equation}
with Alice's qubit as the output and Bob's $d$-level system as the environment.
For a pure input, the output entropy is precisely the entanglement of the corresponding pure state on the ladder.
We can therefore use the superpositions constructed above to identify the inputs that minimize the output entropy.

For $b=1-a$, the convex lower bound on the output entropy is symmetric about $w=1/2$, so its minimum is $\mathcal W(C_*(1/2))$.
Consider two pure inputs with this weight and phase increments $0$ and $\pi$, respectively.
Both attain the minimum output entropy, while their outputs have opposite Bloch vectors and hence average to the maximally mixed state when chosen with equal probabilities.
This ensemble thus simultaneously maximizes the entropy of the average output and minimizes the average output entropy.
By Theorem~\ref{thm:cap}, the classical capacity is
\begin{equation}
 C(\N)=1-\mathcal W(C_*(1/2)).
\end{equation}
In particular, for the family illustrated in Fig.~\ref{fig:ladder}, the classical capacity approaches one bit per channel use as the dimension of the environment increases.

These channels can preserve entanglement with a reference, so the capacity formula goes beyond the entanglement-breaking case~\cite{HSR,ShorEB}.
Indeed, for $d\ge4$ and $a\ne b$, consider the unnormalized Choi matrix with the output factor written first.
After partial transposition on the output, the principal minor on $\ket{0,j},\ket{1,j+1}$ has determinant $p_j-p_{j+1}$, which is negative for one parity of $j$.

\subsection{A loss flag and a nonmaximally entangled test state}\label{sec:loss}

Here we explore whether a partially entangled input may be more demanding to simulate than a maximally entangled one.
Consider a channel that transmits $\ket0$ perfectly, while $\ket1$ is transmitted with probability $\eta\in[0,1]$ and otherwise gives rise to an orthogonal loss flag $\ket e$ at the qutrit output.
Writing $K_\eta=\operatorname{diag}(1,\sqrt\eta)$, we have
\begin{equation}
 \N_\eta(\rho)=K_\eta\rho K_\eta^\dagger
   \oplus(1-\eta)\rho_{11}\proj e .
\end{equation}

Suppose Alice prepares a purification of $\rho$ and sends the input qubit through the channel.
For $t=\rho_{00}$, the probability of transmission is $s=t+\eta(1-t)$.
Conditioned on transmission, the reference and the output share a pure state, whereas in the event of loss they are unentangled.
Bob can distinguish the two events locally without disturbing either state.
By convexity and monotonicity on average under LOCC, the entanglement of formation is therefore the average over the two events.
For $s>0$ this gives
\begin{equation}
 f_{\N_\eta}(\rho)=sS(K_\eta\rho K_\eta^\dagger/s)
 \le sH_2(t/s),
\end{equation}
where the inequality follows by dephasing the transmitted qubit and is saturated for diagonal inputs.
If $s=0$, the entanglement vanishes.

We are thus left with a simple trade-off.
Increasing the population of $\ket0$ makes transmission more likely, but too large a population leaves little entanglement with the reference.
For $\eta>0$, let $u=t/s$ be the population of $\ket0$ conditioned on transmission.
Differentiating the average entanglement gives
\begin{equation}
 \frac{\mathrm d}{\mathrm dt}\big[sH_2(u)\big]
 =-\log_2 u+\eta\log_2(1-u).
\end{equation}
As $t$ increases from zero to one, $u$ does likewise, so the derivative decreases from $+\infty$ to $-\infty$.
At the unique maximum, $-\log_2 u=-\eta\log_2(1-u)$.
Denoting this common value by $R_\eta$, we obtain
\begin{equation}
 2^{-R_\eta}+2^{-R_\eta/\eta}=1 .
 \label{eq:loss}
\end{equation}
Since $su=t$ and $s(1-u)=\eta(1-t)$, the maximum is $sH_2(u)=tR_\eta+(1-t)R_\eta=R_\eta$.
Theorem~\ref{thm:cost} then gives
\begin{equation}
 \Eseq(\N_\eta)=\Epar(\N_\eta)=R_\eta,
\end{equation}
where $R_0=0$ since complete loss of the $\ket1$ component destroys all entanglement with the reference.

A maximally entangled test state corresponds to $t=1/2$ and gives only $(1+\eta)H_2(1/(1+\eta))/2$.
For $0<\eta<1$ the derivative at this point is
\[
 \log_2\!\left[(1+\eta)^{1-\eta}\eta^\eta\right]<0
\]
by the weighted arithmetic--geometric mean inequality.
The optimal test therefore assigns \emph{more} weight to the lossy level, and the Choi state strictly underestimates the simulation cost (Fig.~\ref{fig:loss}).
For instance, at $\eta=1/2$ the optimal population of $\ket0$ is $1/\sqrt5$ and the cost is $\log_2[(1+\sqrt5)/2]$ ebits per use.

The optimality condition also tells us how to simulate the channel sequentially using the entanglement battery of Sec.~\ref{sec:cost}.
For $\eta>0$, in the transmission branch Alice assigns lengths $-\log_2 u=R_\eta$ and $-\log_2(1-u)=R_\eta/\eta$ to $\ket0$ and $\ket1$, respectively, using the optimal value of $u$.
In the loss branch, Alice announces the outcome and Bob prepares the flag locally at no entanglement cost.
For $0<\eta<1$, the second level is more expensive to transmit, but is transmitted less often.
The two effects compensate exactly, giving the same mean cost $R_\eta$ for every input.

The classical capacity remains one bit per use for all $\eta$.
Indeed, the two basis inputs always give perfectly distinguishable outputs, and the input dimension bounds the capacity from above.

\begin{figure*}[t]
\includegraphics[width=.93\textwidth]{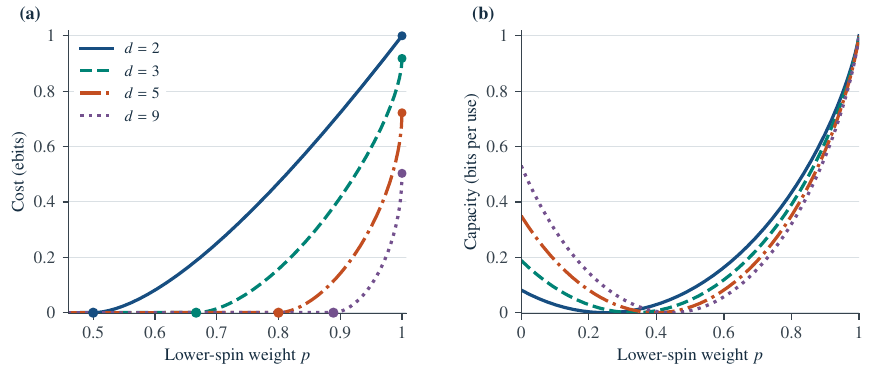}
\caption{Rotationally invariant states and their associated spin channels.
(a) The entanglement cost of $\omega_p$ coincides with both the parallel and the sequential simulation costs of $\N_{d,p}$.
The dots mark the thresholds $p=1-1/d$ above which the states are entangled.
(b) The unassisted classical capacity vanishes at $p=(d-1)/(2d)$, where the channel maps every input to a maximally mixed qubit.
At $p=1$ the channel transmits a classical bit perfectly for every $d$, while its simulation cost tends to zero as $d$ increases.}
\label{fig:spin}
\end{figure*}

\subsection{A qubit coupled to a spin}

In the preceding example, the two input levels play different roles.
We now consider a family of channels for which rotational symmetry makes a maximally entangled test state optimal.

Consider a spin $j\ge1/2$ of dimension $d=2j+1$ coupled to a spin $1/2$.
The two possible values of the total spin are $j\pm1/2$.
Denoting the projectors onto the corresponding subspaces by $\Pi_\pm$, we can write any rotationally invariant state as
\begin{equation}
 \omega_p=p\frac{\Pi_-}{d-1}+(1-p)\frac{\Pi_+}{d+1},
 \qquad 0\le p\le1 .
\end{equation}
Manne and Caves~\cite{Manne} evaluated the entanglement of formation of these states using symmetry reduction~\cite{Vollbrecht}.
By Theorem~\ref{main}, their formula gives the exact entanglement cost,
\begin{equation}
 \EC(\omega_p)=H_2\!\left(
 \frac{[\sqrt p-\sqrt{(d-1)(1-p)}]_+^2}{d}\right).
 \label{eq:spin}
\end{equation}

To see how the same states arise in channel simulation, suppose we wish to encode the polarization of the spin in the Bloch vector of a qubit.
Let $\bm J=(J_x,J_y,J_z)$ denote the angular momentum operators in units of $\hbar$ and write $\langle\bm J\rangle_\rho=\Tr(\rho\bm J)$.
Consider the channel
\begin{align}
 \N_{d,p}(\rho)&=\tfrac12\left[I+
   \frac{\kappa}{j}\langle\bm J\rangle_\rho\cdot\bm\sigma\right],\\
 \kappa&=\frac{2dp-(d-1)}{d+1}.
\end{align}
Its normalized Choi state is
\[
 J_{\N_{d,p}}=\frac{1}{2d}\left[I+
 \frac{\kappa}{j}\sum_{k=x,y,z}J_k^\top\otimes\sigma_k\right].
\]
In the standard spin basis, a rotation by $\pi$ about the $y$ axis applied to the reference transforms each $J_k^\top$ into $-J_k$.
Using $\Pi_-=(jI-\sum_k J_k\otimes\sigma_k)/d$, we see that this rotation transforms $J_{\N_{d,p}}$ into $\omega_p$, which also proves complete positivity.

Why is this test optimal?
Rotating the input simply rotates the output qubit, leaving $f_{\N_{d,p}}$ unchanged.
Averaging over all rotations gives $I/d$ by irreducibility of the spin-$j$ representation.
Since $f_{\N_{d,p}}$ is concave, this averaging can only increase its value.
The maximum is therefore attained by the maximally mixed input, purified by a maximally entangled state.

For classical communication, the output Bloch vector has length at most $|\kappa|$, since $|\langle\bm J\rangle_\rho|\le j$.
Two spin coherent states pointing in opposite directions attain this bound and, with equal probabilities, give a maximally mixed average output.
They thus minimize the individual output entropies while maximizing the entropy of the average output.
Theorems~\ref{thm:cost} and~\ref{thm:cap} give
\begin{align}
 \Epar(\N_{d,p})=\Eseq(\N_{d,p})&=\EC(\omega_p),\\
 C(\N_{d,p})&=1-H_2((1+|\kappa|)/2).
\end{align}
Figure~\ref{fig:spin} illustrates how differently the two rates can behave.
At $p=1$ the channel transmits one classical bit perfectly, yet its simulation costs only $H_2(1/d)$ ebits per use.

\subsection{Reading the environment of a Pauli channel}

In our last example, a qubit undergoes a random Pauli error and Bob receives the environment.
If Bob simply reads which error occurred, he learns nothing about the input, since the error probabilities are independent of it.
How much information can he recover by exploiting the coherences between the different error labels?

Let $\sigma_0=I$ and $(\sigma_1,\sigma_2,\sigma_3)=(\sigma_x,\sigma_y,\sigma_z)$.
For a probability distribution $q=(q_0,q_1,q_2,q_3)$, consider the isometry
\begin{equation}
 V\ket\psi=\sum_{i=0}^3\sqrt{q_i}\,\sigma_i\ket\psi\ket i .
\end{equation}
The first output defines the Pauli channel $\mathcal P$, while the second defines its complement $\mathcal P^c$.
The latter has up to four output levels, but both its input and its environment are qubits.
We can therefore determine both its simulation cost and its classical capacity.

By Eq.~\eqref{eq:msw}, the entanglement of formation of $V\rho V^\dagger$ enters the Holevo information of $\mathcal P^c$ at fixed average input $\rho$.
To evaluate it, write $\rho=(I+r\cdot\bm\sigma)/2$.
The Pauli channel maps the Bloch vector $r$ to $Dr$, where $D$ is diagonal with entries $D_{kk}=2(q_0+q_k)-1$ for $k=1,2,3$.
Let $m=\|D\|=\max_k|D_{kk}|$.
The result of Hellmund and Uhlmann~\cite{Hellmund} for unital qubit maps, together with Theorem~\ref{main}, gives
\begin{equation}
 \EC(V\rho V^\dagger)=
 \mathcal W\!\left(\sqrt{1-m^2+r^\top(m^2I-D^\top D)r}\right).
 \label{eq:pauli}
\end{equation}

There is a simple geometric way to see why this formula holds.
On the Bloch sphere, the square root in Eq.~\eqref{eq:pauli} reduces to $\sqrt{1-|Dr|^2}$, the concurrence of the pure state shared by the two outputs.
Throughout the Bloch ball it is a convex function of $r$, being the norm of the vector
\[
 \left(\sqrt{1-m^2},(m^2I-D^\top D)^{1/2}r\right).
\]
Moreover, it is constant along any chord parallel to an axis on which $|D_{kk}|=m$.
For an interior point $r$, the two endpoints of such a chord therefore give a decomposition into pure states of equal concurrence.
Since $\mathcal W$ is increasing and convex, this decomposition attains the convex lower bound on the average entanglement.

It remains to identify the optimal input for each task.
Conjugating the input by a Pauli matrix changes only the signs of some of the environment basis vectors.
Both $f_{\mathcal P^c}$ and $\chi_{\mathcal P^c}$ are therefore invariant under these conjugations.
Since both functions are concave, averaging over the four Pauli operators shows that $I/2$ maximizes both.

At this input, the same entanglement enters the two rates.
Indeed, moving each Pauli operator to the reference side of a maximally entangled pair replaces $\sigma_i$ by $\sigma_i^\top$.
Only $\sigma_y$ changes sign, which can be undone by a local phase flip on $\ket2$ of the second output.
The normalized Choi state of $\mathcal P^c$ is thus locally equivalent to $V(I/2)V^\dagger$.
Since $\mathcal P^c(I/2)=\operatorname{diag}(q)$, Eqs.~\eqref{eq:msw} and~\eqref{eq:pauli} together with Theorems~\ref{thm:cost} and~\ref{thm:cap} yield
\begin{align}
 \Eseq(\mathcal P^c)=\Epar(\mathcal P^c)&=H_2((1+m)/2),\\
 C(\mathcal P^c)&=H(q)-H_2((1+m)/2),
\end{align}
where $H(q)$ is the Shannon entropy of the Pauli error distribution.
Thus the simulation cost and the classical capacity of the complementary channel sum to the entropy of the errors.

\section{Joint preparation at fixed error}\label{sec:fixed}

Suppose Alice and Bob have exactly $\lceil n\EF(\rho)\rceil$ Bell pairs to prepare $\rho^{\otimes n}$.
How well can they do?
For a pure state with two unequal nonzero Schmidt probabilities, the optimal squared fidelity tends to one half~\cite{DattaLeditzky,DattaCorrection,KumagaiHayashi}.
We show that the same holds for every entangled full-rank qubit--qudit state, yet for some states of lower rank Alice and Bob can do strictly better.

Additivity tells us that the least \emph{average} entanglement of a decomposition of the block is $n\EF(\rho)$.
With a fixed supply of Bell pairs, however, it matters how often the supply falls short and how well Alice and Bob can approximate the state when it does.
We can equally well fix the desired fidelity and ask how many Bell pairs are needed.
Write $\mathcal F_M(\sigma)$ for the maximum of the squared fidelity $\|\sqrt{\sigma}\sqrt{\omega}\|_1^2$ over states $\omega$ obtainable from the maximally entangled state $\Phi_M$ by LOCC.
For a fixed infidelity $0<\eps<1$ we define
\begin{equation}
 m_n^\eps=\min\{\log_2 M:\mathcal F_M(\rho^{\otimes n})\ge1-\eps\}.
 \label{eq:fixedcost}
\end{equation}
Rounding this number up gives the cost in Bell pairs.

Starting from $\Phi_M$, Alice and Bob can prepare any pure state of Schmidt rank at most $M$.
To approximate a pure state $\psi$ of higher rank, they retain its $M$ largest Schmidt probabilities and renormalize.
Let $K_M(\psi)$ be the sum of the retained probabilities, equal to one if no truncation is needed.
For a mixed target we may choose the decomposition that retains the most weight on average~\cite{BuscemiDatta,TheurerFangGour},
\begin{equation}
 \mathcal F_M(\sigma)
 =\max_{\sum_j p_j\psi_j=\sigma}\sum_jp_j K_M(\psi_j).
 \label{eq:fixedroof}
\end{equation}
We want to isolate the advantage of choosing this decomposition jointly.
For comparison, let $m_{n,\mathrm{ind}}^\eps$ be the cost when we restrict the ensemble of $\rho^{\otimes n}$ in Eq.~\eqref{eq:fixedroof} to a product of single-copy ensembles.
Alice and Bob may choose a different ensemble of $\rho$ for each copy and each $n$.
In both cases they may truncate the Schmidt decomposition of the entire block at once and adjust the probabilities of the retained states.

To see where fluctuations enter, suppose Alice and Bob use the same optimal ensemble $\{p_j,\psi_j\}$ of Eq.~\eqref{eq:roof} for each copy.
Let $\{\lambda_{j,k}\}_k$ denote the nonzero eigenvalues of $\psi_{j,A}$, listed with multiplicity.
First draw $j$ with probability $p_j$ and then, conditional on $j$, draw $k$ with probability $\lambda_{j,k}$.
The resulting random variable $Z=-\log_2\lambda_{j,k}$ has mean $E=\EF(\rho)$.
Its variance includes fluctuations both within a pure state and from one ensemble member to the next.

For a product of pure states the Schmidt probabilities multiply, so their negative logarithms add.
Truncation to rank $M$ retains every probability of size at least $1/M$, while probabilities much smaller than $1/M$ contribute little to the retained weight.
The relevant question is therefore how often the sum of $n$ independent copies of $Z$ falls below $\log_2 M$.
At order $\sqrt n$ the variance of $Z$ comes into play, and even ensembles with the same optimal mean can have different variances.
We write $V_-$ and $V_+$ for the smallest and largest such variances, and $\Phi_{\rm G}$ for the standard normal distribution function.

\begin{theorem}[Preparation at fixed error]\label{thm:fixed}
For any qubit--qudit state $\rho$ and any fixed $0<\eps<1$, $m_n^\eps/n\to E$.
At any fixed rate below $E$ the optimal squared fidelity decays exponentially.
If $\rho$ has full rank, then $V_-=V_+=V$ and
\begin{equation}
 m_n^\eps=nE+\sqrt{nV}\,\Phi_{\rm G}^{-1}(1-\eps)+o(\sqrt n).
 \label{eq:fixedgauss}
\end{equation}
Whenever $V_-<V_+$, for every $0<\eps<1$,
\begin{equation}
 \liminf_{n\to\infty}
 \frac{m_{n,\mathrm{ind}}^\eps-m_n^\eps}{\sqrt n}>0.
 \label{eq:fixedgain}
\end{equation}
Such states exist already in dimension $2\times8$.
\end{theorem}
The proof of Theorem~\ref{thm:fixed} is given in Appendices~\ref{app:fixed} and~\ref{app:fixedexample}.
In the following, we explain why the rank of the target state plays a role at second order and how Alice and Bob can exploit the freedom to choose a joint decomposition to reduce their entanglement expenditure.
We then discuss the implications of these results for the simulation of quantum channels.

\subsection{The role of the rank of the target state}

At first sight, it may seem surprising that the variance of $Z$ should be determined by the state $\rho$ alone.
After all, a mixed state generally admits infinitely many pure-state decompositions, and even the requirement of minimizing the average entanglement need not single out a unique one.
What constrains the fluctuations in an optimal decomposition?

The key observation is that, for a full-rank state $\rho$, the convexity of the entanglement of formation guarantees the existence of a Hermitian operator $W$ such that
\begin{equation}
 \Tr(W\sigma)\le\EF(\sigma),\qquad
 \Tr(W\rho)=\EF(\rho)
\end{equation}
for every state $\sigma$ on the same bipartite system.
Geometrically, the expectation value of $W$ defines a supporting hyperplane to the graph of $\EF$ at $\rho$.
Moreover, the bound must be saturated by every pure state appearing with nonzero probability in any optimal decomposition of $\rho$, since otherwise it would be strict upon averaging.

As we show in Appendix~\ref{app:fixed}, varying each of these pure states around the point of contact reveals a stronger property.
The first two moments of $W$ in $\psi_j$ coincide with those of the random variable $Z$ conditional on $j$.
Averaging over the ensemble therefore gives
\begin{equation}
 \operatorname{Var}Z=\Tr(\rho W^2)-[\Tr(\rho W)]^2.
\end{equation}
The right-hand side is independent of the choice of optimal ensemble, which explains why $V_-=V_+$ at full rank.

The same observable allows us to compare independent and joint preparations.
Indeed, by strong superadditivity, the sum of the observables $W$ acting on the individual copies provides a lower bound on the entanglement of formation of an arbitrary state of the whole block.
On the target state $\rho^{\otimes n}$, the measurement statistics of this sum are those of $n$ independent, identically distributed random variables.
This allows us to derive an upper bound on the fidelity attainable by any preparation with a given supply of Bell pairs.
At full rank, this bound agrees to second order with the fidelity achievable using independent decompositions.

What changes when $\rho$ has a nontrivial kernel?
We can still construct a supporting hyperplane by restricting the optimization to the support of $\rho$.
However, the argument fixing the second moment now applies only to variations within that support.
As a result, different optimal ensembles may have different variances, even though they necessarily have the same mean entanglement.

Appendix~\ref{app:fixedexample} provides an explicit example of a rank-four qubit--qudit state with two such optimal ensembles.
In one ensemble the entanglement takes two distinct values, while in the other every pure state has exactly the same entanglement.
Interestingly, it is the latter ensemble that has the larger variance of $Z$.
This illustrates the importance of accounting for fluctuations both within each pure state and across the members of the ensemble.

\subsection{How a joint decomposition can save entanglement}

Suppose now that Alice and Bob have a choice between two optimal ensembles with different variances.
Which of the two should they use?
In the Gaussian limit, the answer depends on the number of Bell pairs at their disposal.
If their budget exceeds the mean cost $nE$, smaller fluctuations are preferable, since they make it less likely that Alice and Bob will run short of entanglement.
Conversely, if their budget falls below $nE$, larger fluctuations give them a better chance of completing the preparation within the available budget.

When choosing a decomposition independently for each copy, Alice and Bob must commit to their choice of ensembles in advance.
A joint decomposition gives them additional freedom.
The idea is to identify a component of the fluctuations common to the two ensembles and to exploit the fact that the remaining fluctuations have different variances.
For the part of the decomposition in which the common fluctuation leaves a surplus of entanglement, we use the ensemble with smaller variance.
For the complementary part, in which it leaves a shortfall, we use the ensemble with larger variance.

Crucially, Alice and Bob need no advance knowledge of the fluctuations.
As shown in Appendix~\ref{app:fixed}, the two choices can be incorporated into a single pure-state decomposition of $\rho^{\otimes n}$.
The resulting fidelity is asymptotically strictly higher than that attainable with any independent choice of ensembles at the same second-order rate.

The advantage is particularly transparent if Alice and Bob start with $\lceil nE\rceil$ Bell pairs.
For the state constructed in Appendix~\ref{app:fixedexample}, the optimal squared fidelity obtainable with independent decompositions tends to one half.
A joint decomposition achieves a squared fidelity strictly above one half in the limit, and retains this advantage even if we remove $c\sqrt n$ Bell pairs for a sufficiently small constant $c>0$.
This also shows that the Gaussian expansion in Eq.~\eqref{eq:fixedgauss} cannot hold for all qubit--qudit states, since at $\eps=1/2$ the Gaussian correction vanishes irrespective of the variance.

\subsection{Consequences for channel simulation}

Theorem~\ref{thm:fixed} also allows us to strengthen our results on channel simulation.
In Sec.~\ref{sec:cost} we determined the minimum entanglement cost per channel use when the simulation error is required to vanish asymptotically.
What happens if Alice and Bob attempt to simulate the channel at a lower rate?

Consider a channel $\N$ with a qubit input or output.
Alice prepares $n$ copies of a purification attaining the maximum in Eq.~\eqref{eq:F} and sends the input systems through the simulator.
An ideal channel would leave Alice and Bob sharing $n$ copies of a state with entanglement of formation $F(\N)$ per copy.
By Theorem~\ref{thm:fixed}, at any rate below $F(\N)$ the squared fidelity with this target state decays exponentially.
The fidelity bounds on trace distance~\cite{FuchsGraaf} then imply that the worst-case simulation error defined in Appendix~\ref{app:seq} approaches one exponentially fast.
We thus obtain a strong converse for both parallel and sequential channel simulation.

For a channel between two qubits with a full-rank Choi state $J_\N$, we can go further and determine the second-order correction to the simulation cost.
Suppose we require a squared fidelity of at least $1-\eps$ between the ideal and simulated final states for every allowed tester.
Then the minimum number of Bell pairs required to simulate $n$ uses of the channel, in either the parallel or the sequential setting, is given by Eq.~\eqref{eq:fixedgauss} with $\rho=J_\N$.

To see this, feeding halves of Bell pairs through the simulator reduces the problem to preparing $n$ copies of the Choi state, giving the lower bound.
For the matching upper bound, recall that all members of an optimal pure-state ensemble of a two-qubit state have the same Schmidt probabilities, by Wootters' formula~\cite{Wootters} and the strict convexity of $\mathcal W$.
The pure entangled resource used in Fang's simulation protocol~\cite{Fang} therefore has the same mean entanglement $E$ and variance $V$ as the Choi state.
Alice and Bob can prepare $n$ copies of this resource by entanglement dilution at the cost given by Eq.~\eqref{eq:fixedgauss}~\cite{DattaLeditzky,DattaCorrection,KumagaiHayashi} and subsequently consume one copy per channel use.
Even in the presence of an adaptive tester, the entire simulation experiment defines a quantum channel acting on the initial resource.
Monotonicity of the fidelity under quantum channels therefore guarantees that the simulation meets the required accuracy.

\section{Discussion}

In this paper we addressed a fundamental question at the heart of quantum information theory: how much entanglement can Alice and Bob save by preparing many copies of a mixed state jointly?
We have shown that, whenever one of the two parties holds a qubit, no such saving is possible in the asymptotic rate.
The entanglement cost of every qubit--qudit state coincides with its entanglement of formation, irrespective of the dimension of the qudit or the rank of the state.
This extends the recent results for Bell-diagonal states~\cite{FangDepol} and arbitrary two-qubit states~\cite{Dong,Lin} to all finite dimensions of the second subsystem.
An operational quantity whose evaluation in general requires an optimization over arbitrarily many copies~\cite{Bennett,Hayden} is thus determined entirely by the pure-state decompositions of a single copy.
This holds even for entangled states with positive partial transpose~\cite{Horodecki}, from which no entanglement can be distilled~\cite{Horodecki98}.

The key to this result is the \emph{strong superadditivity} of the entanglement of formation established in Theorem~\ref{main}.
Even when a qubit--qudit pair is correlated with an arbitrary second pair of systems, the entanglement of formation across the two laboratories is at least the sum of its values for the individual pairs.
In particular, if Alice and Bob wish to prepare two independent states, only one of which is required to be a qubit--qudit state, they can do so at the optimal asymptotic rate by preparing them separately.

The picture becomes considerably richer when we ask how many Bell pairs are needed to prepare a large but finite number $n$ of copies with a prescribed accuracy~\cite{BuscemiDatta,TheurerFangGour}.
Although the asymptotic cost per copy is unchanged by allowing a fixed error, and the fidelity decays exponentially at any rate below this cost, joint preparation can offer an advantage at second order.
For full-rank states we have determined the Gaussian correction to the entanglement cost, extending the familiar second-order analysis of pure-state entanglement dilution~\cite{DattaLeditzky,DattaCorrection,KumagaiHayashi}, and shown that independent decompositions remain optimal to this order.
For states of lower rank, however, different optimal decompositions can exhibit different entanglement fluctuations.
We have shown how to exploit this freedom to save at least $c\sqrt n$ Bell pairs for some $c>0$, despite the exact additivity of the entanglement of formation.
Determining the optimal second-order correction for arbitrary qubit--qudit states remains an open problem.

How far can these results be extended beyond qubits?
The geometry of the qubit enters our proof in two distinct ways.
First, compressing a matrix with two rows of blocks in the sense of Audenaert~\cite{Audenaert} gives rise to a real qubit state, specified by just two independent coordinates.
This allows us to reduce the problem to the geometry of a triangle in the Bloch disk, irrespective of the dimension of the other subsystem.
Second, upon reducing the problem to an edge of this triangle, the remaining four blocks form a single cycle of matrix products.
Already for three rows, several such products would have to be controlled in a common basis.
It would be interesting to understand whether these obstacles can be overcome, even in the simplest case of two qutrits.

Our results also illustrate how the same entanglement inequality governs two fundamental tasks in quantum communication, reflecting the close connection between additivity questions for states and channels~\cite{MSW,Shor}.
When simulating a channel, we ask how much entanglement can survive between its output and a reference purifying the input~\cite{Berta,WinterYang}.
When transmitting classical information, we are concerned with the entanglement between the output and the environment~\cite{MSW}.
A qubit output therefore suffices to obtain single-letter formulas for both the entanglement cost and the unassisted classical capacity of a channel, with no restriction on its input dimension.

For channel simulation, we have extended the recent results for qubit-to-qubit channels~\cite{Dong,Fang} to all channels with a qubit input or output.
In particular, the requirement of delivering each output before the next input becomes available entails no additional asymptotic entanglement cost, even when the inputs are chosen adaptively~\cite{Wilde}.
The sequential simulation protocol developed here applies in arbitrary finite dimensions and attains the parallel cost whenever the entanglement of formation of the channel is additive on tensor powers.
An intriguing question is whether a sequential simulator can also take advantage of the savings available to a parallel simulator when additivity fails.

Our results on state preparation suggest a related question for classical communication.
While Theorem~\ref{thm:cap} establishes that product codewords suffice to attain the classical capacity~\cite{Holevo,SW}, do they remain optimal at second order?
For qubit-to-qubit channels, this question has recently been answered in the affirmative~\cite{SongFangSecond}.
It would be interesting to investigate whether the same holds for the full class of channels covered by Theorem~\ref{thm:cap}.
With entanglement assistance, the second-order expansion is already known for arbitrary finite-dimensional channels~\cite{FangSongAssisted}.

\smallskip
\smallskip
\noindent\textit{Note added.}---After completing this manuscript, we became aware of two related preprints written independently of our work.
Vuong~\cite{Vuong} presented a proof of Audenaert's norm compression conjecture~\cite{Audenaert} for all Schatten exponents.
Differentiating this inequality at exponent two yields an independent proof of our Theorem~\ref{matrix}.
Building on Vuong's result, Goel~\cite{Goel} independently established strong superadditivity of $\EF$ and hence $\EC=\EF$ for all qubit--qudit states (equivalent to our Theorem~\ref{main}).
Goel further derived single-letter strong-converse exponents for entanglement dilution of these states and for classical communication over channels with a qubit output or Kraus rank at most two.
Goel's results on classical capacity and parallel channel simulation are equivalent to our Theorem~\ref{thm:cap} and the parallel part of our Theorem~\ref{thm:cost}, respectively, while the sequential part of our Theorem~\ref{thm:cost} answers Open Question~3 of Goel's preprint~\cite{Goel} in the affirmative.

\begin{acknowledgments}
We acknowledge discussions with Dong-Dong Dong, Dong Wang, Dave Goel, and Mark Wilde.
G.A. acknowledges support from the UK Engineering and Physical Sciences Research Council  (Grant No.~UKRI6536).
K.F. acknowledges partial support from the National Natural Science Foundation of China
(Grants 92470113 and 12404569), the Shenzhen Science and Technology Program (Grants
QNXMB20250701091826036 and JCYJ20240813113519025), the Shenzhen Fundamental Research Program (Grant JCYJ20241202124023031), the Guangdong Provincial Quantum Science Strategic Initiative (Grants GDZX2603008 and GDZX2503001), and the General R\&D Projects of the
1+1+1 CUHK-CUHK(SZ)-GDST Joint Collaboration Fund (Grant GRDP2025-022).

\subsection*{Data availability}

The data that support the findings of this article are available from the authors upon reasonable
request.

\subsection*{AI use disclosure}

ChatGPT (GPT-6.3 Astra) was used in developing and checking mathematical arguments, preparing numerical tests, and assisting with drafting the manuscript.
\end{acknowledgments}


\clearpage
\appendix
\section{From a purification to a two-row matrix}\label{app:pur}
For a pure state $\xi_{ARBT}$, the left-hand side of Eq.~\eqref{eq:ssa} is simply $S(\xi_{AR})$.
To bound both terms on the right, we need two ensembles, one for $AB$ and one for $RT$.
What connects them is the coherence between the two levels of $A$ after tracing out $B$.

Write $\eta=\xi_{AB}$ and $\sigma=\xi_{ART}$. In a basis of the qubit $A$, set
\[
 \sigma=\begin{pmatrix}P_0&C\\ C^*&P_1\end{pmatrix},\qquad
 Q=\begin{pmatrix}\Tr P_0&\|C\|_1\\\|C\|_1&\Tr P_1\end{pmatrix}.
\]
Choose a unitary $U$ in the polar decomposition $C=D U$, where $D=\sqrt{CC^*}$.
On the purification $\ket{\xi}_{ARBT}$, apply $U$ to $RT$ conditional on $A$ being in level $1$.
The new $ART$ marginal is
\[
 \sigma'=\begin{pmatrix}P_0&D\\D&P'_1\end{pmatrix},\qquad P'_1=UP_1U^*.
\]
The reduced qubit state is now $Q$.
If we measure $RT$ in an eigenbasis of $U$, each outcome gives the same pure state of $AB$ as it would have given before the transformation, up to a local phase on $A$.
The outcome probabilities and entanglements are thus unchanged.
Concavity of the qubit entropy in the transformed ensemble gives
\begin{equation}\label{pf:A1}
\EF(A:B)_\eta\le S(Q).
\end{equation}
The controlled unitary serves only to derive this bound and need not be local across $R:T$.

\paragraph{Recovering the same qubit by compression.}
We now seek an ensemble of $\sigma$ whose component norms reproduce $Q$ under the compression of Theorem~\ref{matrix}.
Positivity of $\sigma'$ gives $\ran D\subseteq\ran P_0$ and $P'_1\succeq D P_0^+ D$, with $P_0^+$ the Moore--Penrose inverse.
Indeed, any vector in the kernel of $P_0$ must lie in the kernel of $D$, so we can take the Schur complement on the support of $P_0$.
On this support, choose an orthonormal eigenbasis $\{e_j\}$ such that
\[
 (P_0^+)^{1/2}D(P_0^+)^{1/2}e_j=t_j e_j,\qquad x_j=\sqrt{P_0}\,e_j .
\]
This gives the decomposition
\begin{equation}\label{pf:A2}
 \sigma'=\sum_j\binom{x_j}{t_j x_j}\binom{x_j}{t_j x_j}^{\!*}
 +\begin{pmatrix}0&0\\0&P'_1-D P_0^+D\end{pmatrix}.
\end{equation}
Decompose the residual into rank-one terms and undo the controlled unitary.
Write $(z_{0j},z_{1j})^\top$ for the resulting subnormalized ensemble vectors of $\sigma$ and $p_{ij}=\|z_{ij}\|^2$.
The terms in the sum give $z_{0j}=x_j$, $z_{1j}=t_j U^*x_j$, whereas the residual contributes only to the second row.
Since $t_j\ge0$,
\begin{equation}\label{pf:A3}
\sum_j\sqrt{p_{0j}p_{1j}}=\sum_j t_j\|x_j\|^2=\Tr D=\|C\|_1.
\end{equation}

Reshape each $z_{ij}$ on $R\otimes T$ into a matrix $Y_{ij}$ with rows indexed by a basis of $R$ and columns by a basis of $T$.
Tracing out $T$ gives $YY^*=\xi_{AR}$, and Eq.~\eqref{pf:A3} gives $R(p)=Q$.
Tracing out $A$ instead leaves the vectors $z_{ij}$ as a pure ensemble of $\xi_{RT}$.
Thus, with $A_{ij}=Y_{ij}Y_{ij}^*$, Eq.~\eqref{eq:compression} yields, in bits,
\[
\begin{aligned}
 S(\xi_{AR})&\ge S(Q)+\sum_{ij:p_{ij}>0}p_{ij}S(A_{ij}/p_{ij})\\
 &\ge\EF(A:B)_\eta+\EF(R:T)_{\xi_{RT}}.
\end{aligned}
\]
For a mixed $\xi$, apply this bound to each member of an optimal pure-state ensemble and use convexity of the entanglement of formation on each marginal.
This proves Eq.~\eqref{eq:ssa}.
On product states the reverse bound follows from product ensembles.
Iteration gives $\EF(\eta^{\otimes n})=n\EF(\eta)$, so the entanglement cost formula of Ref.~\cite{Hayden} gives the last assertion.

\paragraph{Differential form of norm compression.}
To relate Theorem~\ref{matrix} to Audenaert's conjecture, vary the Schatten exponent $t$ both in the individual cells and in the norm of the whole matrix.
Set $L(t)_{ij}=\|Y_{ij}\|_t$ and $f(t)=\Tr |Y|^t-\Tr|L(t)|^t$.
At $t=2$ the squared Hilbert--Schmidt norm of $Y$ is the sum of the squared norms of its cells, so $L(2)=L$ and $f(2)=0$.
The cell entropies arise because the compressed matrix itself depends on $t$.
Indeed, $4L_{ij}L'_{ij}(2)=-\mathcal H(A_{ij})$, whence
\[
 2 f'(2)=g(YY^*)-g(R(p))+\sum_{ij}\mathcal H(A_{ij})\le0.
\]
Zero cells are identically zero in $L(t)$ and at a zero singular value the contribution to the derivative vanishes.
Thus Theorem~\ref{matrix} is precisely the differential form of the conjecture~\cite{Audenaert,CompressionNotes} at $t=2$, or $p=1$ in the parametrization $t=2p$.
For the matrix calculus and spectral perturbation results used here and below, see Ref.~\cite{Matrix}.
%
\section{The Gibbs perturbation and the open edge}\label{app:triangle}

We compare the increments in $g$ upon adding two columns to an auxiliary matrix $V$ and their compressed counterparts to $T$.
Only the new columns are resolved into cells.
This is what allows us to work on an edge of the triangle in Fig.~\ref{fig:triangle}.

\begin{lemma}[Binary comparison with an auxiliary matrix]\label{edge}
Let $Y$ have two block rows and two block columns.
Let $V\succeq0$ act on the sum of the two row spaces and let $T\succ0$ be a real $2\times2$ matrix with $T_{ii}=\Tr V_{ii}$.
Suppose $p_{ij}>0$ for all $i,j$, $R(p)\succ0$ and
\[
 \Lambda=\ln T-\ln(R(p)+T)\quad\text{is diagonal}.
\]
Then
\begin{equation}\label{pf:E}
g(YY^*+V)-g(V)+\sum_{ij}\mathcal H(A_{ij})
 \ \le\ g(R(p)+T)-g(T).
\end{equation}
\end{lemma}
The logarithmic condition is imposed only on the scalar matrices.
In particular $V$ may have arbitrary off-diagonal blocks compatible with positivity.
We first prove that this lemma implies Theorem~\ref{matrix}.

\paragraph{The boundary.}
With two columns, all $p_{ij}>0$ and $R(p)\succ0$, take $V=YY^*$ and $T=R(p)$ in Eq.~\eqref{pf:E}.
Then $\Lambda=-(\ln2)I$ and the terms $2(\ln 2)\Tr YY^*$ and $2(\ln 2)\Tr R(p)$ cancel, leaving Eq.~\eqref{eq:compression}.
By perturbing zero blocks and slightly rescaling the others we can always make the two columns of $L$ strictly positive and linearly independent.
Continuity therefore covers the remaining cases, including a single column padded by zeros.
At a missing cell $\mathcal H(A_{ij})$ extends continuously since it is $\phi(p_{ij})-g(A_{ij})$.

\paragraph{Reduction to a triangle.}
Both sides of Eq.~\eqref{eq:compression} have the same logarithmic scaling correction, so take $\sum p_{ij}=1$. A strict violation persists after perturbing to make every cell nonzero.
Write $Y_j$ for a whole block column, $w_j=\sum_i p_{ij}$ and
\[
\begin{gathered}
 \omega_j=Y_jY_j^*/w_j,\qquad
 e_j=\frac1{w_j}\sum_i\mathcal H(A_{ij}),\\
 v_j=(\sqrt{p_{0j}/w_j},\sqrt{p_{1j}/w_j})^\top,\qquad
 \pi_j=v_jv_j^\top .
\end{gathered}
\]
Vary the weights $w$ over the probability simplex at fixed normalized columns.
By homogeneity of $\mathcal H$, the physical state $X$, compressed qubit $Q$, mean cell contribution $e$ and defect $G$ satisfy
\[
\begin{gathered}
 X(w)=\sum_jw_j\omega_j,\qquad Q(w)=\sum_jw_j\pi_j,\\
 e(w)=\sum_j w_je_j,\quad G(w)=g(X(w))-g(Q(w))+e(w).
\end{gathered}
\]
At fixed $Q(w)$, convexity of $g$ makes $G$ convex in the weights.
Hence a maximum is attained at a vertex of the weight polytope.
At such a vertex the $\pi_j$ with $w_j>0$ must be affinely independent, since an affine dependence would allow us to vary the weights in both directions without moving $Q$.
There are at most three such states in the real Bloch disk.
By the boundary result a violation thus yields a nondegenerate triangle with three fixed physical columns.
Now maximize $G$ over its entire weight simplex, allowing $Q$ to change.
Its maximum $G_*>0$ occurs at an interior point $w$, since the defect is nonpositive on every edge.
Write $X=X(w)$ and $Q=Q(w)$, so $Q$ has full rank.

\paragraph{Leaving the triangle through an edge.}
We want to leave two columns on an edge and absorb the remainder into $V$.
The diagonal constraint in Lemma~\ref{edge} suggests perturbing the logarithm of $Q$.
For $Z=\operatorname{diag}(1,-1)$ put
\[
 Q_b=\frac{\exp(\ln Q+bZ)}{\Tr\exp(\ln Q+bZ)}.
\]
This real symmetric state is inside the triangle for all sufficiently small $|b|$.
Its velocity at zero is nonzero, since its pairing with $Z$ is
$\Tr H\,D\exp_{\ln Q}[H]>0$ for $H=Z-(\Tr Q Z)I\ne0$.
Here $D\exp_K$ is the derivative of the exponential at $K$ and has strictly positive divided differences in an eigenbasis of $K$.
The two rays from $Q$ along this tangent line cannot both hit vertices, since $Q$ is interior.
Choose the sign of $b$ so that the ray from $Q_b$ through $Q$ exits through an open edge for all sufficiently small nonzero $|b|$.
This is possible since the directions hitting the interior of an edge form an open set.
Denote the intersection by $Q_H$.
For some $0<\mu<1$,
\begin{equation}\label{pf:B1}
\begin{gathered}
 Q=\mu Q_H+(1-\mu)Q_b,\\
 \ln((1-\mu)Q_b)-\ln Q
   =bZ+\ln\!\left(\frac{1-\mu}{\Tr\exp(\ln Q+bZ)}\right)I.
\end{gathered}
\end{equation}
Write $w^H,w^b$ for the barycentric coordinates of $Q_H,Q_b$, and set $X_H=X(w^H)$, $e_H=e(w^H)$, with analogous notation for $b$.
The decomposition of $Q$ fixes that of $X$ and $e$ since both depend linearly on $w$, which is uniquely determined as $w=\mu w^H+(1-\mu)w^b$.

\paragraph{Comparing the two defects.}
For $Y$ in Lemma~\ref{edge} take the two normalized columns $Y_j/\sqrt{w_j}$ on the edge, multiplying each by $\sqrt{\mu w_j^H}$, and set
\[
 V=(1-\mu)X_b,\qquad T=(1-\mu)Q_b.
\]
Then $YY^*+V=X$, $R(p)+T=Q$ and the row traces match.
Since $Q_H$ lies strictly between two distinct pure states, $R(p)=\mu Q_H\succ0$.
Equation~\eqref{pf:B1} gives the diagonal condition.
Thus
\begin{equation}\label{pf:B2}
\begin{aligned}
 0&\ge g(X)-g(V)+\mu e_H-g(Q)+g(T)\\
  &=G_*-(1-\mu)G(w^b)\ \ge\ \mu G_*>0 .
 \end{aligned}
\end{equation}
The logarithmic scaling corrections cancel because $\Tr V=\Tr T$.
This contradiction proves Eq.~\eqref{eq:compression} once \eqref{pf:E} is established.
In particular, no lower bound on the weight $\mu$ of the edge is needed.
%
\section{Scalar curvature and the variational reduction}\label{app:scalar}
Why does Lemma~\ref{edge} involve the difference of two logarithms?
This difference is precisely the stationarity condition for optimizing the auxiliary matrix $T$ with a linear term in its diagonal entries.
We will show that, even after optimizing over $T$, the relevant function is concave in the cell masses. A supporting plane then replaces the four masses by four linear terms in a matrix variational problem.

Fix a strictly negative diagonal matrix $\Lambda=\operatorname{diag}(\lambda_0,\lambda_1)$ and let $p$ be a nonnegative two-row table of any finite width.
As before, $R(p)=\sqrt p\,(\sqrt p)^\top$, with the square root taken entrywise.
Define
\[
\begin{aligned}
 \mathcal G(p)=\sup_{T\succeq0}\bigg\{&g(R(p)+T)-g(T)\\
 &+\Tr\Lambda T-\sum_{ij}\phi(p_{ij})\bigg\},
\end{aligned}
\]
where $T$ ranges over Hermitian $2\times2$ matrices.

\begin{lemma}[Scalar concavity]\label{scalar} The function \(\mathcal G\) is finite, continuous, concave and homogeneous of degree one. The supremum is unchanged if one also optimizes over phases of the entries of $L$, keeping $|L_{ij}|^2=p_{ij}$ and replacing $R(p)$ by $LL^*$.\end{lemma}

\begin{proof} We first show that the supremum is attained, then determine how the optimizer varies with the table.

Write \(\mathcal G_\delta\) for the result of replacing \(R(p)\) by \(R=R(p)+\delta I\) in the first term, for \(\delta>0\).
The supremum is attained on a uniformly bounded set for bounded tables and \(0\le\delta\le 1\).
Indeed, the tangent inequality for \(g\) at \(R+T\) gives
\[
 g(R+T)-g(T)\le (\operatorname{Tr}R)(1+\ln(1+\operatorname{Tr}R+\operatorname{Tr}T)).
\]
Work on the support of $R+T$ if necessary.
The term \(\operatorname{Tr}\Lambda T\) is bounded above by a strictly negative constant times \(\operatorname{Tr}T\).
Compact maximization now gives continuity, including at \(\delta=0\).

The phase assertion follows by conjugating \(T\) by a diagonal unitary and maximizing the modulus of the off-diagonal of \(R+T\) at fixed diagonal and fixed eigenvalues of \(T\).
Increasing this modulus moves the two eigenvalues farther apart at fixed sum, so convexity of $\phi$ gives the maximum for aligned phases.
Homogeneity for \(\delta=0\) follows by scaling \(T\) with \(p\) and using \(\operatorname{Tr}R(p)=\sum_{ij}p_{ij}\).

Whenever \(R\succ0\), in particular for \(\delta>0\), a maximizing \(T\) must be positive definite.
Adding a small mass on any zero eigenvector gives an infinite positive right derivative from \(-g(T)\), with all other derivatives finite.
On positive definite \(T\) the objective is strictly concave in \(T\), since for \(W=R+T\succ T\) the operators on the real Hilbert space of Hermitian matrices with pairing $\langle H,J\rangle=\Tr(HJ)$ satisfy
\[
 0\prec D\ln_W\prec D\ln_T.
\]
Here and below \(D\ln_W\) denotes the derivative of the matrix logarithm at \(W\).
Indeed, the resolvent formula gives
\[
 \langle H,D\ln_W[H]\rangle=\int_0^\infty
 \|B_s H B_s\|_2^2\,\dd s,\quad B_s=(W+sI)^{-1/2}.
\]
Replacing $W$ by $T$ strictly increases the integrand for $H\ne0$, since $(W+sI)^{-1/2}(T+sI)^{1/2}$ is a strict contraction.
Hence the optimizer is unique and satisfies
\[
 K=\ln W,\qquad T=e^{K+\Lambda},\qquad R=e^K-e^{K+\Lambda}.
\]
Uniqueness and conjugation symmetry make these matrices real for real \(R\).
Set \(\Omega_A=(D\ln_A)^{-1}=D\exp_{\ln A}\) and \(M=\Omega_W-\Omega_T\succ0\).
The implicit function theorem gives smooth dependence on \(R\), with \(\dot K=M^{-1}\dot R\).

Keep $\delta>0$ fixed throughout the second derivative calculation.
For tables with strictly positive entries, $\kappa=K_{01}>0$.
Recall that the logarithmic mean of \(x,y>0\) is \(\int_0^1 x^s y^{1-s}ds\), equal to \((x-y)/(\ln x-\ln y)\) for unequal arguments.
To check the sign, the off-diagonal of \(W\) is \(\kappa\) times the logarithmic mean of its two eigenvalues, and the off-diagonal of \(T\) is \(\kappa\) times the corresponding mean for \(T\).
The logarithmic mean strictly increases in each argument and both ordered eigenvalues strictly increase from \(T\) to \(W\).
Thus \(\kappa\) has the sign of \(R_{01}\).

\paragraph{The Hessian.}

We now vary a strictly positive table affinely, denoting derivatives by dots or primes.
The useful coordinates for each column are its weight $w_j$ and the direction $n_j$ of the associated pure qubit in the $(\sigma_x,Z)$ plane, with $Z=\sigma_z$.
We represent $\delta I$ by two fixed columns of mass $\delta$ at opposite poles.
Set
\[
\begin{gathered}
 w_j=p_{0j}+p_{1j},\qquad \dot w_j=w_jt_j,\qquad
 \dot n_j=\eta_j n_j^\perp ,\\
 n_j=(u_j,z_j)=\frac{(2\sqrt{p_{0j}p_{1j}},p_{0j}-p_{1j})}{w_j},
\end{gathered}
\]
where $\perp$ denotes a quarter turn, $t_j$ is the relative change of the weight and $\eta_j$ the angular velocity.
For the fixed columns use \(t_j=\eta_j=0\), and terms involving \(\eta_j^2/u_j\) there are zero.
Then
\[
\begin{gathered}
 R=\tfrac12\sum_j w_j(I+u_j\sigma_x+z_j Z),\\
 (w_j u_j)''=-w_j\eta_j^2/u_j,\qquad (w_j z_j)''=0 .
\end{gathered}
\]
These formulas follow from \((w_j z_j)''=w_j''=0\) and \(\|n_j\|^2=1\).
Also \(\sum_i \dot p_{ij}^2/p_{ij}=w_j(t_j^2+\eta_j^2)\) on each moving column.
The envelope derivative of the optimized term with respect to \(R\) is \(K+I\).
Consequently
\[
 \mathcal G_\delta''=\langle\dot R,M^{-1}\dot R\rangle
                   -\sum_j w_j[t_j^2+(1+\kappa/u_j)\eta_j^2].
\]
To compare the two terms in this curvature, take a real symmetric test matrix \(H=xI+h_1\sigma_x+h_2Z\).
With \(h=(h_1,h_2)\), the pairing with \(\dot R\) is
\(\sum_j w_j[t_j(x+h\cdot n_j)+\eta_j h\cdot n_j^\perp]\).
By weighted Cauchy--Schwarz, it suffices to show
\begin{equation}\label{pf:C1}
\langle H,MH\rangle\ge\sum_jw_j\left[(x+h\cdot n_j)^2+
             \frac{u_j}{u_j+\kappa}(h\cdot n_j^\perp)^2\right].
\end{equation}
Indeed, the squared pairing is bounded by the product of the sum in $\mathcal G_\delta''$ and the right-hand side of Eq.~\eqref{pf:C1}.
Taking $H=M^{-1}\dot R$, which is real symmetric, then gives $\mathcal G_\delta''\le0$.

\paragraph{A qubit comparison.}

Write \(m_A=\operatorname{Tr}A\), \(v_A=(q_A,z_A)\) for the Bloch vector of \(A/m_A\), and \(r_A=|v_A|\).
Set
\[
 U(r)=\frac{r}{\ata r},\qquad f(r)=\frac{1-U(r)}{r^2},
\]
with $U(0)=1$ and $f(0)=1/3$ by continuity.
In an eigenbasis of \(A\), the diagonal coefficients of \(\Omega_A\) are the eigenvalues and the off-diagonal coefficients their logarithmic mean.
Thus
\[
 \langle H,\Omega_A H\rangle
 =m_A[x^2+2x h\cdot v_A+|h|^2-f(r_A)(h\cdot v_A^\perp)^2].
\]
Since \(R=W-T\), the first three terms cancel on subtracting the right side of \eqref{pf:C1} from the left.
Indeed, expand \((h\cdot n_j)^2=|h|^2-(h\cdot n_j^\perp)^2\).
The remaining correction on the right can be bounded using only the mean Bloch vector $v_R$.
By Cauchy--Schwarz,
\[
 \sum_jw_j\frac{\kappa}{u_j+\kappa}(h\cdot n_j^\perp)^2
 \ge m_R\frac{\kappa}{q_R+\kappa}(h\cdot v_R^\perp)^2 .
\]
Put \(\alpha=m_T/m_W\in(0,1)\).
Since \(v_W=\alpha v_T+(1-\alpha)v_R\), another weighted Cauchy--Schwarz shows that \eqref{pf:C1} follows if
\begin{equation}\label{pf:C2}
\frac1{f(r_W)}\ge \frac{\alpha}{f(r_T)}
                 +(1-\alpha)(1+q_R/\kappa).
\end{equation}
Here the diagonal constraint enters once more.
The logarithms of \(W,T\) have the same off-diagonal entry $\kappa$, so \(q_A=\kappa U(r_A)\) for \(A=W,T\).
Therefore \eqref{pf:C2} is precisely
\[
\begin{gathered}
 H_0(r_W)\ge\alpha H_0(r_T),\\
 H_0(r)=1/f(r)-1-U(r)=\frac{U(r)^2-1+r^2}{1-U(r)} .
\end{gathered}
\]

With $H_0(0)=1$ by continuity, the function \(H_0\) is positive and decreasing, and \(H_0(r)/(1-r)\) is increasing on \([0,1)\).
In fact, for \(r=\tanh t\),
\[
\begin{aligned}
 H_0(r)&=\frac{\sinh^2 t-t^2}{t\cosh t(t\cosh t-\sinh t)},\\
 \frac{H_0(r)}{1-r}&=e^t\frac{\sinh^2 t-t^2}{t(t\cosh t-\sinh t)} .
\end{aligned}
\]
For the first quotient, the ratios of numerator and denominator coefficients of \(t^{2n}\), \(n\ge2\), are \(4/[2n(2n-3)]\), decreasing.
For the quotient following \(e^t\), they are \(2^{2n-1}/[2n(2n-2)]\), increasing.
Both denominators have positive coefficients starting at \(t^4\).
Each quotient of power series is a weighted mean of the coefficient ratios, and its derivative with respect to \(\ln t\) is their covariance with \(2n\) in those weights.
This proves the monotonicities.
For \(r_W\le r_T\) the first suffices.
Otherwise \(W\succeq T\) gives \(1-r_W\ge\alpha(1-r_T)\) by the least eigenvalue, and the second monotonicity suffices.
This proves \eqref{pf:C1} and hence concavity on positive tables for \(\delta>0\).
Continuity and passage to \(\delta=0\) finish the lemma.
\end{proof}

\subsection{The supporting plane and its matrix version}
We now return to the two-column array $Y$ of Lemma~\ref{edge}.
Extend $\Lambda=\operatorname{diag}(\lambda_0,\lambda_1)$ to the row spaces by $\widehat\Lambda=\lambda_0 I\oplus\lambda_1 I$.
We call the four blocks of the $2\times2$ array the visible cells, and treat a factor of $V$ as one additional cell.
Let $e=ij$ run over visible cells, with $A_e,p_e$ as in Theorem~\ref{matrix}.
Assign a real coefficient $\gamma_e$ to each visible cell and put
\[
 \begin{split}
 J_0(Y,V)&=g(YY^*+V)-g(V)+\Tr\widehat\Lambda V\\
       &\quad-\sum_e\big[g(A_e)+\gamma_e p_e\big],\\
 m(Y,V)&=\|Y\|_2^2+\Tr V .
 \end{split}
\]
Here $\|\cdot\|_p$ denotes the Schatten norm, and $\|\cdot\|$ the operator norm.

\begin{theorem}[Variational reduction]\label{var}
For every real diagonal $\Lambda$ and every choice of the four coefficients $\gamma_e$,
\begin{equation}\label{pf:V}
\sup_{m(Y,V)=1,\ V\succeq0}J_0(Y,V)
   =\max_{\substack{y\in\mathbb C^{2\times2},\,T\in\mathbb C^{2\times2}\\
               T\succeq0,\ \|y\|_2^2+\Tr T=1}}J_0(y,T)=:c_{\rm sc}.
\end{equation}
The supremum is over all block dimensions.
\end{theorem}

\begin{proof}[Proof of Lemma~\ref{edge} from Theorem~\ref{var}]
For the table $p$ and matrix $T$ in Lemma~\ref{edge}, choose $\Lambda=\ln T-\ln(R(p)+T)$.
Since $R(p)\succ0$, strict operator monotonicity of the logarithm gives $\Lambda\prec0$.
The prescribed $T$ then satisfies the stationarity equation in the proof of Lemma~\ref{scalar}, hence maximizes the objective defining $\mathcal G(p)$.
The same implicit function argument with $\delta=0$ gives differentiability at $p$, with $\Lambda$ held fixed.
Take $\gamma=\nabla \mathcal G(p)$.
Homogeneity and concavity give
\[
 \mathcal G(p')\le\gamma\cdot p'\quad\text{for all }p'\ge0,\qquad \mathcal G(p)=\gamma\cdot p .
\]
Explicitly, for $l_j=(\sqrt{p_{0j}},\sqrt{p_{1j}})^\top$,
\[
 \gamma_{ij}=\frac{(\ln(R(p)+T)\,l_j)_i}{(l_j)_i}-\ln p_{ij}.
\]
This follows by the envelope derivative, since the variation of $l_jl_j^\top$ with respect to $p_{ij}$ has trace one.
For any scalar array $y$ with $p'_{ij}=|y_{ij}|^2$ and any $T'\succeq0$, the phase comparison gives
\[
 J_0(y,T')\le\mathcal G(p')-\gamma\cdot p'\le0 .
\]
Equality holds for $y=L$ and $T'=T$.
Rescaling this pair to unit mass gives $c_{\rm sc}=0$, so Eq.~\eqref{pf:V} and homogeneity imply $J_0(Y,V)\le0$.
Substituting $g(A_e)=\phi(p_e)-\mathcal H(A_e)$, $\gamma\cdot p=\mathcal G(p)$ and $\Tr\widehat\Lambda V=\Tr\Lambda T$ yields Eq.~\eqref{pf:E}.
\end{proof}

\paragraph{Proof of Theorem~\ref{var}.}
It suffices to find a sequence approaching the supremum for which the four visible cells become approximately diagonal in compatible bases.
The block dimensions may grow along this sequence, so the approximation must be uniform in dimension.
We first control the relative sizes of neighboring cells (Appendix~\ref{app:order}).
We then use the second variation to compare operations on rows with operations on columns (Appendix~\ref{app:variation}).
The single cycle of the square turns these comparisons into commutation estimates (Appendix~\ref{app:probes}), from which we construct the required bases (Appendix~\ref{app:diagonal}).
Only then do we average the auxiliary matrix over the common basis, leaving a sum of scalar problems.
Constants $C$ may change from line to line and are independent of dimension.
%
\section{Uniform control of adjacent Gram matrices}\label{app:order}
Fixing the total mass does not give a uniform lower bound on individual singular values.
What matters here is how two neighboring cells compare in the \emph{same} direction.
We will make their Gram matrices comparable at a small cost in the objective, uniformly in the dimension.

We perturb the objective in three ways.
We attach nearly parallel flags to distinguish unused directions from genuine kernels without appreciably changing the entropy.
We compare neighboring cells at a range of relative scales, so that a large disparity is visible in the first variation.
Finally, we couple the four neighboring pairs in turn.
These four tests, which we call probes, will allow us to use the second variation in Appendix~\ref{app:variation}.

\paragraph{Amplitude convention.}
Label the rows by $i=0,1$ and the visible columns by $j=1,2$.
Factor the auxiliary matrix as $V=Y_\star Y_\star^*$.
The fifth amplitude $Y_\star$ has its own input space and takes values in the direct sum of the two row spaces.
By padding with zeros we can take all four visible cells to be square of size $d$ and $Y_\star$ to have size $2d$.

In Appendices~\ref{app:order} and~\ref{app:variation}, $Y$ denotes the array of all five amplitudes and $Y_{\rm v}$ its visible rectangle.
Its total mass is $\|Y\|_2^2=\sum_e\|Y_e\|_2^2$, including $e=\star$.
Write
\[
 A_e=Y_eY_e^*,\quad B_e=Y_e^*Y_e,\quad
 C_e^{\,0}=\gamma_e I\ (e\ne\star),\qquad C_\star^{\,0}=-\widehat\Lambda .
\]
Assembling the amplitudes into $Y_{\rm a}=[Y_{\rm v},Y_\star]$, we can write the objective in Theorem~\ref{var} as
\[
 J_0(Y)=g(Y_{\rm a}Y_{\rm a}^*)-\sum_e\big[g(A_e)+\Tr C_e^{\,0} A_e\big].
\]
We keep the costs fixed and set $K_0=\max_e\|C_e^{\,0}\|$.

For positive semidefinite matrices $A,B$ of the same size, write $m_0(A,B)=g(A+B)-g(A)-g(B)$.
By operator monotonicity of the logarithm, $m_0$ is nondecreasing in each argument.
It is homogeneous, and the entropy bounds for a binary mixture place it between zero and $m_{\rm bin}(\Tr A,\Tr B)$ where $m_{\rm bin}(x,y)=(x+y)h_{\rm nat}(y/(x+y))$ and $h_{\rm nat}(u)=(\ln 2)H_2(u)$, with continuous extension at the origin.

\subsection{Definition of the regularized objective}

We choose flags that are linearly independent, yet nearly parallel so that they reveal little about the cell labels.
Take orthonormal bases $\{e_*,e_1,e_2,e_3\}$ and $\{f_*,f_0,f_1\}$ in separate flag spaces.
For a flag parameter $0<a<1/2$, set
\[
\begin{gathered}
 w_j=\sqrt{1-a}\,e_*+\sqrt a\,e_j,\quad
 v_i=\sqrt{1-a}\,f_*+\sqrt a\,f_i,\\
 \widetilde Y_{ij}=Y_{ij}\otimes |w_j\rangle\langle v_i|\quad(j=1,2).
\end{gathered}
\]
Embed the auxiliary block by $U_3(x_0,x_1)=(x_0\otimes w_3,x_1\otimes w_3)$ and use
\[
 \widetilde Y=[(\widetilde Y_{ij})_{ij},U_3Y_\star],\qquad \widetilde X=\widetilde Y\widetilde Y^* .
\]
The auxiliary block has its own left flag and no right flag.
The second perturbation compares neighboring Gram matrices.
Fix $\theta=1/1000$ throughout and set
\[
 P(Y)=\sum_{(A,B)\in\mathcal L_{\rm adj}}\int_0^1 m_0(A,tB)\frac{dt}{t^{1+\theta}} .
\]
The list $\mathcal L_{\rm adj}$ includes, in both orders, the left Gram matrices of each visible row and the right Gram matrices of each visible column.
To control the auxiliary block we include one further pair, again in both orders, on the direct sum of the rows,
\begin{equation}\label{pf:P}
D_0=A_{01}\oplus A_{11},\qquad V=A_\star .
\end{equation}
We call the two matrices in each such pair adjacent.

The four probes couple the visible cells, one pair at a time.
Order a column pair from top to bottom and a row pair from left to right.
The parameter $c$ sets their relative weight and $r$ controls the coupling.
For $c\in\mathbb R$ and $0<r<1/2$, take $u,v>0$ with $u/v=e^{c/2}$ and $u^2+v^2=1$.
Write $S$ for the corresponding linear map, suppressing its dependence on the pair and on $r,c$.
Its two possible outputs are
\[
 SY=\operatorname{diag}(uY_e,vY_f)V_r^*,\qquad
 V_r^*V_r=\begin{pmatrix}1&r\\r&1\end{pmatrix}
 \quad\text{in a column},
\]
\[
 SY=\begin{pmatrix}1&r\\0&1\end{pmatrix}\operatorname{diag}(uY_e,vY_f)
 \quad\text{in a row}.
\]
Scalar matrices act on the two labels and are tensored with the appropriate identity.
We take $V_r$ to be the positive square root of the displayed column Gram matrix.
Let $(q_e,q_f)$ be $(u^2,v^2)$ in the column case and $(u^2,(1+r^2)v^2)$ in the row case.
In particular $\Tr\big[(SY)(SY)^*\big]=q_e\operatorname{Tr}A_e+q_f\operatorname{Tr}A_f$.
Define
\[
\begin{aligned}
 F_S(Y)&=g((SY)(SY)^*)-q_e g(A_e)-q_f g(A_f),\\
 Q(Y)&=\sum_{\text{four probes}}\int_{\mathbb R}\int_0^{1/2}F_S(Y)e^{-|c|}\,dr\,dc .
\end{aligned}
\]
Finally set
\begin{equation}\label{pf:D1}
\begin{aligned}
 J(Y)&=g(\widetilde X)-\sum_e[g(A_e)+\Tr C_e^{\,0}A_e]\\
 &\quad+\epsilon P(Y)+\epsilon Q(Y),\qquad 0<\epsilon\le1.
\end{aligned}
\end{equation}
With respect to the Hilbert--Schmidt inner product on arrays, $S^*S$ multiplies the two active cells by $q_e,q_f$ and vanishes on the others.
The objective is homogeneous of degree two in $Y$.
Write $c_d$ for the maximum at $\|Y\|_2=1$ with visible square cells of size $d$, and $c_*=\sup_d c_d$.
Padding all cells by zeros is allowed and preserves the objective.

\subsection{Uniform approximation}

The advantage of flags and probes is that we can bound the change in the objective by the entropy of a few labels, irrespective of the dimension of each cell.
For $\|Y\|_2=1$ we claim
\begin{equation}\label{pf:D2}
|J(Y)-J_0(Y)|\le 2h_{\rm nat}(a)+a(2\ln2+\ln3)+C_\theta\epsilon .
\end{equation}
First attach the flags $v_i$ to the visible cells.
With $X_{\rm v}=Y_{\rm v}Y_{\rm v}^*$ and $\Delta$ deleting off-diagonal row blocks, the resulting left Gram is
$(1-a)(X_{\rm v}+V)+a(\Delta X_{\rm v}+V)$.
The values of $g$ on the two states in this mixture differ by at most $2\ln2$, by splitting off $V$ using the binary mixing bound and bounding the cost of pinching $X_{\rm v}$ by $\ln2$.
Thus this step costs at most $h_{\rm nat}(a)+2a\ln2$.
Next attach $w_j$ for $j=1,2,3$.
The effect on the right Gram matrix is a mixture of the identity map and pinching into three column groups.
Its cost is at most $h_{\rm nat}(a)+a\ln 3$ since pinching is an average of three unitary conjugations.

Each ordered integral is at most $\int_0^1 m_{\rm bin}(1,t)t^{-1-\theta}dt<\infty$.
In a column probe the diagonal blocks of $(SY)(SY)^*$ are $q_e A_e,q_f A_f$, and in a row probe the diagonal blocks of $(SY)^*SY$ are $q_e B_e,q_f B_f$.
Thus $F_S$ equals the increase of $-g$ under pinching of that Gram matrix, plus $\sum_{b=e,f} q_b\ln q_b\operatorname{Tr}A_b$.
This increase is between zero and $(\Tr\big[(SY)(SY)^*\big])\ln 2$, and $x\ln x$ is bounded for $0\le x\le5/4$.
This proves the bound and supplies integrable majorants for continuity in every finite dimension.
To bound the original entropy difference, first separate $V$ from the visible array.
Split the latter into block rows by using the right Gram matrix, then split each row into cells by using its left Gram matrix.
Each of these three steps costs at most $\ln 2$.
In the final step each row contributes at most its mass times $\ln 2$, and the row masses sum to at most one.
Hence
\begin{equation}\label{pf:D3}
|c_d|,|c_*|\le C_\theta+K_0.
\end{equation}

\subsection{Invertibility and a uniform derivative bound}

We first show that at any maximizer defining $c_d$, the four visible cells become invertible matrices of a common size once we remove the unused row and column directions.
The auxiliary block is then invertible on the direct sum of the remaining row spaces.
For each pair $A,B$ of adjacent positive definite Gram matrices on the retained spaces, define
\begin{equation}\label{pf:D4}
\begin{aligned}
 D_A(B)&=\int_0^\infty [\ln(A+tB)-\ln A]w(t)dt,\\
 w(t)&=t^{-1-\theta}\min(1,t^{2\theta-1}).
\end{aligned}
\end{equation}
This is the derivative in $A$ of the sum of the two ordered integrals, since $\partial_A m_0(A,tB)=\ln(A+tB)-\ln A$ and one can change variables $t\mapsto1/t$ in the reversed term.
We will prove
\begin{equation}\label{pf:D5}
0\preceq D_A(B)\preceq K I,\qquad
 K=C_\theta\frac{1+K_0+|c_d|+|\ln a|}{\epsilon}\ge1 .
\end{equation}

\paragraph{Removing unused directions.}

If a cell $Y_{ij}$ is singular, choose unit vectors $u\in\ker Y_{ij}^*$ and $v\in\ker Y_{ij}$.
Perturb that cell by $suv^*$ for real $s$.
Both cell Gram matrices increase by the respective $s^2$ rank-one terms and every ordered integral is nondecreasing, by monotonicity of the logarithm.
In $g(\widetilde X)$ the coefficient of $s^2\ln s^2$ is
\[
 \|P_{\ker\widetilde Y^*}(\iota_i u\otimes w_j)\|^2\,
 \|P_{\ker\widetilde Y}(\iota_j v\otimes v_i)\|^2.
\]
Here $\iota_i,\iota_j$ are the coordinate embeddings.
This is the squared norm of the perturbation from the right kernel to the left kernel.
The formula follows by taking singular bases and eliminating the two off-diagonal perturbations to first order by left and right unitary rotations.
After the rotations the small singular values are those of the compressed perturbation times $|s|$, up to $O(s^2)$ by singular value perturbation.
The contribution of the separated positive spectrum to the trace is smooth.
Subtracting the cell term gives an additional coefficient of minus one.

Averaging the two signs of $s$ eliminates the first-order changes.
For a probe containing the perturbed cell $b=ij$, convexity of $g$ gives a lower bound on the mean change of the full term by using the mean left Gram, namely $(SY)(SY)^*+q_b s^2Uuu^*U^*$ for an isometry $U$.
As $m_0\ge0$, the increment of $g$ is at least $q_b s^2\ln(q_b s^2)$.
After subtracting the corresponding cell term, its mean change is at least $q_b s^2\ln q_b$, uniformly integrable.
The normalization likewise costs only order $s^2$.

If either factor in the displayed coefficient were below one, subtracting the cell contribution would leave a strictly negative coefficient of $s^2\ln s^2$.
Since $\ln s^2<0$ for small $s$, the resulting gain would dominate the bounded terms of order $s^2$ and contradict maximality.
Both factors must therefore equal one.
Since the flag inner products are nonzero, $u$ is unused by the entire row, and $v$ by the entire column.
Thus the kernel and cokernel of every singular cell are precisely the unused spaces.
Invertible cells have neither.
Deletion gives a common square invertible size for the four visible cells since they connect both rows to both visible columns.

Every unused visible row direction also annihilates the corresponding row of the auxiliary block, since its embedding with $w_1$ must be perpendicular to the range of $U_3Y_\star$ and $\langle w_1,w_3\rangle=1-a$.
Thus deletion loses no auxiliary mass, and at least one visible direction survives.
Factor $V$ again on the reduced row sum.
Every competitor at the reduced size can be padded back to the original size with identical value.
Hence the reduced array still maximizes the fixed-size problem.

If $Vu=0$ for a unit $u$ there, replace $V$ by $V+s^2uu^*$.
This is admissible in the original size by padding.
The coefficient of $s^2\ln s^2$ from the main Gram is $\|P_{\ker\widetilde Y^*}U_3u\|^2$, by first-order compression onto the zero eigenspace of the Gram.
It is strictly below one since the first visible column spans both row spaces embedded at $w_1$ (the $v_i$ are independent).
The auxiliary entropy contributes $-1$, the ordered integrals cannot decrease, and the other changes are $O(s^2)$.
This contradicts maximality.
Hence the auxiliary block can be chosen square invertible.

\paragraph{A uniform estimate on narrow spectral bands.}

We first control $D_A(B)$ on a narrow spectral interval of $A$.
Within such an interval $A$ is close to a scalar, so a phase variation almost preserves both Gram matrices to first order.

With invertible cells the flagged matrix is invertible between the spans of its occupied flags, since there it is the direct sum of the cells between two fixed invertible changes of frame.
Write $\widetilde H=\ln\widetilde X$.
On the subspace corresponding to row $i$ and flag $w_j$ its diagonal compression dominates $\ln A_{ij}+(\ln a)I$.
Indeed
\[
 \widetilde X\succeq a\bigoplus_i A_{ij}\otimes |w_j\rangle\langle w_j|
\]
by the flag $v_i$ and positivity of all other column contributions.
Use log monotonicity after adding a scalar regularization and compressing.
For the auxiliary block one has $\widetilde X\succeq U_3 V U_3^*$, so the same log lower bound holds there as well.

Fix a cell and choose singular bases in its two spaces so it becomes $A^{1/2}$.
In those bases its left and right products are both $A$.
Write $D_L,D_R$ for the respective sums of the positive derivatives $D_A(B)$ over row and column neighbors.
For clarity the left derivative $D_L$ includes on cell $i1$ the $i$-th diagonal compression of $D_{D_0}(V)$, and on the auxiliary block the full $D_V(D_0)$.
The auxiliary block has $D_R=0$.
In differentiating \eqref{pf:P} use the row bases of the visible cells on the corresponding summands of $D_0$ and conjugate $V$ into the same bases.
Write $P_{AB}$ for the sum of the two ordered integrals for $A,B$.
For $Z=Z^*$ its curvature satisfies
\begin{equation}\label{pf:D6}
-\partial_A^2 P_{AB}[Z,Z]\le 2\operatorname{Tr} D_A(B) Z A^{-1} Z.
\end{equation}
For fixed $t,z>0$ put $R_z=(A+zI)^{-1}$ and $S_z=(A+tB+zI)^{-1}$.
The integrand of the negative Hessian is $\operatorname{Tr}(R_z Z R_z Z-S_z Z S_z Z)$.
Telescope the two factors.
The result is at most $2\operatorname{Tr}(R_z-S_z)ZA^{-1}Z$ since $0\preceq S_z\preceq R_z\preceq A^{-1}$.
Integrating gives \eqref{pf:D6}.
Differentiation is legitimate for positive definite inputs since the integrands and their first two input derivatives for $m_0(A,tB)$ are $O(t(1+|\ln t|))$ at zero locally in the inputs, and the reciprocal substitution treats infinity.

Fix $0<\alpha<1$ and let $P$ be the spectral projection of $A$ on $[\lambda,(1+\alpha)\lambda]$.
Let $\xi$ be a unit vector in this spectral band and $p=\xi\xi^*$.
Vary only the chosen cell as
\[
 A^{1/2}(I+\mathrm i s p).
\]
The left product becomes $A+s^2 A^{1/2}p A^{1/2}$.
The right product becomes $A+s Z+s^2 p A p$ with $Z=\mathrm i[A,p]$.
Use the supporting hyperplane for $g(\widetilde X)$ at the maximizer and average over the two signs of $s$.
The quadratic diagonal compression of that hyperplane is bounded below as above.
Subtract the cell term $g(A_e)$ and the linear mass cost, including $c_d$ by homogeneity.
For the probes the same supporting-plane argument gives a uniform lower estimate in either orientation.
Write
\[
 SY=L\operatorname{diag}(uY_e,vY_f)R^*
\]
where one frame is the identity and the other is either $V_r$ or the triangular matrix in the definition.
Both frames and their inverses have uniformly bounded norm.
For each varying cell $b$, its perturbation in $SY$ equals the cell perturbation embedded between two isometries with coefficient $\sqrt{q_b}$.
For the left isometry $U_b$, one has $(SY)(SY)^*\succeq c_1 q_b U_b A_b U_b^*$ for an absolute $c_1>0$, by bounding $R^*R$ below.
The corresponding right order holds for $(SY)^*SY$ by bounding $L^*L$ below.
Thus the compression of the left logarithm dominates $\ln A_b+\ln(c_1 q_b)I$.
In the chosen bases $A_b=A$, so the full supporting-plane coefficient minus the probe's subtracted cell coefficient is at least
\[
 q_b\ln(c_1 q_b)\langle \xi,A \xi\rangle\ge-C\langle \xi,A \xi\rangle .
\]
Use the supporting hyperplane for each parameter value, average signs first, and integrate the common lower bound.
This avoids differentiating the probe integral.

Since $J-c_d\|Y\|_2^2\le0$, the second coefficient and \eqref{pf:D6} imply
\[
\begin{aligned}
 &\epsilon\Big[\langle A^{1/2}\xi,D_L A^{1/2}\xi\rangle
 +\langle \xi,A\xi\rangle\langle \xi,D_R\xi\rangle\\
 &\qquad-\Tr D_R ZA^{-1}Z\Big]\\
 &\quad\le (K_0+c_d-\ln a+C\epsilon)\langle \xi,A\xi\rangle .
\end{aligned}
\]
Here the linear cost is bounded by $K_0$ times the mass increment also on the auxiliary block.
Since $Z=PZP$ and $\|Z\|_2\le2\alpha\lambda$, the last trace on the left is at most $4\alpha^2\lambda\|P D_R P\|$.
Choose a top unit eigenvector for $P D_R P$, discard the first term, and take $\alpha=1/4$.
This gives $\|P D_R P\|\le C(1+K_0+|c_d|+|\ln a|)/\epsilon=:L$.
Now for every unit $\xi$ in the band the first term is bounded by $C\lambda L$ after division by $\epsilon$.
Since $A^{1/2}$ maps the band bijectively to itself, $\|P D_L P\|\le C L$.
Each summand is positive.
In particular the two diagonal compressions of $D_{D_0}(V)$ on a band of $D_0$ are controlled.
Positivity bounds the full band compression by twice the larger bound, by $H\preceq2\Delta H$ for positive two-row $H$.
This treats both orders in \eqref{pf:P}.

\paragraph{Removing the spectral bands.}

Summing the band estimates directly would introduce a factor that could grow with dimension.
We use the integral representation of the logarithm to show that the coupling between two bands decays with their separation.
Write $R_z=(A+zI)^{-1}$, $C_z=B^{1/2}R_z B^{1/2}$ and
\[
 M_z=B^{1/2}\left[\int_0^\infty t w(t)(I+t C_z)^{-1}\,dt\right] B^{1/2}.
\]
Resolvent integration and the Woodbury formula give
\[
 D_A(B)=\int_0^\infty W(z)\,dz,\qquad W(z)=R_z M_z R_z .
\]
The integrals may be interchanged by positivity.
The matrix $M_z$ increases in the positive order.
Moreover for $z\ge\lambda$ let $b=z/\lambda$.
Since $C_z\succeq b^{-1} C_\lambda$, substitution $t=bs$ and the bound $w(bs)\le b^{-1-\theta} w(s)$ yield
\[
 M_z\preceq b^{1-\theta} M_\lambda .
\]
The weight bound uses $2\theta-1\le0$.
This gives an exponent strictly below one even for the small fixed value $\theta=1/1000$.

Use the disjoint spectral bands $P_\lambda$ for $[\lambda,5\lambda/4)$ with $\lambda=(5/4)^k$, $k\in\mathbb Z$.
Fix one such band.
For $z\in[\lambda,2\lambda]$,
\[
 P_\lambda W(z)P_\lambda\succeq P_\lambda R_z M_\lambda R_zP_\lambda.
\]
Choose a unit eigenvector $u$ for the largest eigenvalue of $P_\lambda M_\lambda P_\lambda$ in the band.
Since $P_\lambda M_\lambda P_\lambda\succeq\|P_\lambda M_\lambda P_\lambda\|uu^*$, its expectation of the right side is at least $\|P_\lambda M_\lambda P_\lambda\|/(4\lambda)^2$ by the lower bound on $R_z$ on this band.
Integration and the previous paragraph give $\|P_\lambda M_\lambda P_\lambda\|\le C L\lambda$.

For $z\le\lambda$ use $M_z\preceq M_\lambda$.
For $z\ge\lambda$ use $M_z\preceq(z/\lambda)^{1-\theta}M_\lambda$.
In both cases,
\[
 \|P_\lambda W(z) P_\lambda\|\le \frac{C L}{\lambda}
 \min\{1,(\lambda/z)^{1+\theta}\}.
\]
By positivity each off-diagonal block has norm bounded by the geometric mean of the corresponding diagonal bounds.
Integrating in $z$ over $(0,\lambda),(\lambda,\mu),(\mu,\infty)$ for $\lambda\le\mu$ yields
\[
 \|P_\lambda D_A(B)P_\mu\|\le C_\theta L(\lambda/\mu)^{\theta/2}.
\]
The geometric series bounds all sums of block norms in every row and column.
The Schur test proves \eqref{pf:D5}, with the geometric series absorbed in the constant depending on $\theta$.

\subsection{A simultaneous comparison after a small perturbation}

For each ordered pair $A,B$ we want to impose $B\preceq RA$ at large $R$.
We first estimate the mass by which this inequality can fail.
Writing $H_+$ for the positive part of a Hermitian matrix $H$, for $R\ge2$ put $T=B/R$, $C_*=A+T$, $D=(T-A)_+$, and $\tau(R)=\Tr D$.
Let $E$ be the support projection of $D$ and $m_E=\operatorname{Tr}EC_*$.
By operator monotonicity of the logarithm and \eqref{pf:D5} restricted to $1/R\le t\le2/R$,
\[
 K\tau\ge c_0 R^\theta\operatorname{Tr}D(\ln C_*-\ln A),\qquad c_0=(1-2^{-\theta})/\theta.
\]
If $Du=d u$ for unit $u$ with $d>0$, then $2T u=(C_*+dI)u$.
For $0<z<d$, putting $Q=C_*+zI$ gives $2\langle u,Q^{-1}T u\rangle\ge1$.
Cauchy--Schwarz yields
\[
 \langle u,Q^{-1}TQ^{-1}u\rangle\ge\frac1{2(\langle u,C_*u\rangle+d)}.
\]
Since $(Q-T)^{-1}-Q^{-1}\succeq Q^{-1}TQ^{-1}$, integrating on this interval and summing over a positive eigenbasis gives
\[
 \operatorname{Tr}D(\ln C_*-\ln A)
 \ge\sum_{d>0}\frac{d^2}{2(\langle u,C_*u\rangle+d)}
 \ge\frac{\tau^2}{2(m_E+\tau)}.
\]
The function $\tau$ is locally Lipschitz, being the maximum of $\Tr F(B/R-A)$ over $0\preceq F\preceq I$.
At differentiability points we may differentiate the active function with $F=E$ fixed, since it touches $\tau$ from below.
Thus $R\tau'=-\operatorname{Tr}ET$, hence $m_E+\tau=-2R\tau'$.
On the interval of positive $\tau$ this shows $-(\ln\tau)'\ge c_0R^{\theta-1}/(4K)$.
Integrating from $2$ and using $\tau(2)\le1/2$ proves
\begin{equation}\label{pf:D7}
\operatorname{Tr}(B-RA)_+\le C_\theta R \exp(-c_\theta R^\theta/K)\quad (R\ge2).
\end{equation}
In particular this estimate is uniform for all directed adjacencies at the fixed regularization parameters.

Correcting a single cell may spoil an inequality already imposed on a neighbor.
We avoid this problem by solving for all positive corrections simultaneously.
For $R\ge8$, write $Y_e=A_e^{1/2}U_e$ with $U_e$ unitary.
For each directed pair $f\to e$ of neighboring visible cells set $V_{ef}=I$ in a common row and $V_{ef}=U_eU_f^*$ in a common column.
Thus $V_{ef}$ identifies the row spaces in which we compare the two cells.
Define
\[
\begin{aligned}
 D_e&=R^{-1}\sum_{f\to e}(V_{ef}A_f V_{ef}^*-R A_e)_+,\\
 (\mathcal L Z)_e&=R^{-1}\sum_{f\to e}V_{ef}Z_fV_{ef}^*.
\end{aligned}
\]
Use the displayed terms for the visible pairs in the equations $Z=D+\mathcal L Z$.
For the pair \eqref{pf:P} add the following contributions to the same system, including a new variable $Z_\star$ initially with zero right side,
\[
 \begin{array}{ll}
 Z_\star : &R^{-1}\big[(D_0-RV)_++(Z_{01}\oplus Z_{11})\big],\\
 Z_{01}\oplus Z_{11}: &2R^{-1}\Delta\big[(V-RD_0)_++Z_\star\big].
 \end{array}
\]
These formulas specify summands on the right, with the two diagonal blocks of the last summand added to the respective equations.
The enlarged positive linear part has norm at most $4/R$ for the sum of trace norms on positive arrays, by counting two visible neighbors and the extra contributions.
Thus the Neumann series converges.
The new products $A_e+Z_e$ satisfy each required order.
Indeed each positive part dominates the original discrepancy and the last line uses $2\Delta H\succeq H$ for $H\succeq0$.
In particular the modified $D_0,V$ satisfy
\begin{equation}\label{pf:D8}
R^{-1}D_0\preceq V\preceq R D_0 .
\end{equation}
Retain the polar unitaries, using $(A_e+Z_e)^{1/2}U_e$ also for the auxiliary block.
The squared Hilbert--Schmidt error is at most $\sum_e\Tr Z_e$ by square-root monotonicity.
Estimate \eqref{pf:D7} bounds this sum by $C_\theta\exp(-c_\theta R^\theta/K)$.
The visible transition norms are at most $\sqrt R$ in both orders of each pair.
For row pairs these norms are $\|Y_e^{-1}Y_f\|$ on the modified cells and for column pairs they are $\|Y_fY_e^{-1}\|$.
The common-column order is precisely $Y_f^*Y_f\preceq RY_e^*Y_e$ after conjugation by $U_e^*$.

The modified cells need no longer be stationary, but their distance from a maximizer decreases faster than any inverse power of $R$ at fixed $a,\epsilon$.
In Appendix~\ref{app:variation} we show that this is enough to recover the variational estimates we need.
%
\section{The second variation at all relative scales}\label{app:variation}
The first variation of the objective constrains a sum of contributions, leaving open the possibility of cancellations between probes.
To control each probe separately we use two copies of the same array.
By homogeneity and additivity on direct sums, the two copies can be combined at any relative scale without changing the value of the normalized objective.
We perturb an off-diagonal block between them and integrate the second variation over their relative scale.
Using the first variation, we can then bound a sum of squared errors and hence control each probe separately.

We use the notation of Appendix~\ref{app:order}, fix $a,\epsilon>0$, and let the transition bound $M$ tend to infinity.
We call an error \emph{rapid}, denoted by $o_*(1)$, if it is $o(M^{-k})$ for every fixed $k>0$, uniformly in the matrix dimension.
This property survives multiplication by any fixed polynomial in $M$.

For each $M$, choose $d$ such that $c_*-c_d<e^{-M}$ and apply the simultaneous correction of Appendix~\ref{app:order} to a maximizer for $c_d$, with $R=M^2$.
The new array $Y$ has invertible cells and transition norms at most $M$ in both directions.
Its Hilbert--Schmidt distance from the maximizer is rapid.
By the continuity estimate below, so is the deficit $c_*\|Y\|_2^2-J(Y)$.

\subsection{Comparing row and column operations}
Consider a change of the array that we can implement, to high accuracy, either by acting on the rows or by acting on the columns.
Write $N=N_0\oplus N_1$ for the row operator and $W=W_1\oplus W_2\oplus W_\star$ for the column operator.
On a visible cell $e=ij$ we use $i(e)=i$, $j(e)=j$, so that $(NY)_e=N_iY_{ij}$ and $(YW)_e=Y_{ij}W_j$.
For the auxiliary cell we use $N_{i(\star)}=N$ and $j(\star)=\star$.
In formulas involving the output $V=SY$ of a linear map $S$, we write $A_\star$ for the original auxiliary matrix.

Suppose $\|N\|,\|W\|$ grow at most polynomially in $M$ and
\begin{equation}\label{pf:E1}
\begin{gathered}
 D=NY,\qquad \|D-YW\|_2\text{ is rapid},\\
 \max_e\|A_e^{-1/2}N_{i(e)}A_e^{1/2}\|\le M^{O(1)} .
\end{gathered}
\end{equation}
To describe the effect on each probe, define $U$ on an arbitrary array $Z$ by
\[
 U Z=(\ln A_e\,Z_e-Z_e\ln B_e)_e .
\]
Left and right multiplication by a Hermitian matrix are self-adjoint for the Hilbert--Schmidt inner product, hence so is $U$.
We claim that taking the logarithmic commutator before or after coupling the cells gives the same result up to a rapid error in mean square.
More precisely, for each probe $S$ the integral of
\begin{equation}\label{pf:E2}
\big\|[\ln((SY)(SY)^*),\widehat N]SY-SUD\big\|_2^2
\end{equation}
with measure $e^{-|c|}dc\,dr$ is rapid.
Here $[A,B]=AB-BA$, and $\widehat N=N_{i(e)}\oplus N_{i(f)}$ repeats the row action on the two output spaces of a probe on cells $e,f$.
The assertion is uniform for every fixed polynomial bound and uniform rapid error in \eqref{pf:E1}.

\subsection{Truncation and first variations}

The measure $t^{-1-\theta}dt$ in the ordered integrals has infinite mass near zero.
To keep track of the cost of integrating our estimates we first restrict these integrals to $t\ge \ell=M^{-p}$, where $p>0$ may be chosen arbitrarily large.
Each retained term in $J-c_*\|Y\|_2^2$ is either a linear mass term or a positive multiple of
\[
\begin{gathered}
 F_S(Y)=\Tr\phi((SY)(SY)^*)-\sum_e q_{Se}\Tr\phi(A_e),\\
 \phi(x)=x\ln x,\qquad S^*S=\operatorname{diag}(q_{Se})
\end{gathered}
\]
where in $S^*S$, the asterisk denotes the adjoint of a linear map on arrays.
The maps $S$ consist of the flag embedding, the four probes, and the two-cell strips $[Y_e,\sqrt t Y_f]$ or their vertical versions.
For the strips include $-t\ln t\,\operatorname{Tr}A_f$ among the linear terms.
Combining the sum over these maps and the parameter integrals into a single measure $d\lambda$, the truncated and shifted objective becomes $\int F_S\,d\lambda-\sum_e\operatorname{Tr} b_e A_e$ with total positive weight $O(\ell^{-1/1000})$ and bounded $b_e$ including the shift $c_*$.
The omitted part is nonnegative, at most $O(\ell^{0.99})\|Y\|_2^2$ by the binary entropy bound.
All maps have uniformly bounded norm and act by bounded changes of frames on the direct sum of cells.
Each map intertwines the row and column actions, meaning that $S(NY)=\widehat N(SY)$ and $S(YW)=(SY)\widehat W$, with the relevant operators repeated on the corresponding spaces.
These identities also hold for the adjoint actions.

For \eqref{pf:P} the two strips have outputs
\[
 [Y_{01}\oplus Y_{11},\sqrt t\,Y_\star],\qquad
 [Y_\star,\sqrt t\,(Y_{01}\oplus Y_{11})].
\]
Here the two visible cells have equal weights, repeated in the linear terms as well.
These maps have the stated form since $g(D_0)=g(A_{01})+g(A_{11})$.
Row actions on the target are $N_0\oplus N_1$ and input actions are separate copies of $W_1$ on the two visible summands and $W_\star$ on the auxiliary block.
Each $b_e$ is scalar except for $b_\star$, a scalar multiple of the identity minus $\widehat\Lambda$.
It commutes with the row action.
All constants in the bounds on $b$ are uniform in the cutoff because $t|\ln t|$ is integrable with the specified weight.

\paragraph{Why the estimates do not grow with dimension.}
An individual entropy can change by an amount proportional to the logarithm of the dimension.
We therefore take the difference \emph{before} estimating the derivative.
Write $\Omega(V)=\ln(VV^*)V$ using $s\ln s^2=0$ at zero.
The gradient of $F_S$ divided by two is
\begin{equation}\label{pf:E3}
S^*\big(\Omega(SY)-S(\Omega(Y_e))_e\big).
\end{equation}
For gradients we use the real part of the Hilbert--Schmidt pairing $\langle X,Y\rangle=\Tr X^*Y$, summed over cells for arrays.
On every fixed Hilbert--Schmidt ball this gradient is bounded and Hölder of exponent $1/2$ uniformly in $S$.
Indeed write $SY=L(\bigoplus Y_e)R$ with $L,R$ bounded by absolute constants.
It suffices by composition and scalar scaling to treat the commutator $\Omega(LV)-L\Omega(V)$ for a contraction $L$, and its adjoint version.
Dilating $L$ to the isometry with block rows $L$ and $(I-L^*L)^{1/2}$ reduces the problem to a restriction of rows.
For that restriction let $V_1=LV$, $C=V_1V_1^*$, $T=V^*V$.
Differentiate $C^{-iu} V_1 T^{iu}$ at zero, using the identity on kernels for imaginary powers.
This gives the desired difference up to a unit scalar.
The second derivative is uniformly bounded in Hilbert--Schmidt norm, since in the two spectral bases with weights $|(V_1)_{ab}|^2$ the exponential moments at $\pm1$ of the log ratio are at most $\operatorname{Tr}T$.
Indeed $V_1^*C^+ V_1\le I$ and $V_1^*V_1\le T$, where the plus sign denotes the pseudoinverse.

For $|u|\le1$ the expression is uniformly Lipschitz in $V$.
To compare with $V'$ first keep $C^{-iu}$ fixed and use $V_1T^{iu}=L(VT^{iu})$.
Then vary the left factor only.
The maps $V\mapsto VT^{iu}$ and $V_1\mapsto C^{-iu}V_1$ have Hilbert--Schmidt Lipschitz constant at most $\sqrt{2}\sqrt{1+4u^2}$.
In fact the real-variable map $s\mapsto s|s|^{2iu}$, extended by zero, has constant $\sqrt{1+4u^2}$.
Its matrix version on Hermitian inputs has the same bound in Hilbert--Schmidt norm by expanding the two differences in mixed eigenbases.
The dilation $V\mapsto\left(\begin{smallmatrix}0&V\\ V^*&0\end{smallmatrix}\right)$ multiplies that norm by $\sqrt{2}$, and we keep just the upper-right block of the resulting function.
The other map uses $-u$.
In the remaining term $(C^{-iu}-(C')^{-iu})V'_1(T')^{iu}$ add and subtract $C^{-iu}V_1(T')^{iu}$. A difference quotient of step $\|V-V'\|_2^{1/2}$ proves the claim.
Formula \eqref{pf:E3} follows by trace differentiation of $s^2\ln s^2$ on the Hermitian dilation.

The continuity estimate now proves the assertion about the deficit by cutting at any $\ell=M^{-p}$ and then choosing $p$ arbitrarily large.
The truncated and shifted objective is everywhere nonpositive and has deficit $O(\ell^{0.99})$ at $Y$.
The small deficit also controls the first variation.
Moving a distance $\ell^{1/2}$ in the gradient direction and using the Hölder bound with factor $O(\ell^{-1/1000})$ shows that the gradient at $Y$ has norm $O(\ell^{0.24})$.

In the rest of the estimates $\mathscr P$ denotes a polynomial bound in $M$ whose degree depends only on the bounds in \eqref{pf:E1}, \emph{independently of $p$}.
It may increase a fixed number of times.
Constants may depend on $p,a,\epsilon$.
Logarithmic factors in $\ell$ may be absorbed into $\mathscr P$.
At fixed $p$, multiplication by any power of $\ell^{-1}$ preserves rapid decay.

\subsection{Smoothing on the amplitude spaces}

The smallest eigenvalues of the Gram matrices may still approach zero.
To avoid any dependence on these eigenvalues, we smooth each matrix relative to the total mass operator on the same row or column.

For $V=SY$ write $X=VV^*$, $T=V^*V$. Let $\rho$ on the output repeat the row totals
$\rho_i=A_{i1}+A_{i2}+(A_\star)_{ii}$, using $\rho_0\oplus\rho_1$ on any copy of the combined row space.
Define $\sigma$ on the input by repeating the visible column totals $B_{0j}+B_{1j}$ or the auxiliary total $B_\star$ on the corresponding copies.
Set
\[
\begin{gathered}
 X'=X+\eta\rho,\qquad T'=T+\eta\sigma,\qquad \eta=\ell^{1/4},\\
 H'=\ln X',\qquad G'=\ln T',\qquad L'_S B=H'B-BG'.
\end{gathered}
\]
The traces of the repetitions are uniformly bounded.
In the main flagged output repeat the totals in orthonormal bases of the respective flag spans, so each flag embedding preserves the repeated action.
We have $X\preceq C\rho$ and $T\preceq C\sigma$ by the frame representation, Cauchy--Schwarz and $A_\star\preceq2\Delta A_\star$.
The left frames mix only copies of the same row and the right frames only copies of the same input column.
For each incident visible cell,
$A_{ij}\preceq\rho_i\preceq C M^4 A_{ij}$, by \eqref{pf:D8} of Appendix~\ref{app:order} and the visible transitions.
Also $\tfrac12 A_\star\preceq\rho_0\oplus\rho_1\preceq C M^4 A_\star$ since the middle matrix is bounded above by $(1+2M^2)D_0$ and $D_0\preceq M^2 A_\star$.
On the right a visible total lies between $B_{ij}$ and $(1+M^2)B_{ij}$.
In particular
\[
 \|Z\mapsto H'SZ-S((\ln A_e)Z_e)_e\|_{2\to2}
 \le C(1+|\ln\eta|+\ln M)
\]
by subtracting $\ln\rho$ on the left and using log monotonicity.
The right-hand analogue holds too.
In addition
\[
 \|(H'-\ln X)V\|_2^2\le\eta\operatorname{Tr}\rho,\qquad
 \|V(G'-\ln T)\|_2^2\le\eta\operatorname{Tr}\sigma .
\]
For example use mixed spectral bases of $X,X'$ weighted by positive eigenvalues of $X$ and $\ln^2 u\le u+u^{-1}-2$.
The positive and negative exponential masses are bounded by $\operatorname{Tr}X'$ and $\operatorname{Tr}X(X')^{-1}X\le\operatorname{Tr}X$.

The left and right versions of \eqref{pf:E3}, after smoothing the full term, therefore have residual at most $O(\ell^{0.24}+\ell^{-1/1000}\sqrt\eta)$.
Apply the left equation on the right to $W$ and the right equation on the left to $N$.
The bounded differences just proved allow $YW$ to be replaced by $D$ at rapid cost.
To spell out the left equation, put $\mathcal A D=((\ln A_e)D_e)_e$.
Before multiplying by $W$ it reads
\[
 \int S^*(H'SY-S\mathcal A Y)\,d\lambda-bY
   =O_2(\ell^{0.24}+\ell^{-1/1000}\sqrt\eta)
\]
where $b$ multiplies each entry by $b_e$ and $O_2$ is in Hilbert--Schmidt norm.
The analogous right equation uses $SY G'$ and $Y_e\ln B_e$.
Since $S$ and $S^*$ respect both group actions, subtracting after multiplication cancels the linear terms.
We obtain
\begin{equation}\label{pf:E4}
\left\|\int S^*(L'_S SD-SUD)\,d\lambda\right\|_2
 \le \mathscr P \ell^{0.12}.
\end{equation}
Separately, the right Euler equation gives
\begin{equation}\label{pf:E5}
\begin{aligned}
 &\Bigg|\int\bigg[\sum_e q_{Se}\Tr D_e^*D_e\ln B_e\\
 &\qquad-\Tr(SD)^* SD G'\bigg]d\lambda
 +\sum_e\Tr D_e^* b_eD_e\Bigg|\\
 &\hspace{3em}\le\mathscr P \ell^{0.12}.
\end{aligned}
\end{equation}
In \eqref{pf:E4} the linear terms cancel because $b(NY)=N(bY)$ and $b(YW)=(bY)W$.
In \eqref{pf:E5} the auxiliary term uses the actual matrix $b_\star$ on the left.
The signs follow by taking the inner product of the negative gradient with $D$ after left multiplication by $N$.
In particular no estimate of the operator norm of a single unsmoothed logarithm has been used.

\subsection{Positive variations at every scale in a window}

We can now couple two copies at a relative mass $e^s$ by inserting precisely the variation $D$ of Eq.~\eqref{pf:E1} between them.
Consider the upper triangular displacement
\[
 Y_h=\begin{pmatrix}Y&hD\\0&e^{s/2}Y\end{pmatrix},\qquad
 |s|\le R_0=\tfrac1{20}\ln(1/\ell),\quad h=\ell^{1/5}.
\]
This is done cell by cell with doubled row and column spaces, using the natural permutation to keep the two components of each copy of the auxiliary block together.
All maps also preserve the copy index.
After subtracting $c_*$ times the squared norm, the truncated objective is bounded above by its untruncated counterpart.
Hence it is nonpositive also in this doubled size.
It is additive on direct sums within the cells.
The exponents in the cutoff, smoothing and displacement are chosen to leave a positive power of $\ell$ in each error estimate.
We claim that the coefficient of $h^2$ in the negative of this objective is at least $-\mathscr P \ell^{0.30}$.
Indeed the initial deficit is $O((1+e^s)\ell^{0.99})$.
For the assembled matrix and for each cell separately, expand the trace of $\phi$ in the left and right singular bases.
The quadratic term weights the squared modulus of each entry of the variation by $1+b_s(x,y)$, where $x,y$ are the corresponding Gram eigenvalues and
\[
 b_s(x,y)=\frac{x\ln x-e^s y\ln(e^s y)}{x-e^s y}.
\]
The remainder is bounded by $h^4\mathscr P e^{-s}$.
To see this take $D_S=SD=\widehat N V$.
The change from $h=0$ in $\ln\det(uI+(SY_h)(SY_h)^*)$ is $\Tr\ln(I+h^2 J_uJ_u^*)$ by Schur complementation, with
\[
 J_u=\sqrt u\,(X+uI)^{-1/2}D_S(e^s T+uI)^{-1/2}.
\]
Thus the trace remainder is bounded by $h^4\int_0^\infty\operatorname{Tr}|J_u|^4du/2$, by $0\le z-\ln(1+z)\le z^2/2$.
The integral is bounded by $\|\widehat N\|^4 e^{-s}\operatorname{Tr}T$, by taking the first factor with $\sqrt u$ as a contraction.
Integration of $1/(1+u)-u/[(x+u)(e^s y+u)]$ gives $b_s(x,y)$ and the additional $1$ comes from the linear term in $\phi(x)=x+\int_0^\infty[x/(1+u)-\ln(1+x/u)]du$.
At $x=e^s y>0$ the multiplier $b_s$ is defined by continuity, and one zero argument gives the logarithm of the positive argument.
The direction is zero at double kernels.
The constants $1$ cancel between full and cell terms because $\|SD\|_2^2=\sum_e q_{Se}\|D_e\|_2^2$.
More explicitly, with left and right multiplication understood in $b_s$, the quadratic coefficient of the negative shifted objective is
\[
 \begin{aligned}
 \mathcal C_s={}&\int\bigg[\sum_e q_{Se}\langle D_e,b_s(A_e,B_e)D_e\rangle
    -\langle SD,b_s(X,T)SD\rangle\bigg]d\lambda\\
   &+\sum_e\Tr D_e^* b_e D_e .
 \end{aligned}
\]
After division by $h^2$ the two errors together are bounded by
\[
 \mathscr P(\ell^{0.99-0.05-0.4}+\ell^{0.4-0.05-0.001}),
\]
which proves the claim.

The preceding calculation kept the exact Gram matrices, including their kernels.
We next smooth the logarithms to justify integration over the scale.

In this quadratic coefficient one can replace the full $b_s(X,T)$ by $b_s(X',T')$ at a cost of at most $\mathscr P \ell^{0.09}$ after integration.
Here and below the two arguments mean left and right multiplication.
To change $X$ first, use
\[
 b_s(x,y)=\ln(e^s y)+\int_0^\infty \frac{x}{x+u}\frac{du}{e^s y+u}.
\]
The formula is used on $y>0$, which supports $D_S=\widehat N V$ on the right.
Set $P_u=X'/(X'+uI)-X/(X+uI)\ge0$.
In the difference use
\[
 V(e^sT+uI)^{-1}V^*\le \tfrac12 e^{-s/2}u^{-1/2}\sqrt X .
\]
Integration of $u^{-1/2}P_u$ gives $\pi(\sqrt{X'}-\sqrt X)$.
Its Hilbert--Schmidt norm is at most $\pi\sqrt{\eta\operatorname{Tr}\rho}$ by square root monotonicity and expansion of the squared norm.
The resulting change is bounded by $\mathscr P e^{-s/2}\sqrt\eta$ by Hilbert--Schmidt Cauchy--Schwarz against $\widehat N\sqrt X\,\widehat N^*$, using $\Tr X=O(1)$.
For the change $T\to T'$ use
$b_s(x,y)=1+\int_0^1\ln(vx+(1-v)e^s y)\,dv$.
At fixed scalar $x$ the change is nonnegative and at most $\ln T'-\ln T$ in quadratic form on the support of $T$.
When $T$ is singular, first add $\delta I$ to both $T$ and $T'$, compress the logarithmic difference to $\supp T$, and let $\delta\downarrow0$.
Since $T'\succeq T$, this compression has a finite limit.
Indeed translating both positive matrices by the same nonnegative scalar removes a positive initial interval in the resolvent integral for their logarithmic difference.
This comparison on each left eigenspace bounds the total change by $\|\widehat N\|^2\operatorname{Tr}T(\ln T'-\ln T)\le\mathscr P\eta$, using the scalar inequality $\ln z\le z-1$ in mixed eigenbases.
These bounds imply the claimed error, including the total weight.

\subsection{Cancellation under integration}

The scale $s$ enters the nonlinear part of $b_s$ only through a translation of the logarithmic ratio $\ln(x/y)$.
We can therefore compare the distributions of these ratios for the separate cells and the assembled matrix.
Write $\mu_{L,E}$ for the spectral measure of a self-adjoint operator $L$ in a vector $E$, so that $\int f\,d\mu_{L,E}=\langle E,f(L)E\rangle$.
Form the signed measure
\[
 d\omega=\int\left(d\mu_{U,(S^*S)^{1/2}D}-d\mu_{L'_S,SD}\right)d\lambda .
\]
The factor $(S^*S)^{1/2}$ commutes with $U$ and supplies the cell weights $q_{Se}$ in $\mathcal C_s$.
With $k(v)=v/(1-e^{-v})$ and $k(0)=1$, use $b_s(x,y)=s+\ln y+k(\ln(x/y)-s)$.
The constant $s$ cancels by the equality of masses.
The terms $\ln y$ together with the cost in $\mathcal C_s$ are bounded by \eqref{pf:E5} after smoothing.
Thus the lower bound on the coefficient gives
\[
 \int k(z-s)\,d\omega(z)\ge-\mathscr P \ell^{0.09},\qquad |s|\le R_0 .
\]
The measure $\omega$ has zero mass, and $|\int z\,d\omega|\le \mathscr P \ell^{0.12}$ by \eqref{pf:E4}.
Moreover
\[
 \int e^{|z|/2}\,d|\omega|(z)\le\mathscr P \ell^{-0.001}.
\]
For the cells this follows even at exponent one since $D_e=N_{i(e)}Y_e=Y_e(Y_e^{-1}N_{i(e)}Y_e)$ with both factors polynomially bounded by \eqref{pf:E1}.
For the smoothed terms the positive exponential moment at one is bounded by $\|\widehat N\|^2\operatorname{Tr} X'$ since $(SD)^*SD\le\|\widehat N\|^2T$.
For the negative one split $SD=V\widehat W+E$ with $\|E\|_2=o_*(1)$.
The first part has moment at most $\|\widehat W\|^2\operatorname{Tr}T'$.
For the error, $EE^*\le\mathscr P\rho$ since $D_e=Y_e(Y_e^{-1}N_{i(e)}Y_e)$ and $Y_eW_{j(e)}$ have polynomially bounded right factors by \eqref{pf:E1}, and the frames are bounded.
Thus its negative exponential moment at one is at most $\mathscr P\eta^{-1}\operatorname{Tr}T'$.
At exponent one half, Cauchy--Schwarz bounds the error moment by
\[
 \|E\|_2\big(\Tr[T'E^*(X')^{-1}E]\big)^{1/2}
 \le \|E\|_2\big(\mathscr P\eta^{-1}\Tr T'\big)^{1/2}.
\]
This is rapid at every fixed $p$ since $\eta^{-1}=M^{p/4}$.
This proves the displayed bound by the squared triangle inequality.

The split into $V\widehat W$ and $E$ here uses the right approximation in \eqref{pf:E1} only after the smoothing parameter has been fixed.
In particular no bound on the least eigenvalue of an original cell is needed.

We can now exploit the freedom to vary the relative scale.
Since $k(v)$ differs from the positive part $v_+$ by an integrable function, integrating the translates of $k$ over $[-R_0,R_0]$ gives a quadratic function up to controlled tails.
In particular,
\[
 \int z^2\,d\omega(z)\ge-\mathscr P \ell^{0.009}.
\]
Indeed the integral of $(z-s)_+$ is $(z+R_0)^2/2$ up to an error at most $2z^2$ for $|z|>R_0$ and zero elsewhere.
The integral of $k(z-s)-(z-s)_+$ differs from the full constant by at most $C e^{-R_0/4}e^{|z|/4}$ since the correction is integrable with exponential tails.
The same bound with $e^{|z|/2}$ covers the ramp error.
Thus the total error is at most $\mathscr P \ell^{1/80-0.001}$, and the constant and linear moments have already been controlled.

To see why a lower bound on this signed moment is useful, we complete the square.
Write $R_S=L^{\prime}_S SD-SUD$.
Expanding $\|SUD+R_S\|_2^2$ uses the identity $\|SUD\|_2^2=\|U(S^*S)^{1/2}D\|_2^2$.
The second moment is exactly
\[
\begin{aligned}
 &-\int\|L'_S SD-SUD\|_2^2\,d\lambda\\
 &\quad-2\Re\left\langle UD,\int S^*(L'_S SD-SUD)\,d\lambda\right\rangle .
\end{aligned}
\]
The cell exponential estimate bounds $\|UD\|_2$ by a polynomial.
Applying \eqref{pf:E4}, the nonnegative squared residual integral is at most $\mathscr P \ell^{0.009}$.
In particular this holds for the four probe families alone with a factor $1/\epsilon$.

\subsection{Returning to the original four tests}

For a probe, $X\succeq C^{-1}M^{-4} e^{-|c|}\rho$ and $T\succeq C^{-1}M^{-4} e^{-|c|}\sigma$.
Indeed the column probe has a positive middle flag matrix between $\tfrac12 I$ and $\tfrac32 I$, and the row probe uses an invertible scalar shear with uniformly bounded inverse.
For the Gram on the side of the change of frame the two repeated totals are identical, so the same comparison holds there.
In particular
\[
 0\preceq  H'-\ln X\preceq \ln(1+C\eta M^4 e^{|c|})I
\]
and likewise on the right.
The integrated squared smoothing error is at most $\mathscr P \sqrt\eta$ by $\ln^2(1+x)\le C\sqrt x$ and the weight $e^{-|c|}$.
With $L_S B=(\ln X)B-B\ln T$, the unsmoothed expression $L_S SD$ is $[\ln X,\widehat N]SY$ by $SD=\widehat N SY$ and $\ln X\,SY=SY\ln T$.
We conclude that the integral of \eqref{pf:E2} is at most $\mathscr P \ell^{0.009}$, with the exponent of $M$ in the polynomial independent of $p$.
Since $p$ is arbitrary and the quantity being bounded no longer depends on it, this proves rapid decay.
%
\section{From the four tests to commuting products}\label{app:probes}
A single cycle is what makes the argument work.
Once we choose $N_0$, the equations $N_iY_{ij}=Y_{ij}W_j$ on three cells determine $W_1,W_2$ and $N_1$.
The fourth cell imposes just one consistency condition.
We will use this observation twice, first to construct an exact solution and then to show that products along closed paths approximately commute.

We return to writing $Y$ for the visible rectangle alone.
Its cells are invertible, with polar decompositions $Y_e=A_e^{1/2}U_e$, and $\|Y\|_2^2\le2$ for sufficiently large $M$ by construction.
Join two cells by an edge whenever they share a row or a column.
The four vertices form a square.
Recall from Appendix~\ref{app:order} that the unitary identifying the row spaces across the edge from $f$ to $e$ is
\[
V_{ef}=\begin{cases}
 U_eU_f^*&\text{in a common column},\\
 I&\text{in a common row}.
 \end{cases}
\]
In particular $V_{fe}=V_{ef}^*$. The comparison of adjacent cells gives
\begin{equation}\label{pf:F1}
\|A_e^{-1/2}V_{ef}A_f^{1/2}\|,\quad
 \|A_e^{1/2}V_{ef}A_f^{-1/2}\|\le M,\qquad M\ge2.
\end{equation}
As in Appendix~\ref{app:variation}, $o_*(1)$ denotes a rapid error, uniform in dimension and in the indicated parameter ranges.

\subsection{Restricting the variation to the square}

Write $N=\operatorname{diag}(N_0,N_1)$ on row spaces, $N_e=N_{i(e)}$. A second block diagonal matrix $W$ acts on column spaces.
For $D=NY$ we use the implication
\begin{equation}\label{pf:F2}
\begin{gathered}
 \|N\|,\|W\|,\max_e\|A_e^{-1/2}N_e A_e^{1/2}\|\le M^{O(1)},\\
 \|NY-YW\|_2=o_*(1)\\
 \Longrightarrow\quad \delta=o_*(1).
\end{gathered}
\end{equation}
Here $\delta$ measures the discrepancy between the two terms in Eq.~\eqref{pf:E2}, summed in mean square over the four probes as in Eq.~\eqref{pf:F3} below.
We need Eq.~\eqref{pf:F2} uniformly for two families of operators, neither of which is required to be closed under adjoints.

To see why we may focus on the four visible cells, observe that every visible test in \eqref{pf:F2} extends to the auxiliary block, in both applications, by
\[
 W_\star=Y_\star^{-1}N Y_\star,\quad
 \|W_\star\|=\|A_\star^{-1/2}N A_\star^{1/2}\|
 \le M^2\|D_0^{-1/2}N D_0^{1/2}\|.
\]
The last norm is the maximum of the two conjugated visible norms for column 1.
This uses \eqref{pf:D8} of Appendix~\ref{app:order} and gives an exact equation on the auxiliary block even when the visible equations are approximate.

In the notation of Appendix~\ref{app:order}, write $G_r=\left(\begin{smallmatrix}1&r\\0&1\end{smallmatrix}\right)$ for the shear in the row probe.
Put $h_S=\ln((SY)(SY)^*)$, $\widehat N=\operatorname{diag}(N_e,N_f)$, $L_e=[\ln A_e,N_e]$.
Define
\begin{equation}\label{pf:F3}
\begin{aligned}
 R_{ef}(r,c)&=[h_S,\widehat N]SY-S((L_bY_b)_b),\\
 \delta^2&=\sum_{(e,f)}\int_{\mathbb R}\int_0^{1/2}\!
 \|R_{ef}(r,c)\|_2^2\,dr\,e^{-|c|}dc .
\end{aligned}
\end{equation}
The sum runs over the four pairs of cells, ordered from top to bottom in each column and from left to right in each row.
This is the residual in Eq.~\eqref{pf:E2} of Appendix~\ref{app:variation}, since $(UD)_e=L_eY_e$ for $D=NY$.
Multiplication by a fixed positive weight per family does not affect \eqref{pf:F2}.

\subsection{Differentiating with respect to the probe coupling}

When $r=0$ the two cells are uncoupled and the residual vanishes identically.
Its derivative at zero is more informative, since it compares the actions of $N_e$ and $N_f$ across the edge.
The two scalar functions that enter this derivative are
\[
 \psi(x)=\frac{x}{2\sinh(x/2)},\qquad k(x)=\frac{x}{1-e^{-x}},
\]
with continuous values at zero and $k$ as in Appendix~\ref{app:variation}.
Write $\mathcal L_{ef}X=(\ln A_e)X-X\ln A_f$.
Let $Z\ge1$ bound both $\|N\|$ and $\max_e\|A_e^{-1/2}N_e A_e^{1/2}\|$.
Denote the forward block of the logarithmic derivative, after the change of frame below, by $K_c$.
For a common column,
\[
 K_c=\psi(c+\mathcal L_{ef})V_{ef}.
\]
For a common row, $K_c=k(c+\mathcal L_{ef})I$ and the reverse block is $(k(-c-\mathcal L_{ef})I)^*$.
Since $k(x)-k(-x)=x$, the affine difference disappears upon differentiating twice in $c$.

In a column, the off-diagonal block of $\partial_r h_S|_{r=0}$ follows from the divided difference of the logarithm at $u^2 A_e,v^2 A_f$ applied to $uvY_e Y_f^*$.
In a row, multiply the residual on the left by $G_r^{-1}$, so the relevant logarithm is $G_r^{-1}h_S G_r$.
Its upper-right derivative is the divided difference of the logarithm applied to $v^2 A_f$, plus $\ln(u^2 A_e)-\ln(v^2 A_f)$.
The lower-left derivative is the adjoint of the divided difference term alone.

Equation~\eqref{pf:F3} controls an integral over $r$, whereas we need a derivative at a single point.
To pass from one to the other we bound the remainder uniformly near $r=0$.
For $|c|\le L$, $L\ge2$, put $r_0=M^{-2}e^{-3L}$.
For $r_0\le r\le2r_0$ the residual controls
\begin{equation}\label{pf:F4}
\|(N_eK_c-K_c N_f)A_f^{1/2}\|_2
 \le C e^{L/2}r^{-1}\|R_{ef}(r,c)\|_2+C Z r M^2 e^{L}.
\end{equation}
The same estimate holds with the orientation reversed and $K_c$ replaced by the reverse block.
For a column, multiply the residual on the right by $(V_r^*)^{-1}$, and for a row use the left multiplication just described.
The off-diagonal output is the corresponding commutator times the source cell with its scalar weight at least $e^{-L/2}/\sqrt2$.

For completeness, let $X_0=\operatorname{diag}(u^2A_e,v^2A_f)$ and $X_r=X_0+rE+r^2F$ be the Gram matrix of the probe.
Measuring a perturbation $J$ by its relative norm $\|X_0^{-1/2}JX_0^{-1/2}\|$, we find that $E,F$ have relative norms at most $C M e^{L/2}, C M^2e^L$ by \eqref{pf:F1}.
For every Hermitian $J$ with $\|X_0^{-1/2}JX_0^{-1/2}\|=b\le1/2$ the log linearization error is bounded by $2b^2$ in operator norm.
Indeed with $Q_z=(X_0+z)^{-1}$ and $T_z=Q_z^{1/2}JQ_z^{1/2}$ the error is bounded in absolute order by the integral of $2Q_z^{1/2}T_z^2Q_z^{1/2}\preceq 2b^2 X_0 Q_z^2$.
For the last inequality write $T_z=RKR$, $R=(X_0Q_z)^{1/2}$ and $K=X_0^{-1/2}JX_0^{-1/2}$.
Since $R$ is a contraction and $K$ is Hermitian with $\|K\|\le b$, we have $T_z^2\preceq b^2R^2$.
The first derivative has norm at most the relative norm by the same integral.
In the row case the generator of $G_r$ is strictly upper triangular, so conjugating the unperturbed block diagonal log adds exactly its first-order off-diagonal term.
The remaining error is $O(r^2 M^2e^L)$, which proves \eqref{pf:F4}.
In dividing out the source weight, the log remainder already multiplies the weighted source cell, so only the measured residual incurs $e^{L/2}$.

Averaging \eqref{pf:F4} over $r_0\le r\le 2r_0$ and applying Cauchy--Schwarz over $|c|\le L$ gives
\begin{equation}\label{pf:F5}
\int_{-L}^L\|(N_eK_c-K_cN_f)A_f^{1/2}\|_2\,dc
 \le C(1+L)(M^3 e^{6L}\delta+ Z e^{-2L}).
\end{equation}

\subsection{Fourier inversion with explicit weights}

We now use the freedom to vary the relative weight $c$.
Fourier transformation in $c$ turns the translated kernels into products of imaginary powers of the two Gram matrices.
With $\widehat f(t)=\int e^{-itx} f(x)dx$, we have
\begin{equation}\label{pf:F6}
\widehat\psi(t)=\pi^2/\cosh^2(\pi t),\qquad
 \widehat{k''}(t)=(\pi t/\sinh(\pi t))^2 .
\end{equation}
For the first formula, $\psi=f*f$ where $f(x)=e^{x/2}/(1+e^x)$, by direct integration after substituting $y=e^x$ in the convolution.
For the second, with $F(x)=e^x/(1+e^x)$ one has $k(-z)=\int F(s-z)(1-F(s))ds$ and hence $k''=F'*F'$ by integration by parts and the evenness of $F'$.
The elementary beta integrals after $y=e^x$ give $\widehat f=\pi/\cosh(\pi t)$ and $\widehat{F'}=\pi t/\sinh(\pi t)$ by the gamma reflection formula.
Both transforms in \eqref{pf:F6} are bounded below by $c_0 e^{-2\pi |t|}$ with a positive absolute $c_0$.

The kernels $b=\psi,k''$ satisfy $|b(x)|\le C e^{-|x|/4}$. For a unitary $V=V_{ef}$,
\[
 \|\big(b(c+\mathcal L_{ef})V\big)A_f^{1/2}\|_2\le C M e^{-|c|/4} ,
\]
since in mixed eigenbases of $A_e,A_f$ the squared mass has entries $y|V_{xy}|^2$, $x,y$ the respective eigenvalues.
Their sum against $e^{|\ln(x/y)|}$ is at most
\[
 \operatorname{Tr}A_e+\operatorname{Tr} A_e^{-1} V A_f^2 V^*\le 2+2M^2
\]
by \eqref{pf:F1}.
The same decay holds with right multiplication by $N_f$ before $A_f^{1/2}$, at an extra factor $Z$, and similarly on the left.

Take a smooth cutoff $\eta_L$ supported on $[-L,L]$, equal to one on $[-L+1,L-1]$, with first and second derivatives bounded by an absolute constant.
For a column integrate the forward commutator with weight $\eta_L(c)e^{-itc}$.
For a row integrate with weight $(\eta_L(c)e^{-itc})''$ and integrate twice by parts.
This annihilates the affine part and transfers both derivatives to $k$.
Use the conjugate weights to get the reverse orientation if necessary.
Extending the cutoff to one costs $C M Z e^{-L/4}$ by the last estimate.
Dividing by the transform in \eqref{pf:F6}, one obtains for
\[
 Q_{ef}(t)=A_e^{it} V_{ef} A_f^{-it}
\]
the uniform estimate, for $|t|\le T$,
\begin{equation}\label{pf:F7}
\begin{aligned}
 &\|(N_e Q_{ef}(t)-Q_{ef}(t)N_f) A_f^{1/2}\|_2\\
 &\quad\le C(1+L)(1+T)^2e^{2\pi T}\\
 &\qquad\quad\times [M^3e^{6L}\delta+ M Z e^{-L/4}].
\end{aligned}
\end{equation}
For any fixed $b>0$ take $T=b\ln M$.
For any desired inverse power, choose $L$ a sufficiently large constant times $\ln M$ and then use \eqref{pf:F2} with a sufficiently high inverse power.
This gives $o_*(1)$ uniformly for $|t|\le b\ln M$.
The estimate is independent of the least singular value.

\subsection{Path products and the second use of the probes}

A path operator $P$ from vertex $f$ to $e$ is a product of these edge unitaries with adjacent labels matched, with independent frequencies on edges.
For paths of fixed length $k$ one has
\[
 \|A_e^{\pm1/2}P A_f^{\mp1/2}\|\le M^k
\]
by inserting the intermediate weights.
Consequently the errors in \eqref{pf:F7} telescope to at most $kM^{k-1}$ times their maximum.
The adjoint of any path is also a path.
The modular translate $A_e^{is}P A_f^{-is}$ is the same path with $s$ added to all its frequencies.

Moving from row $0$ to row $1$ through column $j$ transports $N_0$ to $F_j N_0F_j^{-1}$, where $F_j=Y_{1j}Y_{0j}^{-1}$.
The two choices of column agree precisely when $N_0$ commutes with $F_1^{-1}F_2$.
The simplest useful choice is therefore the product itself.
Explicitly,
\[
 N_0=F_1^{-1}F_2,\quad N_1=F_2 F_1^{-1},\quad W_j=Y_{0j}^{-1}N_0Y_{0j}.
\]
These operators satisfy the intertwining equation $NY=YW$ exactly.
Both $N_i$ have norm at most $M^2$.
Expanding $W_1=Y_{11}^{-1}Y_{12}Y_{02}^{-1}Y_{01}$ and $W_2=Y_{02}^{-1}Y_{01}Y_{11}^{-1}Y_{12}$ gives the same bound.
The conjugated row bounds follow from $N_iY_{ij}=Y_{ij}W_j$.
Thus \eqref{pf:F2} applies, and the first use of \eqref{pf:F7} gives
\[
 \|[N_0,P] A_{01}^{1/2}\|_2=o_*(1)
\]
for every bounded-length loop based at $(0,1)$ with frequencies at most $b\ln M$.

Thus every such loop $P$ already satisfies the consistency condition up to a rapid error.
We can use $P$ itself as the starting operator for a second application of the probes, setting
\[
 N'_0=P,\qquad N'_1=F_1 P F_1^{-1},\qquad W'_j=Y_{0j}^{-1}P Y_{0j}.
\]
These are polynomially bounded by \eqref{pf:F1} and the weighted path estimates, including $A_{ij}^{-1/2}N'_i A_{ij}^{1/2}$ by transporting along a row from column 1.
Three intertwiner equations hold exactly.
The remaining error is
\[
 N'_1Y_{12}-Y_{12}W'_2=F_1[P,N_0]Y_{02}
\]
and has Hilbert--Schmidt norm $o_*(1)$, since $\|Y_{01}^{-1}Y_{02}\|\le M$.
The second use of \eqref{pf:F2} and \eqref{pf:F7} therefore shows
\begin{equation}\label{pf:F8}
\|[P,Q]A_{01}^{1/2}\|_2=o_*(1)
\end{equation}
for any two such loops.
The same statement at another base follows by conjugating by a fixed zero-frequency path, using \eqref{pf:F1}.
All path lengths used here and below are bounded by an absolute constant.

\subsection{Commutation with the square root of a Gram matrix}

The last step is to relate commutation of loops to commutation with the local weight.
Put $A=A_{01}$.
Since shifting all frequencies of a loop gives another loop, we can choose $Q=A^{is}P^* A^{-is}$ in \eqref{pf:F8}.
If the frequencies of $P$ and the shift $s$ are bounded by $b\ln M$, those of $Q$ are bounded by $2b\ln M$.
For $|s|\le b\ln M$ the weighted scalar trace $\operatorname{Tr}A[P,Q]$ is $o_*(1)$, for every fixed $b$.
For arbitrary $s$ it is bounded by $4$.
To prevent cancellations between eigenvalue pairs, we weight each log ratio by an odd function of the same sign.
Put
\[
 \varpi(x)=\tfrac14\tanh(x/4)\operatorname{sech}^2(x/4).
\]
Its Fourier transform is bounded by $C e^{-|s|}$ by shifting the integration line one unit vertically, since $\varpi$ is holomorphic in $|\Im x|<2\pi$ and decays exponentially on those two shifted lines.
Integrate the trace with weight $\widehat{\varpi}(-s)/(2\pi)$, taking $b$ as large as needed for the desired error.
In an eigenbasis of $A$, with $x,y$ eigenvalues, the result is
\[
\begin{aligned}
 &\sum_{xy}(x-y)|P_{xy}|^2 \varpi(\ln(x/y))\\
 &\quad=\sum_{xy}(\sqrt x-\sqrt y)^2|P_{xy}|^2\frac{\sqrt{x/y}}{(1+\sqrt{x/y})^2}\\
 &\quad=o_*(1).
\end{aligned}
\]
Indeed the trace has phase $e^{-is\ln(x/y)}$.
The reciprocal of the last fraction equals $2+\sqrt{x/y}+\sqrt{y/x}$.
The sum with this reciprocal in place of the fraction is polynomially bounded by the mixed-mass estimate used in the proof of \eqref{pf:F7}, applied in both orientations to the loop.
Cauchy--Schwarz proves
\begin{equation}\label{pf:F9}
\|[P,\sqrt A]\|_2=o_*(1).
\end{equation}
The same holds at any vertex.
%
\section{Reduction to scalar sectors}\label{app:diagonal}
Appendix~\ref{app:probes} gives a commutation estimate at each vertex, with its own Gram matrix as weight.
The difficulty is that an error can be small in one of these weights and large in another.
We group the eigenvalues of one reference matrix into intervals on a logarithmic scale and use a common weight within each interval.
This will give compatible bases for all four cells, even when some eigenvalues approach zero.
We will then show that couplings between different diagonal positions in the auxiliary matrix $V$ cannot improve the objective.

We retain the notation $o_*(1)$ for errors smaller than every inverse power of the transition bound $M$ as $M\to\infty$.
Operator norms may grow as a fixed power of $M$, and unweighted $2$-norms are Hilbert--Schmidt norms.
In this appendix $H_e$ denotes the positive square root of the left Gram matrix of cell $e$ in a new basis.

\subsection{Choice of bases and two commutator estimates}

We can absorb three of the four polar unitaries $U_e$ into the bases of the row and column spaces.
Choose a basis for row $0$, then choose both column bases to make $U_{01}=U_{02}=I$, and finally fix the basis of row $1$ so that $U_{11}=I$.
Applying the same row changes to the auxiliary block preserves the linear cost.
In these bases the four visible amplitudes are
\[
 H_{01},\quad H_{02},\quad H_{11},\quad H_{12}U,
 \qquad H_e=\sqrt{A_e},
\]
where $A_e$ is now the left Gram matrix in the chosen basis and $U=U_{12}$.
The zero-frequency edges with identity labels contain a spanning tree.
Only the common-column edge between $02$ and $12$ can have a nonidentity label, namely $U$ or $U^*$.
The transition bounds in Eq.~\eqref{pf:F1} imply
\[
 \|H_e H_f^{-1}\|\le M^5,\qquad
 \|H_f^{-1}H_e\|\le M^5
\]
by following the tree and taking adjoints. Here $5$ is a convenient common exponent.

For any $e,f$, follow the tree from $f$ to $e$ with the same frequency $t$ on every edge, then return at zero frequency.
All intermediate powers cancel, leaving the loop $A_e^{it}A_f^{-it}$ based at $f$.
The unitary $U$ and its adjoint are zero-frequency loops based at any vertex.
Thus \eqref{pf:F9} gives
\begin{equation}\label{pf:G1}
\begin{gathered}
 \sup_{|t|\le 1}\|[A_e^{it},H_f]\|_2=o_*(1),\\
 \|[U,H_f]\|_2+\|[U^*,H_f]\|_2=o_*(1).
\end{gathered}
\end{equation}
For the first estimate we used that $A_f^{-it}$ commutes with $H_f$.
The fixed window $|t|\le1$ suffices here.

In an eigenbasis of $A_e$, with eigenvalues $x,y$, define $Z$ entrywise by
\[
 Z_{xy}=\frac{\sqrt x-\sqrt y}{\sqrt x+\sqrt y}(H_f)_{xy}.
\]
Then
\begin{equation}\label{pf:G2}
[H_e,H_f]=H_e Z+Z H_e,\qquad \|Z\|_2=o_*(1).
\end{equation}
Indeed the integral over $t\in[-1,1]$ of $|e^{it z}-1|^2$ dominates a fixed positive constant times $\min(1,z^2)$, and $|\tanh(z/4)|^2$ is bounded by this latter quantity.
Apply Eq.~\eqref{pf:G1} with $z=\ln x-\ln y$, observing that the ratio in $Z_{xy}$ is $\tanh(z/4)$.

\subsection{Pinching by one reference scale}

Put $A=A_{01}$ and $H=\sqrt A$.
With a random offset $u$ uniform in $[0,1)$, let $P_b$ be the spectral projections of $\ln A$ for intervals $[b+u,b+u+1)$, $b\in\mathbb Z$.
Write $s_b=e^{(b+u)/2}$, so $s_bP_b\le HP_b\le\sqrt{\mathrm e}\,s_bP_b$.
The pinching $\mathcal P(T)=\sum_bP_bTP_b$ discards matrix elements connecting distinct spectral intervals, which we call bins.

For each $M$ there is an offset, common to all four cells, for which
\begin{equation}\label{pf:G3}
\sum_f\|H_f-\mathcal P H_f\|_2
 +\|(U-\mathcal P U)H\|_2+\|H(U-\mathcal P U)\|_2=o_*(1).
\end{equation}
The probability of separating eigenvalues $x,y$ of $A$ is $\min(1,|\ln x-\ln y|)$.
In its eigenbasis the expected squared error is therefore
\[
 \sum_{x,y}|(H_f)_{xy}|^2\min(1,|\ln x-\ln y|).
\]
Cauchy--Schwarz bounds this by $\|H_f\|_2\le\sqrt2$ times the square root of the corresponding sum with the probability squared.
The latter sum is $o_*(1)$ by integrating Eq.~\eqref{pf:G1} for $e=01$, as in Eq.~\eqref{pf:G2}.
For $U$, use the same argument with mass $y|U_{xy}|^2$ or $x|U_{xy}|^2$.
The weighted second moment is bounded by a constant times $\|[U,H]\|_2^2$, since
\[
 (x+y)\min(1,|\ln x-\ln y|^2)\le C(\sqrt x-\sqrt y)^2 .
\]
Choose the offset to make the sum of all squared errors at most its expectation.

To offset the rescaling of the amplitudes by $s_b^{-1}$ within each bin, we use the weighted trace
\[
 \tau(T)=\sum_b s_b^2\operatorname{Tr} T_b,\qquad
 \tau(I)\le\operatorname{Tr} A\le2.
\]
Here $T_b$ denotes the restriction of a block-diagonal operator $T$ to bin $b$.
Write $C_e=\bigoplus_b C_{e,b}$ and $\mathcal U=\bigoplus_b\mathcal U_b$ for the rescaled blocks and the pinched unitary, respectively, where
\[
 C_{e,b}=s_b^{-1} P_b H_eP_b,\qquad \mathcal U_b=P_b U P_b .
\]
The pinching of $U$ is a contraction. To bound the remaining operator norms, use
\[
 \|H_e P_b\|,\|P_b H_e\|\le \sqrt{\mathrm e}\,M^5 s_b.
\]
Thus $\|C_e\|\le \sqrt{\mathrm e}\,M^5$ uniformly over the bins.

\subsection{Commutation in the weighted trace}

We claim that the four $C_e$ and the Hermitian parts $\Re\mathcal U=(\mathcal U+\mathcal U^*)/2$ and $\Im\mathcal U=(\mathcal U-\mathcal U^*)/(2i)$ commute pairwise up to $o_*(1)$ in $\|T\|_{2,\tau}=\tau(T^*T)^{1/2}$.
For the pair $C_e,C_f$, multiply the compressed commutator by $s_b$.
Its main term is $s_b^{-1}P_b [H_e,H_f]P_b$.
By \eqref{pf:G2} its ordinary Hilbert--Schmidt norm is bounded by
\[
 \sqrt{\mathrm e}\, M^5(\|ZP_b\|_2+\|P_b Z\|_2).
\]
The two cross terms are bounded by $\sqrt{\mathrm e}\,M^5$ times the off-bin errors $\|(I-P_b)H_fP_b\|_2,\|(I-P_b)H_eP_b\|_2$.
Square and sum, then apply \eqref{pf:G2} and \eqref{pf:G3}.

For $[C_e,\mathcal U]$, multiplying by $s_b$ leaves the main term $P_b[H_e,U]P_b$.
Bound the cross terms by
\[
 \|P_b H_e(I-P_b)\|_2+\|(I-P_b)H_eP_b\|_2
\]
using $\|U\|=1$.
The same proof works with $U^*$.
Finally $[\mathcal U,\mathcal U^*]$ has just two cross terms since $[U,U^*]=0$.
Their squared norms with weight $s_b^2$ sum to at most a constant times the two squared weighted errors of $U$ in \eqref{pf:G3}.

\subsection{Joint diagonal approximants}

This last approximation is a weighted version of the Hilbert--Schmidt approximation for almost commuting matrices~\cite{Glebsky}.
We give the short argument because both the trace and the operator bounds vary with $M$. A fixed finite family of Hermitians of polynomial norm in these bin algebras, with all commutators $o_*(1)$ in the weighted norm, admits commuting Hermitian approximants within $o_*(1)$ in that norm.

At each step all remaining operators preserve the previously chosen joint eigenspaces.
Partition the spectrum of the first remaining operator $C$ within each old block using a randomly shifted grid of width $h$, round $C$ to the grid, and pinch the rest by the new blocks.
The rounding error is at most $h\sqrt{\tau(I)}$.
For each other operator $D$ the expected squared weighted pinching error is bounded by
\[
 h^{-1}\|D\|_{2,\tau}\|[C,D]\|_{2,\tau}.
\]
This follows entrywise as in \eqref{pf:G3}, with separation probability at most $|x-y|/h$.
Choose a shift controlling the sum, and take $h$ equal to the cube root of the sum of the numerators, or a positive $o_*(1)$ if the sum vanishes.
This balances the rounding and pinching errors and makes both $o_*(1)$.
Since pinching does not increase the operator norm, the remaining commutators are still $o_*(1)$ by the triangle inequality.
Indeed, each error is multiplied only by polynomial operator norms, and we repeat this operation a fixed number of times.

Applying this argument to the six Hermitian matrices above and recombining the last two as real and imaginary parts gives jointly diagonal approximants $C'_e, \mathcal U'$ with $\|C'_e-C_e\|_{2,\tau},\|\mathcal U'-\mathcal U\|_{2,\tau}=o_*(1)$ and polynomial operator norms.
No exact unitarity of $\mathcal U'$ is required.
In the common bin bases the scalar cells are
\[
 \bigoplus_b s_b C'_{e,b}\quad(e\ne12),\qquad
 \bigoplus_b s_b C'_{12,b} \mathcal U'_b\quad(e=12).
\]
For the first three cells \eqref{pf:G3} and the weighted errors give ordinary Hilbert--Schmidt error $o_*(1)$.
For the last cell first replace $H_{12}$ by $\mathcal P H_{12}$.
Replacing $U$ by $\mathcal P U$ then costs at most $\sqrt{\mathrm e} M^5\|H(U-\mathcal P U)\|_2$ by the bin norm bound.
The remaining product error is bounded in weighted norm by the two approximation errors times polynomial norms.
Thus all four visible cells are jointly diagonal to $o_*(1)$ up to row and column unitaries.

\paragraph{Averaging the auxiliary matrix.}
The uniform gradient bound proved after Eq.~\eqref{pf:E3} also applies to the unflagged assembly, so $J_0$ is uniformly continuous on bounded Hilbert--Schmidt balls.
We may therefore replace the four visible cells by their approximants at a cost of $o(1)$ in $J_0$, leaving the auxiliary block unchanged.

Let $X$ be the resulting visible left Gram and return to $V=A_\star$.
Now $X$ is a direct sum of $2\times2$ matrices indexed by the common diagonal basis.
The auxiliary matrix $V$ could still couple different basis vectors.
To see why this cannot improve the objective, observe that for fixed $X$ the function
\[
 V\longmapsto g(X+V)-g(V)+\Tr\widehat\Lambda V
\]
is concave.
This follows from $D\ln_{X+V}\preceq D\ln_V$ for $V\succ0$ as in Appendix~\ref{app:scalar}, followed by continuity.
Average $V$ over independent sign changes of the common basis vectors, using the same signs in both rows.
Each conjugation leaves the objective unchanged because it commutes with $X$ and $\widehat\Lambda$.
Concavity ensures that averaging can only increase the value.
This removes precisely the couplings between different basis vectors, so the averaged $V$ is a direct sum of positive $2\times2$ matrices and the objective splits into scalar objectives.
By homogeneity a sector of mass $m_\nu$ contributes at most $m_\nu c_{\rm sc}$.
Since $\sum_\nu m_\nu=1+o(1)$ and $c_{\rm sc}$ is fixed and finite, $J_0\le c_{\rm sc}+o(1)$ on our sequence, regardless of the sign of $c_{\rm sc}$.

\paragraph{Taking the limits.}
Return to the notation of Theorem~\ref{var}, with $Y$ denoting just the four visible cells.
Let $b(a,\epsilon)$ be the right-hand side of Eq.~\eqref{pf:D2}.
Our sequence approaches the regularized supremum $c_*$, so the uniform approximation in that equation gives
\[
\begin{aligned}
 \sup_{m(Y,V)=1,\, V\succeq0}J_0(Y,V)&\le c_*+b(a,\epsilon)\\
 &\le c_{\rm sc}+2b(a,\epsilon).
\end{aligned}
\]
Here we have taken $M\to\infty$ at fixed $a,\epsilon$.
We can now let $a,\epsilon\downarrow0$, since $b(a,\epsilon)$ vanishes in this limit.
The reverse inequality holds because scalar arrays are among the admissible matrices.
This proves \eqref{pf:V}, completing the proof of Lemma~\ref{edge} and hence of Theorems~\ref{matrix} and~\ref{main}.\hfill$\square$\hspace{0.25em}
%
\section{Simulation against adaptive tests}\label{app:seq}

Our goal is to establish the bounds of Lemma~\ref{lem:causal} for every finite-dimensional channel $\N:A\to B$,
\begin{equation}
\Epar(\N)\le \Eseq(\N)\le F(\N),
 \label{eq:seq-upper}
\end{equation}
where $F$ is defined in Eq.~\eqref{eq:F}. A sequential simulator must return each output before it receives the next input.
The tester has access only to the channel ports, but can keep a quantum memory and use all earlier outputs to choose the next input.
The error is the supremum over all such testers of the trace distance (half the trace norm of the difference) between their final states in the simulated and ideal experiments~\cite{Wilde}.
The tester can in particular prepare all inputs in advance and store all outputs until the end.
Maximizing over these parallel tests gives half the diamond norm of the difference of the two channels on $n$ inputs~\cite{Berta}.

For either task the cost is the infimum of $\limsup_{n\to\infty}m_n/n$ over LOCC protocols that start with $m_n$ Bell pairs and have vanishing error.
The inclusion of parallel tests among sequential ones proves the first inequality in Eq.~\eqref{eq:seq-upper}.
To prove the second we will only need classical communication from Alice to Bob.

Fang's protocol for two qubits prepares the shared entanglement before the first input arrives and uses a fresh pair with the same Schmidt coefficients at each call~\cite{Fang}.
What can we prepare in advance if different components of the same superposition require different amounts of entanglement?
We store the supply in a coherent superposition of states with different Schmidt ranks, known as an entanglement battery~\cite{Embezzle,HarrowSpread,Battery}.
We arrange for the \emph{mean} consumption to be the same for every input.
The effect of deviations from this mean then cancels to first order, even if earlier outputs have correlated the next input with the battery.

\subsection{A single choice of instrument for all inputs}

Let $\{K_i\}$ be a finite Kraus representation of $\N$, so that $\N(\rho)=\sum_i K_i\rho K_i^\dagger$.
For each outcome $i$ choose a positive definite reference state $\beta_i$ on $B$ and define the positive operator on $A$
\begin{equation}
 H=\sum_i K_i^\dagger(-\log_2\beta_i)K_i .
 \label{eq:seq-price}
\end{equation}
Our aim is to choose the instrument and the reference states \emph{before} we learn anything about the input.
We show that the infimum of the operator norm $\|H\|$ over all these choices equals $F(\N)$.
This is the minimax step in channel simulation~\cite{Berta}, expressed using cross entropy.

To see this, first fix an input $\rho$ with purification $\psi^\rho_{RA}$.
Outcome $i$ occurs with probability $p_i=\Tr K_i\rho K_i^\dagger$ and leaves a pure state of $RB$ with marginal $\tau_i=K_i\rho K_i^\dagger/p_i$ on $B$.
We omit outcomes of zero probability.
Positivity of the relative entropy gives
\begin{equation}
 \Tr\rho H=\sum_i p_i\Tr[\tau_i(-\log_2\beta_i)]
 \ge\sum_i p_i S(\tau_i).
\end{equation}
For fixed $\{K_i\}$ the right-hand side is the infimum over the $\beta_i$.
Indeed, take $\beta_i=(1-u)\tau_i+u I_B/\dim B$ and let $u\downarrow0$, which also covers singular $\tau_i$.

We have thus recovered the mean entanglement of a pure-state ensemble on $RB$.
Conversely, every such finite ensemble of the output can be obtained by a rank-one measurement on the environment of a Stinespring dilation applied to $\psi^\rho$~\cite{HJW}.
If the environment state has a proper support, complete the measurement on its orthogonal complement by rank-one projections.
These extra outcomes have zero probability on $\psi^\rho$ and ensure that contracting the dilation with the measurement vectors gives a Kraus representation of the channel on \emph{all} inputs.
Thus
\begin{equation}
 \inf_H \Tr\rho H=\EF(R:B)_{(\id_R\otimes\N)(\psi^\rho)}=f_\N(\rho) .
\end{equation}
The set of attainable $H$ is convex.
To mix two instruments with probabilities $q$ and $1-q$, concatenate their Kraus lists scaled by $\sqrt{q}$ and $\sqrt{1-q}$, retaining their respective reference states.
The input state space is compact and convex, and the payoff is continuous and bilinear.
Sion's theorem~\cite{Sion} therefore gives
\begin{equation}
 F(\N)=\max_\rho\inf_H\Tr\rho H
 =\inf_H\max_\rho\Tr\rho H=\inf_H\|H\|.
\end{equation}
We may therefore fix $\eta>0$ and choose a single finite list with $H\le \lambda I_A$, where $\lambda=F(\N)+\eta$.

\subsection{Making the mean independent of the input}

Alice can apply the instrument $\{K_i\}$ locally, announce $i$, and send the resulting quantum register to Bob.
We specify the entanglement she is to spend by assigning a length $\ell_{ij}=-\log_2 b_{ij}$ in ebits to each eigenvector $j$ of $\beta_i$ with eigenvalue $b_{ij}$.
The normalization of $\beta_i$ gives $\sum_j2^{-\ell_{ij}}=1$, which will allow us to transmit the register coherently, up to rounding of the lengths.
By Eq.~\eqref{eq:seq-price} the mean length on input $\rho$ is $\Tr\rho H$.
Although bounded by $\lambda$, this mean could still reveal information about $\rho$ through the depletion of the battery.

We compensate for any saving by occasionally spending more.
With probability $p\in(0,1)$ Alice sends the original input and Bob applies $\N$ locally.
In this alternative branch, labeled $*$, we assign to the eigenvector of $H$ with eigenvalue $h_j$ the length
\begin{equation}
 \ell_{*j}=\log_2 d_A+\frac{1-p}{p}(\lambda-h_j),\qquad d_A=\dim A .
\end{equation}
Every length is at least $\log_2 d_A$, so $\sum_j2^{-\ell_{*j}}\le1$.
Both alternatives implement the same channel when transmission is perfect.
Their combined mean length operator is
\begin{equation}\label{eq:seq-flat}
\begin{gathered}
 (1-p)H+p\left[(\log_2 d_A)I_A+\frac{1-p}{p}(\lambda I_A-H)\right]
 =a I_A,\\
 a=(1-p)\lambda+p\log_2 d_A .
\end{gathered}
\end{equation}

We next discretize the lengths while preserving the equality of the means.
For a grid spacing $\delta>0$ in ebits set $c=\lceil a/\delta\rceil+1$.
For each length $\ell$ choose a shift $r$ by rounding $y=\ell/\delta+c-a/\delta$ to $\lfloor y\rfloor$ or $\lceil y\rceil$ with probabilities such that $\mathbb E r=y$.
Since $c-a/\delta\ge1$, even rounding down gives $r\delta\ge\ell$.

Alice samples the \emph{entire} list of shifts for the chosen register independently of its quantum state and tells Bob the list.
She never measures the basis label $j$.
For each realization the shifts $r_j$ obey
\begin{equation}
 \sum_j 2^{-\delta r_j}\le1 .
 \label{eq:seq-kraft}
\end{equation}
The mean shift operator is now exactly $c I_A$ in grid units, and $c\delta\le a+2\delta$.
Let $b$ be the largest shift in any list.
All lists are finite, and $b$ is fixed before the number of calls is chosen.

\subsection{Exact transmission with a coherent change of level}

We now give the lengths their operational meaning.
The battery has levels $0\le k\le M$, each corresponding to a maximally entangled state of Schmidt rank $D_k=\lfloor2^{\delta k}\rfloor$,
\begin{equation}
 |e_k\rangle=D_k^{-1/2}\sum_{u=1}^{D_k}|k,u\rangle_{\rm Alice}|k,u\rangle_{\rm Bob}.
\end{equation}
At levels $k\ge b$ the battery can accommodate even the largest shift.
On these \emph{safe} levels, our goal for a fixed list satisfying Eq.~\eqref{eq:seq-kraft} is to realize the map
\begin{equation}
 |j\rangle_{\rm Alice}|e_k\rangle
 \longmapsto |j\rangle_{\rm Bob}|e_{k-r_j}\rangle .
 \label{eq:seq-shift}
\end{equation}
The map must preserve arbitrary superpositions and correlations with a reference.
The key observation is that there are enough Schmidt coordinates at level $k$ to reserve a separate set for each $j$, since $\sum_j D_{k-r_j}\le\lfloor 2^{\delta k}\sum_j2^{-\delta r_j}\rfloor\le D_k$.
Thus we can choose injections $\iota_{kj}:\{1,\ldots,D_{k-r_j}\}\to\{1,\ldots,D_k\}$ with disjoint images as $j$ varies.

It remains to use these sets of coordinates without revealing either the basis label $j$ or the battery level $k$.
We arrange for each possible message to have the same amplitude for every $j,k$ in Eq.~\eqref{eq:seq-shift} after Bob applies his correction.
Let $\omega$ index independent uniform cyclic shifts $\pi_k$ of the $D_k$ positions and independent uniform signs $\sigma_{kj}\in\{-1,1\}$, with joint weight $w_\omega$.
Writing $k'=k-r_j$ in each summand, we take Alice's success operators to be
\begin{equation}
 A_\omega=\sqrt{w_\omega}
 \sum_{k=b}^M\sum_j\sum_{s=1}^{D_{k'}}
 \sigma_{kj}\sqrt{D_k/D_{k'}}\,
 |k',s\rangle\langle j,k,\pi_k(\iota_{kj}(s))| .
 \label{eq:seq-measure}
\end{equation}
In $\sum_\omega A_\omega^\dagger A_\omega$, averaging over signs removes cross terms between different $(k,j)$.
Averaging each rank-$D_{k'}$ coordinate projector over cyclic shifts gives $(D_{k'}/D_k)I_{D_k}$.
The sum is therefore the projector onto the safe levels, tensored with the identity on the input register. A failure outcome on the complementary projector completes the measurement.

Alice sends $\omega$ to Bob. On the used coordinates he applies
\begin{equation}
 |k,\pi_k(\iota_{kj}(s))\rangle
 \longmapsto \sigma_{kj}|j\rangle|k',s\rangle .
\end{equation}
The disjoint images of the injections ensure that the input vectors are distinct, while $j$ and $k'$ determine $k$, so the output vectors are orthonormal.
Bob can therefore extend this map to an isometry.
For every $j,k$ in Eq.~\eqref{eq:seq-shift} we obtain the desired vector times the \emph{same} amplitude $\sqrt{w_\omega}$.
Thus discarding the record $\omega$ preserves coherence.
On failure Alice informs Bob, and he supplies a fixed output for this and all remaining calls.
This defines a causal protocol on the entire input space.

\subsection{The success operator for one call}

To track correlations with the battery it suffices to identify each $|e_k\rangle$ with an abstract level $|k\rangle$.
Let $x$ record the chosen alternative, the instrument outcome if present, and the random list.
Denote by $C_x$ the register to be transmitted ($B$ in the first branch, $A$ in the second).
Alice's branch operator $L_x:A\to C_x$ includes the square roots of the classical probabilities.
It is proportional to $K_i$ or $I_A$, and $\sum_x L_x^\dagger L_x=I_A$.
Let $W_x$ be Bob's isometry, either the identity or a Stinespring dilation of $\N$, with environments embedded in a common space.
Write $P_{xj}$ for the one-dimensional basis projectors on $C_x$ and $r_{xj}$ for their shifts.
Group together all amplitudes that deplete the battery by the same number $r$ of levels,
\begin{equation}
 V_r=\sum_{x,j:\,r_{xj}=r}|x\rangle\otimes W_x P_{xj}L_x,\qquad
 V=\sum_{r=0}^{b}V_r,\qquad Q_r=V_r^\dagger V_r .
\end{equation}
The flag $x$ purifies the classical record, so tracing out this flag and Bob's environment after applying $V$ recovers the ideal channel.
The positive operators $Q_r$ describe the statistics of the shift $r$, which is never measured.
Orthogonality of the flags and basis projectors, together with Eq.~\eqref{eq:seq-flat} and the rounding rule, gives
\begin{equation}
 V_r^\dagger V_s=0\quad(r\ne s),\qquad
 \sum_r Q_r=I_A,\qquad \sum_r r Q_r=c I_A .
 \label{eq:seq-moments}
\end{equation}
Write $\mathcal U|k\rangle=|k-1\rangle$ for translation on integer-indexed sequences, extending finite profiles by zero, and $P$ for the projector onto $b\le k\le M$.
Equation~\eqref{eq:seq-shift} gives the purified success operator
\begin{equation}
 T=\sum_r V_r\otimes \mathcal U^r P,\qquad T^\dagger T= I_A\otimes P .
\end{equation}
Only levels in $[0,M]$ occur in this physical operation.
The abstract translation lets us compare profiles without changing the finite protocol.

\subsection{Uniform error bound}

After several calls the actual battery may be correlated with the tester's memory.
We compare the entire experiment with an ideal one in which the battery moves down by exactly $c$ levels per call and remains independent of the tester.
The initial profile must be broad enough to make these evolutions nearly indistinguishable and narrow enough to cost only a sublinear number of extra Bell pairs.

Set $L=\lceil n^{3/4}\rceil+1$ and $M=nc+2b+L$.
Let $f$ be the normalized vector with amplitudes proportional to $\sin^2(\pi j/(L+1))$ at $j=1,\ldots,L$, zero elsewhere.
For $0\le t\le n$ define $f_t$ by translating $f$ to the levels
\begin{equation}
 k=(n-t)c+b+j,\qquad 1\le j\le L .
\end{equation}
Thus $f_t=\mathcal U^c f_{t-1}$.
We prepare $f_0$ in the encoded basis, using $f_t$ for $t>0$ only in the comparison.

The squared sine vanishes with its first derivative at both endpoints.
Its zero extension as a function of $j/(L+1)$ has Lipschitz first derivative.
Each unnormalized second difference is therefore $O(L^{-2})$, and the norm before normalization is of order $\sqrt L$.
It follows that $\|(\mathcal U-I)^2 f_t\|=O(L^{-2})$.
The moment identities imply $0\le c\le b$.
For every integer $|u|\le b$,
\begin{equation}
 \|[\mathcal U^u-I-u(\mathcal U-I)]f_t\|=O_b(L^{-2}),
\end{equation}
since $z^u-1-u(z-1)$ is divisible by $(z-1)^2$ as a Laurent polynomial and $\mathcal U$ is unitary on integer-indexed sequences.
The subscript $b$ allows the implicit constant to depend on the largest shift.

Consider a vector $v$ on the input and an arbitrary reference, suppressing identities on the latter.
The padding at both ends ensures that $\mathcal U^{-r}f_t$ is supported on the safe interval for $1\le t\le n$ and $0\le r\le b$.
Applying the adjoint of the success operator to the ideal output therefore gives
\begin{align}
&T^\dagger(Vv\otimes f_t)
 =\sum_r Q_r v\otimes \mathcal U^{c-r}f_{t-1} \nonumber\\
 &\quad=v\otimes f_{t-1}
 +\left[\sum_r(c-r)Q_r\right]v\otimes(\mathcal U-I)f_{t-1}\nonumber\\
 &\qquad+O_b(L^{-2})\|v\| .
 \label{eq:seq-overlap}
\end{align}
The last term denotes a vector bounded in norm as indicated, uniformly in the reference dimension.
We now see why the mean shift had to be independent of the input.
The coefficient in square brackets vanishes \emph{as an operator} by Eq.~\eqref{eq:seq-moments}, so the cancellation holds for every $v$.

To apply this observation to an adaptive tester, purify all its operations and retain every environment.
After call $t$ compare the subnormalized vector of the simulated interaction on success so far with the ideal interaction vector tensored with $f_t$.
Their overlap starts at one and is preserved by the tester's intervening isometries.
At each call we move $T$ to the ideal side of the inner product.
Since the success vector has norm at most one, Eq.~\eqref{eq:seq-overlap} bounds the change in overlap by $C_b/L^2$ for a constant $C_b$ independent of the tester.
Only the \emph{ideal} vector needs to factorize across the battery and the rest.

After $n$ calls the real part of the overlap is at least $1-C_b n/L^2$.
Giving the failure histories orthogonal flags and the ideal interaction the success flag preserves this overlap for the normalized purifications.
The pure-state trace distance formula and contractivity under partial trace bound the tester's error by $\sqrt{2C_b n}/L$ for all sufficiently large $n$.
This bound tends to zero uniformly over testers.

It remains to account for the initial battery, whose Schmidt rank is at most $\sum_{k=0}^M D_k$.
By pure-state majorization~\cite{Nielsen}, Alice and Bob can prepare it exactly by one-way LOCC from
\begin{equation}
 m_n=\left\lceil\log_2\sum_{k=0}^M D_k\right\rceil
 \le \delta M+\log_2(M+1)+1
\end{equation}
Bell pairs before the first input arrives.
At fixed $\eta,p,\delta$, this gives $\limsup_n m_n/n\le c\delta\le (1-p)(F(\N)+\eta)+p\log_2 d_A+2\delta$.
The largest shift $b$ may grow as we decrease $\eta,p,\delta$.
Taking the limit in $n$ first allows us to make all three parameters arbitrarily small, proving Eq.~\eqref{eq:seq-upper}.
%
\section{Finite evaluation and error bounds}\label{app:finite}

Theorem~\ref{main} leaves us with an optimization over ensembles of a single state.
We give two ways to perform it.
The first fixes the number of pure states in terms of the rank of $\rho$.
The second replaces the optimization by a semidefinite program with a prescribed error.
The same program can be adapted to bound both simulation costs for a channel with a qubit output.

\subsection{An exact optimization at fixed rank}

Let $\rho$ on $\mathbb C^2\otimes\mathbb C^d$ have positive eigenvalues
$\lambda_1,\ldots,\lambda_r$ with orthonormal eigenvectors
$|e_1\rangle,\ldots,|e_r\rangle$. Write $Z_k$ for the $2\times d$
coefficient matrix of $|e_k\rangle$ in a product basis.
For $V\in\mathbb C^{r^2\times r}$ with $V^\dagger V=I_r$, set
\begin{equation}
 M_i=\sum_{k=1}^r V_{ik}\sqrt{\lambda_k}\,Z_k,\qquad
 B_i=M_iM_i^\dagger,\qquad p_i=\Tr B_i .
\end{equation}
Here $M_i$ represents a subnormalized pure state in the ensemble,
with probability $p_i$ and reduced qubit state $B_i/p_i$ whenever
$p_i>0$. We obtain
\begin{equation}\label{eq:finite-hjw}
 \EC(\rho)=
 \min_{V^\dagger V=I_r}\ \sum_{i:p_i>0}p_i
 H_2\!\left(\frac{1+\sqrt{1-4\det(B_i)/p_i^2}}{2}\right).
\end{equation}
Indeed, an optimal finite ensemble exists by compactness of the convex
hull of the graph of the pure-state entropy on the support of $\rho$.
If it has more than $r^2$ terms, its rank-one projectors are linearly
dependent over the reals. Varying the weights along such a dependence
leaves the state fixed. The objective is linear in the weights, so one
can move to an endpoint without increasing it and remove a term.
Repeating this procedure and padding with zeros as needed gives a
list of length $r^2$. The ensemble parametrization of
Hughston, Jozsa, and Wootters~\cite{HJW} gives exactly the matrices $M_i$.
The number inside $H_2$ is the larger eigenvalue of $B_i/p_i$.
Each term extends continuously by zero at $p_i=0$ since it lies in
$[0,p_i]$.

\subsection{A grid of qubit reference states}

The difficulty with Eq.~\eqref{eq:finite-hjw} is that the qubit entropy
depends nonlinearly on each ensemble member. We can replace it with
the infimum of a family of linear functions by introducing a reference
qubit state, just as in Appendix~\ref{app:seq}. Let $\boldsymbol{\sigma}$ denote the
vector of Pauli matrices. For
$x\in\mathbb R^3$ define
\begin{equation}
\begin{aligned}
 a(x)&=\ln(2\cosh |x|),\\
 \tau_x&=\exp\!\big(x\cdot\boldsymbol{\sigma}-a(x)I_2\big),\\
 L(x)&=-\log_2\tau_x=\frac{a(x)I_2-x\cdot\boldsymbol{\sigma}}{\ln 2}.
\end{aligned}
\end{equation}
Here $a(x)$ normalizes the reference state $\tau_x$. For a qubit
state $\omega=(I_2+u\cdot\boldsymbol{\sigma})/2$, the cross entropy
$\Tr[\omega L(x)]$ equals $(a(x)-x\cdot u)/\ln 2$. Its infimum over
$x$ is $S(\omega)$. Indeed, aligning $x$ with the Bloch vector $u$
and minimizing over $|x|$ gives the optimal radius
$t_*=\operatorname{arctanh}|u|$ for $|u|<1$, including $x=0$ for
the maximally mixed state. For a pure state the infimum is approached
as $|x|\to\infty$, so we set $t_*=\infty$.

Take a Cartesian grid $\mathcal G$ on $[-R,R]^3$ including both
endpoints of each coordinate interval, with maximum spacing $\Delta$.
Uniformly over qubit states,
\begin{equation}\label{eq:finite-grid}
\begin{gathered}
 0\le \min_{g\in\mathcal G}\Tr[\omega L(g)]-S(\omega)
 \le \delta(R,\Delta),\\
 \delta(R,\Delta)=\frac{\ln(1+e^{-2R})+3\Delta^2/8}{\ln 2}.
\end{gathered}
\end{equation}
The two terms in the numerator account for truncating the optimal
radius to $R$ and moving to a grid point, respectively.
If $t_*>R$, truncation increases $a(x)-x\cdot u$ by
\begin{equation}
 \int_R^{t_*} (|u|-\tanh t)\,\mathrm dt
 \le \int_R^\infty (1-\tanh t)\,\mathrm dt
 =\ln(1+e^{-2R}).
\end{equation}
Denote the point at radius $\min(t_*,R)$ by $y$. Round each
coordinate at random to one of its neighboring grid values with
probabilities that preserve the mean. The resulting vertex $G$ satisfies
$\mathbb E G=y$ and $\mathbb E|G-y|^2\le 3\Delta^2/4$.
The radial and tangential eigenvalues of $\nabla^2 a(x)$ are
$1/\cosh^2 |x|$ and $\tanh |x|/|x|$, both at most one, with their
continuous values at zero. Since the linear term in the Taylor expansion
about $y$ averages to zero, the mean increase in $a(x)-x\cdot u$ is at
most $\tfrac12\mathbb E|G-y|^2\le 3\Delta^2/8$. At least one vertex
does as well as the mean, proving Eq.~\eqref{eq:finite-grid} even for
pure states.

\subsection{State program and its dual}

Once we assign a grid point $g$ to each ensemble member, we need
only keep the sum $\rho_g$ of the subnormalized states assigned to
$g$. Their total cross entropy is a linear function of $\rho_g$.
Let $P$ project onto the support of $\rho$, set
$A(x)=P(L(x)\otimes I_d)P$, and take all matrix inequalities in this
subsection on that support. The primal and dual programs are
\begin{align}
 U_{\mathcal G}(\rho)
 &=\min_{\rho_g\succeq0,\ \sum_g\rho_g=\rho}
       \sum_{g\in\mathcal G}\Tr[\rho_g A(g)] \notag\\
 &=\max_{X=X^\dagger}
       \big\{\Tr(\rho X)\,\big|\, X\preceq A(g)
                    \ \text{for all }g\in\mathcal G\big\}.
 \label{eq:finite-state}
\end{align}
The dual variable $X$ enforces the sum constraint. Both programs are
strictly feasible on the support, as witnessed by
$\rho_g=\rho/|\mathcal G|$ and $X=-P$, so their optima agree and
are attained. The error is bounded by
\begin{equation}\label{eq:finite-state-error}
 U_{\mathcal G}(\rho)-\delta(R,\Delta)\le \EC(\rho)\le U_{\mathcal G}(\rho).
\end{equation}
For the right inequality, split every $\rho_g$ into subnormalized
pure states. On each of them the chosen cross entropy bounds the
qubit entropy from above. For the left inequality, start with an
optimal pure ensemble and group its terms according to a minimizing
grid point in Eq.~\eqref{eq:finite-grid}. The weights sum to one, so
the total excess is at most $\delta(R,\Delta)$.

Replacing $\mathcal G$ by all of $\mathbb R^3$ in the dual of
Eq.~\eqref{eq:finite-state} gives $\EC(\rho)$ exactly. In fact its
constraints say that the linear functional $X$ lies below the
entanglement entropy on every pure state in the support. It thus lies
below the convex roof. Conversely, since $\rho$ is an interior point
relative to the state space on its support, the finite convex roof has
a supporting affine functional there. Absorbing its constant term into
a multiple of $P$ gives a feasible $X$ attaining the roof at $\rho$.
This is the supporting operator we use in Appendix~\ref{app:fixed}.
For a singular state the dual constraints here apply only on its support.

\subsection{One program for all inputs of a qubit-output channel}

For a channel $\N:A\to B$ with $\dim B=2$ we could apply the state
program to each reference--output pair and then maximize over the
input. We can avoid this outer optimization by decomposing the Choi
matrix of the channel itself. It is convenient to use the unnormalized
matrix $J=d_A J_\N=\sum_{k,l}|k\rangle\langle l|\otimes\N(|k\rangle
\langle l|)$ on $A'\otimes B$, where $A'$ is a copy of $A$, so
$\Tr_B J=I_{A'}$. Define
\begin{equation}\label{eq:finite-channel}
 U_{\mathcal G}(\mathcal N)=
 \min_{\{J_g\},\,t}\left\{t\ \middle|\
 \begin{aligned}
 &J_g\succeq0,\qquad \sum_{g\in\mathcal G}J_g=J,\\
 &\sum_{g\in\mathcal G}\Tr_B[(I_{A'}\otimes L(g))J_g]\preceq t I_{A'}
 \end{aligned}\right\}.
\end{equation}
The partial traces here are Hermitian by cyclicity on the traced
factor. We claim that this single program approximates the common
simulation cost $F(\N)$ of Theorem~\ref{thm:cost} within the same
tolerance as before,
\begin{equation}\label{eq:finite-channel-error}
 U_{\mathcal G}(\mathcal N)-\delta(R,\Delta)
 \le F(\mathcal N)\le U_{\mathcal G}(\mathcal N).
\end{equation}

For an input density matrix $\gamma$ on $A$, put
$D_\gamma=\sqrt{\gamma^\top}\otimes I_B$ with the transpose
in the Choi basis. The output on a purification is
$\Omega_\gamma=D_\gamma J D_\gamma$ up to a reference isometry,
so $\EF(A':B)_{\Omega_\gamma}=f_\N(\gamma)$.
Every positive decomposition $J=\sum_g J_g$ induces one of
$\Omega_\gamma$ with terms $D_\gamma J_g D_\gamma$. Conversely, if
$\gamma$ is invertible, we can recover the $J_g$ by undoing this
transformation. For a singular input we need to account for the
directions that $D_\gamma$ annihilates.

Given $\Omega_\gamma=\sum_g\omega_g$ with
$\omega_g\succeq0$, let $T=D_\gamma\sqrt J$ and
$Q_g=T^+\omega_g(T^+)^\dagger$, where $T^+$ is the Moore--Penrose
inverse. The $Q_g$ sum to the projection onto the range of $T^\dagger$,
and $TQ_gT^\dagger=\omega_g$ since $\omega_g$ is supported on the
range of $T$. Add the complementary projection to any one $Q_g$.
This leaves the congruences unchanged and gives
$J_g=\sqrt J\,Q_g\sqrt J$ summing to $J$.

Consequently the state program, with the qubit on the second factor,
has value
\begin{equation}
 U_{\mathcal G}(\Omega_\gamma)=
 \min_{J_g\succeq0,\ \sum_g J_g=J}
 \sum_{g\in\mathcal G}
 \Tr[(\gamma^\top\otimes L(g))J_g].
\end{equation}
The expression is bilinear on two compact convex sets. Sion's minimax
theorem~\cite{Sion} allows the maximum over $\gamma$ to pass through
the minimum. The inner maximum is then the largest eigenvalue of the
sum of partial traces in Eq.~\eqref{eq:finite-channel}. This proves
$U_{\mathcal G}(\mathcal N)=\max_\gamma U_{\mathcal G}(\Omega_\gamma)$.
Maximizing the uniform state bounds proves
Eq.~\eqref{eq:finite-channel-error}.

For example, to make the discretization error at most $\varepsilon$
ebits for $0<\varepsilon<1$, one can take
$R=\tfrac12\ln(2/(\varepsilon\ln 2))$ and
$\Delta\le\sqrt{4\varepsilon\ln 2/3}$. A uniform grid then needs
$O(\varepsilon^{-3/2}\ln^3(1/\varepsilon))$ points as
$\varepsilon\downarrow0$, independently of the qudit dimension.
The matrix sizes still depend on that dimension, and in a numerical
implementation any optimization error must be added to the
discretization error.
%
\section{Proof of Theorem~\ref{thm:fixed}}\label{app:fixed}

We first determine the best fidelity Alice and Bob can attain when they choose a decomposition separately for each copy.
To see whether a joint decomposition can do better, we then derive an upper bound that applies to every preparation with the same supply of Bell pairs.
At full rank the two bounds agree to second order.
When two optimal ensembles have different variances, we construct a joint decomposition that improves on the independent choice.

\subsection{Independent ensembles}

We first recall why Eq.~\eqref{eq:fixedroof} allows both truncation and a change of probabilities.
Starting from $\Phi_M$, Alice and Bob can prepare precisely the mixtures of pure states of Schmidt rank at most $M$~\cite{Nielsen,TerhalHorodecki}.
Fix a decomposition of such an output with probabilities $q_j$.
By Uhlmann's theorem~\cite{Uhlmann}, we may fix the corresponding purification of the output and vary the purification of the target, enlarging the purifying register as needed.
The latter choice amounts to choosing an ensemble $\{p_j,\psi_j\}$ of the target.
For each $j$, the largest overlap with the output vector is $\sqrt{K_M(\psi_j)}$, attained by normalized Schmidt truncation.
Optimizing next over the output probabilities gives
\[
 \max_q\left(\sum_j\sqrt{p_j q_j K_M(\psi_j)}\right)^2
 =\sum_jp_j K_M(\psi_j)
\]
by Cauchy--Schwarz, with $q_j$ proportional to $p_jK_M(\psi_j)$.
Maximizing over the target ensemble gives Eq.~\eqref{eq:fixedroof}~\cite{BuscemiDatta,TheurerFangGour}.

For any ensemble of a target, let $Z$ again denote minus the binary logarithm of the sampled Schmidt probability.
For $u>0$ we have
\begin{align}
 \Pr\{Z\le\log_2M\}
 &\le\sum_jp_j K_M(\psi_j)\nonumber\\
 &\le\Pr\{Z\le\log_2M+u\}+2^{-u}.
 \label{eq:fixedthreshold}
\end{align}
There are at most $M$ probabilities of size at least $1/M$, and the retained probabilities below $2^{-u}/M$ contribute at most $2^{-u}$ in total.
For independent ensembles $Z$ is a sum of independent random variables.

Fix $b\in\mathbb R$ and a sequence of integers $M_n$ with
\begin{equation}
 b_n=\frac{\log_2 M_n-nE}{\sqrt n}\longrightarrow b .
 \label{eq:fixedscale}
\end{equation}
Suppose first that $0<E<1$.
The set of triples consisting of the average state and the first two raw moments of the single-copy variable is compact.
It is the convex hull of a continuous image of the pure states, since $x(\log_2 x)^k$ vanishes at zero by continuity for $k=1,2$.
Thus finite ensembles attain the extrema, and the variances at mean $E$ fill $[V_-,V_+]$.
Here $V_->0$, since a constant $Z$ requires a uniform distribution on one or two points.

Under the restriction to independent ensembles, the optimal squared fidelity at $M_n$ converges to
\begin{equation}
 B(b)=\max_{\nu\in\{V_-,V_+\}}\Phi_{\rm G}(b/\sqrt\nu).
 \label{eq:fixedind}
\end{equation}
Repeating either extremal ensemble proves achievability by Eq.~\eqref{eq:fixedthreshold} with $u=n^{1/4}$ and the central limit theorem.
Conversely, take any sequence of product ensembles and pass to a subsequence along which the excess of the total mean over $nE$, divided by $\sqrt n$, tends to $c\in[0,\infty]$.
The single-copy third absolute moments are uniformly bounded since each conditional spectrum has at most two entries and $x|\log_2 x|^3$ is bounded on $[0,1]$ by continuity.
If $c=\infty$, Chebyshev's inequality gives a vanishing squared fidelity.
Otherwise the fraction of sites with mean exceeding $E$ by any fixed positive amount tends to zero.
By compactness, every limit point $\nu$ of the average variance belongs to $[V_-,V_+]$.
Along a further subsequence realizing such a limit, the Lyapunov central limit theorem gives the limiting squared fidelity $\Phi_{\rm G}((b-c)/\sqrt\nu)\le B(b)$.
This proves Eq.~\eqref{eq:fixedind}, and monotonicity gives
\begin{equation}
 m_{n,\mathrm{ind}}^\eps
 =nE+\sqrt n\, B^{-1}(1-\eps)+o(\sqrt n).
 \label{eq:fixedinverse}
\end{equation}

\subsection{A test for all preparations}

A product ensemble gives us a sum of independent random variables to which we can apply the central limit theorem.
For an arbitrary decomposition of $\rho^{\otimes n}$ we lose this independence.
Our strategy is to use a single observable whose statistics on the \emph{target state} are still those of a sum of independent variables, and to bound the probability of large outcomes on every state Alice and Bob can prepare.

Let $W$ be any Hermitian operator on $AB$ satisfying
\begin{equation}
 \bra\psi W\ket\psi\le S(\psi_A)
 \quad\text{for every unit vector }\ket\psi.
 \label{eq:fixedwitness}
\end{equation}
The supremum of $\Tr\rho W$ over these operators is $E$ by convex duality for the closed convex roof.
At full rank it is attained, since a finite convex function has a supporting affine function at every relative interior point.
The constant term is absorbed into $W$.

Write $L_n=\sum_{i=1}^n W_i$, where $W_i$ acts on pair $i$.
For any unit vector $\ket\phi$ of Schmidt rank $r$ across the two laboratories, Theorem~\ref{main} gives
\begin{equation}
 \bra\phi L_n\ket\phi\le \sum_i\EF(\phi_{A_iB_i})
 \le S(\phi_{A^n})\le\log_2 r .
 \label{eq:fixedmean}
\end{equation}
The mean in Eq.~\eqref{eq:fixedmean} does not by itself tell us how often $L_n$ can exceed the available budget.
To bound this probability, we apply the same inequality to a vector in which the large outcomes have been amplified by a polynomial in $L_n$.
We must keep track of the increase in Schmidt rank caused by this step.

Indeed, let $p$ be a real polynomial of degree at most $k$.
Each term in $p(L_n)$ acts on at most $k$ pairs.
In an expansion in Pauli strings on Alice's side, nonidentity factors can occur only on these pairs.
Grouping by Pauli string gives at most
\[
 D_{n,k}=\sum_{j=0}^k\binom{n}{j}3^j
\]
product operators across the cut.
For $r\le M$ the vector $p(L_n)\ket\phi$ thus has Schmidt rank at most $MD_{n,k}$.
Putting $a=\log_2(MD_{n,k})$, we obtain
\begin{equation}
 \bra\phi (L_n-aI)p(L_n)^2\ket\phi\le0 .
 \label{eq:fixedpoly}
\end{equation}

Take $\ell<\min\{0,\lambda_{\min}(W)\}$ and choose
\[
 p(x)=T_k\!\left(1+2\frac{x-a}{a-n\ell}\right),
\]
where $T_k$ is the Chebyshev polynomial of the first kind.
Its modulus is at most one on $[n\ell,a]$ and it increases above $a$.
For $s>0$ and $Q=\mathbf 1_{\{L_n\ge a+s\}}$, Eq.~\eqref{eq:fixedpoly} implies
\begin{equation}
 \bra\phi Q\ket\phi\le\frac{a-n\ell}{s\,p(a+s)^2}=:\eta .
 \label{eq:fixedtail}
\end{equation}
The bound passes to every mixture $\omega$ obtainable from $\Phi_M$.
Measuring $\{Q,I-Q\}$ on $\omega$ and on $\rho^{\otimes n}$ can only increase the fidelity, so
\begin{equation}
 \sqrt{\mathcal F_M(\rho^{\otimes n})}
 \le\sqrt{\Tr[\rho^{\otimes n}(I-Q)]}+\sqrt\eta .
 \label{eq:fixedtest}
\end{equation}

For $0\le R<E$, choose a fixed $W$ with $\Tr\rho W>R$ and $M\le2^{nR}$.
Take $k=\lfloor\alpha n\rfloor$ and $s=\beta n$ for small fixed $\alpha,\beta>0$.
Since $n^{-1}\log_2D_{n,k}\le H_2(\alpha)+\alpha\log_2 3$ for $\alpha<1/2$, we can keep $(a+s)/n$ strictly below $\Tr\rho W$ by a fixed margin.
The first term in Eq.~\eqref{eq:fixedtest} is exponentially small by concentration of the sum of independent bounded outcomes of measuring $W$.
So is the second, since $T_k(\cosh x)=\cosh(kx)$.
This proves the exponential strong converse.
Together with dilution at any rate above $E$ it gives the fixed-error rate for every $\rho$.
For the strong-converse exponent of entanglement dilution, see also Ref.~\cite{GaoRenyi}.

For the finer scale~\eqref{eq:fixedscale}, suppose that $\Tr\rho W=E$.
Choose $k=\lceil n^{1/3}\rceil$ and $s=\delta\sqrt n$ with $\delta>0$ fixed.
Then $\log_2D_{n,k}=O(k\log n)=o(\sqrt n)$, while
\[
 k\,\operatorname{arcosh}\!\left(1+\frac{2s}{a-n\ell}\right)
 \ge c_\delta n^{1/12}
\]
for some $c_\delta>0$ and all sufficiently large $n$.
Hence $\eta\to0$.
Writing $V_W=\Tr[\rho(W-EI)^2]$, the central limit theorem in Eq.~\eqref{eq:fixedtest} and then $\delta\downarrow0$ give, for $V_W>0$,
\begin{equation}
 \limsup_n\mathcal F_{M_n}(\rho^{\otimes n})
 \le\Phi_{\rm G}(b/\sqrt{V_W}).
 \label{eq:fixedupper}
\end{equation}

\subsection{Why the variance is unique at full rank}

Our upper bound in Eq.~\eqref{eq:fixedupper} depends on the variance of $W$ in $\rho$.
The fidelity achieved by independent ensembles in Eq.~\eqref{eq:fixedind} depends instead on the variance of $Z$ in an optimal ensemble.
To see why these variances agree at full rank, we examine the action of $W$ on each member of an optimal ensemble.
More generally, let $\mathcal H$ be a subspace containing $\supp\rho$, with projector $P$.
Suppose that $\Tr\rho W=E$ and that Eq.~\eqref{eq:fixedwitness} holds on $\mathcal H$, where we take $W=PWP$.
Such a $W$ always exists for $\mathcal H=\supp\rho$ by the continuous dual in Appendix~\ref{app:finite}.
For an optimal ensemble define
\[
 H_j=(-\log_2\psi_{j,A})\otimes I_B,
\]
taking the logarithm on the support and extending it by zero.
The bound is tight on each $\ket{\psi_j}$ of positive weight.
Differentiating at this minimum gives
\begin{equation}
 W\ket{\psi_j}=P H_j\ket{\psi_j}.
 \label{eq:fixedcontact}
\end{equation}
Indeed, the homogeneous extension of the entropy to a vector $x$ is
$-\Tr X\log_2 X+(\Tr X)\log_2\Tr X$, with $X=\Tr_B\proj{x}$.
At a unit vector its differential in direction $y$ is $2\operatorname{Re}\bra y H_x\ket x$, with $H_x$ defined as above.
This remains true at zero Schmidt coefficients since $s^2\log_2 s^2$ has derivative zero at $s=0$.
Since the vectors of any optimal ensemble span $\supp\rho$, Eq.~\eqref{eq:fixedcontact} determines $W$ uniquely when $\mathcal H=\supp\rho$.

The vector $(H_j-EI)\ket{\psi_j}$ has squared norm equal to the conditional mean of $(Z-E)^2$ given $j$.
Resolving it into components inside and outside $\mathcal H$ and averaging, we obtain
\begin{equation}
 \operatorname{Var}Z=V_W+
 \sum_jp_j\|(I-P)H_j\ket{\psi_j}\|^2 .
 \label{eq:fixedvariance}
\end{equation}
For a global supporting operator we can take $P=I$.
Thus $V_-=V_+=V_W$, and for $0<E<1$ the lower bound in Eq.~\eqref{eq:fixedind} agrees with the upper bound in Eq.~\eqref{eq:fixedupper}.
Inverting the limiting distribution proves Eq.~\eqref{eq:fixedgauss}.

The endpoints are elementary at any rank.
If $E=0$, the state is separable and $m_n^\eps=0$.
If $E=1$, every ray in its support has one ebit of entanglement since it can appear in a decomposition.
By polarization, $\Tr_B\ket x\bra y=\langle y|x\rangle I/2$ for any $x,y$ in the support.
Taking tensor products shows that every unit vector in its $n$th tensor power has reduced state $I/2^n$ on Alice's side.
In this case Eq.~\eqref{eq:fixedroof} gives $\mathcal F_M(\rho^{\otimes n})=\min\{1,M/2^n\}$.
The correction of order $\sqrt n$ therefore vanishes at both endpoints.

A global supporting operator also exists for some entangled states of less than full rank.
For example, for two qubits let $\beta(x,y)=x^\top(\sigma_y\otimes\sigma_y)y$ denote the spin-flip bilinear form.
If its restriction to $\mathcal H=\supp\rho$ is nondegenerate, every $x$ decomposes uniquely as $u+v$ with $u\in\mathcal H$ and $\beta(\mathcal H,v)=0$.
Take a supporting quadratic form $q$ for the concurrence roof on $\mathcal H$ at $\rho$.
Then
\[
 q(u)-\|v\|^2\le|\beta(u,u)|-|\beta(v,v)|
 \le|\beta(x,x)|.
\]
The left side is a Hermitian form in $x$ and still supports the concurrence at $\rho$.
Composing with the tangent to the increasing convex function $\mathcal W$ at $C_\rho$ gives a global supporting operator for $\EF$~\cite{Wootters}.
For arbitrary two-qubit states Wootters' formula and strict convexity already imply that all optimal ensembles have a common variance.
A global supporting operator can nevertheless fail to exist.
For instance, take $\rho=(1-p)\proj{00}+p\proj{\Psi^+}$ with $\ket{\Psi^+}=(\ket{01}+\ket{10})/\sqrt2$ and $0<p<1$.
The state $(\rho+t^2\proj{11})/(1+t^2)$ differs from $\rho$ by $O(t^2)$ in trace norm, yet for small $t>0$ its concurrence is $(p-2t\sqrt{1-p})/(1+t^2)$~\cite{Wootters}.
The resulting linear decrease of $\EF$ precludes a global affine lower bound tight at $\rho$.

\subsection{Choosing between two optimal ensembles}

Suppose $V_-<V_+$.
When we choose an ensemble for each copy independently, we have to commit to these choices before we know whether the budget will suffice.
We will instead construct a single decomposition whose two parts use different ensembles.
The idea is to isolate a fluctuation common to both choices.
In the Gaussian limit of Eq.~\eqref{eq:fixedlimit}, the remaining fluctuation is independent of the common one and its variance depends on the ensemble.

Take $\mathcal H=\supp\rho$ and let $X=W-EI$ on $\mathcal H$.
If $X=0$, every member of every optimal ensemble has entropy $E$ and hence the same qubit spectrum, contrary to our hypothesis.

Define a Hermitian operator $R$ and an operator $D$ on $\mathcal H$ by
\begin{equation}
 \tfrac12(\rho R+R\rho)=\sqrt\rho X\sqrt\rho,\qquad
 D=\sqrt\rho R\rho^{-1/2}.
 \label{eq:fixedR}
\end{equation}
The first equation has a unique solution since $\rho$ is invertible there.
Both operators have mean zero in $\rho$.
Writing $v=\Tr\rho R^2$, we have
\begin{equation}
 0<v=\Tr\rho D^\dagger D=\Tr\rho D^2
 =\Tr\rho X D\le V_W\le V_- .
 \label{eq:fixedv}
\end{equation}
Indeed the mixed trace equals $\Tr(\sqrt\rho X\sqrt\rho R)$ by cyclicity.
Now use Eq.~\eqref{eq:fixedR}, Cauchy--Schwarz and Eq.~\eqref{eq:fixedvariance}.

Let $\rho_n=\rho^{\otimes n}$, $R_n=n^{-1/2}\sum_i R_i$, and
$F_-=\mathbf 1_{\{R_n\le b\}}$, $F_+=I-F_-$ on $\mathcal H^{\otimes n}$.
Fix two finite optimal ensembles attaining $V_-$ and $V_+$.
For each sign take every word $\ket{\psi_J}=\bigotimes_i\ket{\psi_{j_i}}$ from the corresponding product ensemble, with probability $p_J=\prod_i p_{j_i}$, and form the subnormalized vector
\[
 \sqrt{p_J}\,\rho_n^{1/2}F_\pm\rho_n^{-1/2}\ket{\psi_J}.
\]
The two lists together decompose $\rho_n$ exactly.
Indeed, summing the outer products in each list gives $\rho_n^{1/2}F_\pm\rho_n^{1/2}$.
The filters specify a decomposition of the target and do not have to be implemented as local operations.

To lower bound the retained weight we can choose any subspace of dimension at most $M_n$ on Alice's side for each vector.
For $n\ge2$ put
\begin{align*}
 \tau_{j,n}&=(1-n^{-2})\psi_{j,A}+n^{-2}I/2,\\
 Z_{j,n}&=(-\log_2\tau_{j,n})\otimes I_B-EI,\\
 T_J&=n^{-1/2}\sum_i Z_{j_i,n}^{(i)} .
\end{align*}
Use the projector $\mathbf 1_{\{T_J\le b_n\}}$.
On Alice's side this selects eigenvalues of $\bigotimes_i\tau_{j_i,n}$ at least $1/M_n$, as required.
Smoothing keeps the logarithms bounded by $O(\log n)$ even for product states.

We must now estimate how much weight passes both restrictions, the choice of a sign through $F_\pm$ and the truncation through $T_J$.
The corresponding operators need not commute, so we keep them in their original order and evaluate the retained weight for one sign at a time.
Write $\nu$ for the variance of the ensemble used for that sign.
For a function $f$ let
\[
 A_n(f)=\rho_n^{1/2}f(R_n)\rho_n^{-1/2}.
\]
For $f_s(y)=e^{isy}$ this equals $e^{isD_n}$ on the support, with $D_n=n^{-1/2}\sum_i D_i$ and $D$ extended by zero.
For real $s,t,r$ put
\[
 B_{j,n}=e^{-isD^\dagger/\sqrt n}
 e^{it Z_{j,n}/\sqrt n}e^{irD/\sqrt n}.
\]
Independence gives
\begin{align}
 &\sum_J p_J\bra{\psi_J} A_n(f_s)^\dagger
 e^{itT_J}A_n(f_r)\ket{\psi_J}\nonumber\\
 &\quad=\left(\sum_jp_j\bra{\psi_j}B_{j,n}\ket{\psi_j}\right)^n
 \nonumber\\
 &\quad\longrightarrow
 \exp\!\left[-\tfrac12\{v(r-s)^2+2vt(r-s)+\nu t^2\}\right].
 \label{eq:fixedlimit}
\end{align}
To see this, expand through second order.
On each of the finitely many kets, $Z_{j,n}\ket{\psi_j}$ differs from $(H_j-EI)\ket{\psi_j}$ by $O(n^{-2})$.
Thus the averaged first moment of $Z_{j,n}$ tends to zero at that rate and the second moment tends to $\nu$.
The ordered mixed moment tends to $\Tr\rho XD=v$ by Eq.~\eqref{eq:fixedcontact}, and its adjoint has the same limit.
Equation~\eqref{eq:fixedv} gives the other terms.
The remainder inside the parentheses is $O(n^{-3/2}\log^3 n)$.

Let $Y$ and $U$ be independent centered normal variables of variances $v$ and $\nu-v$, allowing $U=0$.
The limit in Eq.~\eqref{eq:fixedlimit} is the characteristic function of $(Y,Y+U)$ at $(r-s,t)$.
By linearity and the continuity theorem for finite positive measures, for any finite sum $f$ of exponentials with complex coefficients,
\begin{align}
 &\sum_Jp_J\|\mathbf 1_{\{T_J\le b_n\}} A_n(f)\ket{\psi_J}\|^2
 \nonumber\\
 &\qquad\longrightarrow
 \av\big[|f(Y)|^2\mathbf 1_{\{Y+U\le b\}}\big].
 \label{eq:fixedproject}
\end{align}
There is no atom at the threshold because $\nu>0$.
The same limit holds for either half-line indicator $g$ used in $F_\pm$.
Indeed, without the projection the squared norm of the approximation error, averaged over words, is exactly
$\Tr[\rho_n|g-f|^2(R_n)]$.
This converges to $\av|g(Y)-f(Y)|^2$ by the ordinary central limit theorem since $v>0$.
Finite sums of exponentials are dense in this Gaussian $L^2$ space by uniqueness of the Fourier transform.
Projection is contractive, proving the extension.

Write $G_d(x)=\Phi_{\rm G}(x/\sqrt d)$ for $d>0$ and $G_0(x)=\mathbf 1_{\{x\ge0\}}$.
For $Y\le b$ the smaller residual variance gives the larger conditional probability, and for $Y>b$ the larger variance does.
Adding Eq.~\eqref{eq:fixedproject} for the two lists yields
\begin{align}
 \liminf_n\mathcal F_{M_n}(\rho_n)&\ge C_v(b),\nonumber\\
 C_v(b)&=\av\max_{\nu\in\{V_-,V_+\}}
 G_{\nu-v}(b-Y).
 \label{eq:fixedcurve}
\end{align}
For each fixed $\nu$, the sum $Y+U$ has variance $\nu$, so $\av G_{\nu-v}(b-Y)=\Phi_{\rm G}(b/\sqrt{\nu})$.
Each of the two variances gives a strictly larger conditional probability than the other on one of the two half-lines, both of positive probability.
Taking the maximum outside the expectation would give $B(b)$, so $C_v(b)>B(b)$ for every finite $b$.
Since $Y$ has a density, $C_v$ is continuous.
At $b=B^{-1}(1-\eps)$ we may therefore decrease $b$ by a fixed positive amount and still exceed $1-\eps$.
Equation~\eqref{eq:fixedinverse} proves Eq.~\eqref{eq:fixedgain}.

\section{Two optimal ensembles with different fluctuations}
\label{app:fixedexample}

We seek two decompositions of the same state.
In one, every pure state has the same entanglement.
In the other, the entanglement takes two different values with the same average.
To prove both decompositions optimal at once, we will find a single lower bound on the entanglement that is linear in the state and tight on every member of both ensembles.

We construct the four-dimensional support of the state as the range of an isometry from $\mathbb C^4$ to $\mathbb C^2\otimes\mathbb C^8$.
Tracing out the second system gives a channel with qubit output.
The entanglement of each pure state in the support is then just the output entropy of this channel on the corresponding input.
The entropy of a qubit with Bloch radius $r$ is $h(r)=H_2((1+r)/2)$.
Define $f$ by $f(h(r))=r^2$ for $0\le r\le1$.
It is strictly concave, since
$f'(h(r))=-2r\ln 2/\ata r$ decreases with $h(r)$.
Set $a=1/4$, $c=2/3$, $h_i=h(i)$ for $i=a,c$, and $\Delta=h_a-h_c$.

We split the input into two orthogonal two-dimensional subspaces labeled $a$ and $c$.
For a pure input with weight $s$ in the first subspace we want the output entropy to be at least $h_c+s\Delta$.
Since $h$ decreases with $r$, this amounts to bounding the squared Bloch radius from above by $f(h_c+s\Delta)$.
For the superpositions used in the constant-entanglement ensemble below, the squared radius will be $4ac\,s(1-s)+s^2z^2$, where $z>0$ is a channel parameter.
We take the largest $z$ compatible with the bound and denote a minimizing weight by $t$,
\begin{equation}
 z^2=\min_{0<s\le1}
 \frac{f(h_c+s\Delta)-4ac\,s(1-s)}{s^2}.
 \label{eq:fixedradii}
\end{equation}
The numerator is bounded below by
$[sa-(1-s)c]^2+s(1-s)(a-c)^2>0$ by concavity.
The quotient diverges at zero and equals $a^2$ at one.
Its derivative at one is
$4ac-2a^2-2a(\ln2)\Delta/\ata a>0$,
since $(\ln2)\Delta=\int_a^c\ata r\,\dd r\le5(c^2-a^2)/8<1/4$.
Here we used $\ata r/r\le\ata c/c<5/4$.
Thus $0<t<1$ and $0<z<a$.

Order the input basis as $a+,c+,a-,c-$ and put
\[
 D=\operatorname{diag}(a,c),\quad
 J=\sqrt{ac}\begin{pmatrix}0&1\\-1&0\end{pmatrix},\quad
 P=\operatorname{diag}(1,0).
\]
The three observables
\begin{align*}
 B_x&=\begin{pmatrix}0&D\\D&0\end{pmatrix},\qquad
 B_y=\begin{pmatrix}0&J\\-J&0\end{pmatrix},\\
 B_z&=z\begin{pmatrix}P&0\\0&-P\end{pmatrix}
\end{align*}
give the output Bloch coordinates through
\[
 \Lambda(X)=\tfrac12\left[(\Tr X)I_2+
 \sum_{j=x,y,z}\Tr(B_jX)\sigma_j\right].
\]
This trace-preserving map is completely positive.
Grouping the output and input signs by parity splits its unnormalized Choi matrix into the two blocks
\[
 \tfrac12\begin{pmatrix} I\pm zP&D\mp iJ\\
 D\mp iJ&I\pm zP\end{pmatrix}.
\]
Both $D\mp iJ$ are positive of rank one and strictly dominated by $I-zP$, since $a/(1-z)+c<a/(1-a)+c=1$.
Let $U:\mathbb C^4\to\mathbb C^2\otimes\mathbb C^8$ be a Stinespring isometry for $\Lambda$.
Our state is
\begin{equation}
 \rho=U\tau U^\dagger,\qquad
 \tau=\tfrac12\operatorname{diag}(t,1-t,t,1-t).
 \label{eq:fixedexample}
\end{equation}

\paragraph{An entropy bound on the support.}
In input coordinates put $W=\operatorname{diag}(h_a,h_c,h_a,h_c)$.
For each unit vector $x$ we claim that
\begin{equation}
 S(\Lambda(\proj x))\ge\bra x W\ket x.
 \label{eq:fixedexw}
\end{equation}
Since $h$ decreases, it suffices to bound the squared Bloch radius by $f(\bra x W\ket x)$.
First suppose that only $i+$ and $j-$ are occupied.
For $i=j$ and plus weight $\alpha$, the squared radius is at most
\[
 4\alpha(1-\alpha)i^2+(2\alpha-1)^2z^2\mathbf 1_{\{i=a\}}
 \le i^2.
\]
For $i\ne j$ and weight $s$ on the letter $a$, the corresponding bound is
$4s(1-s)ac+s^2z^2\le f(h_c+s\Delta)$ by Eq.~\eqref{eq:fixedradii}.

For a general vector write $x=(x_+,x_-)$ with $\alpha=\|x_+\|^2$.
Draw letters $i,j$ independently according to the squared moduli in the normalized plus and minus parts, respectively.
It suffices to consider $0<\alpha<1$ by continuity.
The transverse Bloch component in direction $\theta$ is $2\operatorname{Re}\langle x_+,(\cos\theta\,D+\sin\theta\,J)x_-\rangle$.
For any angle $\theta$ we have
$\cos\theta\,D+\sin\theta\,J=D^{1/2}O_\theta D^{1/2}$
with $O_\theta$ orthogonal.
Cauchy--Schwarz therefore bounds the squared transverse radius by
$4\langle x_+,Dx_+\rangle\langle x_-,Dx_-\rangle=4\alpha(1-\alpha)\av[ij]$.
The axial coordinate is the mean of
$z(\alpha\mathbf 1_{\{i=a\}}-(1-\alpha)\mathbf 1_{\{j=a\}})$,
so its square is at most the mean square.
Adding the bounds and using the two-coordinate estimates gives a squared radius at most
\[
 \av f(\alpha h_i+(1-\alpha)h_j)
 \le f(\bra x W\ket x).
\]
This proves Eq.~\eqref{eq:fixedexw}.

\paragraph{The two decompositions.}
For the first ensemble choose the letter $a$ with probability $t$ and $c$ otherwise, then take either sign with equal probability in
\[
 (\ket{i+}\pm\ket{i-})/\sqrt2 .
\]
For the second use the four equiprobable vectors
\begin{align*}
 &\sqrt t\ket{a+}\pm\sqrt{1-t}\ket{c-},\\
 &\sqrt t\ket{a-}\pm\sqrt{1-t}\ket{c+}.
\end{align*}
Both lists average to $\tau$ and saturate Eq.~\eqref{eq:fixedexw} term by term.
Their images under $U$ are therefore optimal, with $E=th_a+(1-t)h_c$.
The first ensemble realizes the two endpoint entropies and the second the constant entropy $E$.
What remains is to show that these two ways of attaining the same mean give different fluctuations.

To see that they also attain the extreme variances, write
\[
 \nu(r)=(1-r^2)\left(\frac{\ata r}{\ln2}\right)^2,\qquad
 G(h(r))=\nu(r)+h(r)^2 .
\]
Here $G$ is the raw second moment of $Z$ for one qubit spectrum.
It is strictly concave in the entropy, since
$G'(h(r))=(-2-\ln[(1-r^2)/4])/\ln2$ decreases with $h(r)$.
Every optimal ensemble saturates Eq.~\eqref{eq:fixedexw} and hence has entropies in $[h_c,h_a]$ of mean $E$.
The chord bound and Jensen's inequality give, with $h(r_*)=E$,
\begin{align*}
 V_-&=t\nu(a)+(1-t)\nu(c)+t(1-t)\Delta^2,\\
 V_+&=\nu(r_*)>V_- .
\end{align*}
Since $\tau$ commutes with $W$, Eq.~\eqref{eq:fixedR} gives $v=t(1-t)\Delta^2$.
For illustration, numerical minimization gives $t\simeq0.873823$, $E\simeq0.916024$, $V_-\simeq0.215930$ and $V_+\simeq0.228009$.
At $b_n\to0$, the two Gaussian half-plane probabilities in Eq.~\eqref{eq:fixedcurve} give
\[
 C_v(0)=\tfrac12+
 \frac{\arcsin\sqrt{v/V_-}-\arcsin\sqrt{v/V_+}}{2\pi}
 \simeq0.500952 .
\]
Indeed, after standardizing the two independent normal variables, each probability is the angle of a sector divided by $2\pi$.
The strict gain follows analytically from $0<v\le V_-<V_+$.

\bibliography{references}
\end{document}